\documentclass[fleqn,usenatbib]{mnras}

\usepackage{newtxtext,newtxmath}
\usepackage{enumitem}
\usepackage{multirow}
\newcommand{\oldrev}[1]{{#1}}
\newcommand{\rev}[1]{{#1}}

\usepackage[T1]{fontenc}
\usepackage{gensymb}
\usepackage{tabularx}
\DeclareRobustCommand{\VAN}[3]{#2}
\let\VANthebibliography\thebibliography
\def\thebibliography{\DeclareRobustCommand{\VAN}[3]{##3}\VANthebibliography}

\usepackage{graphicx}	
\usepackage{amsmath}	

\title[A MeerKAT study of NGC 1044]{A MeerKAT spectropolarimetric investigation of the tailed FRI radio galaxy NGC $1044$}

\author[L. Clews et al.]{
L. Clews$^{1}$\thanks{E-mail: lucy.clews@open.ac.uk},
J. H. Croston$^{1}$,
Y. Gong$^{1}$,
M. J. Hardcastle$^{2}$,
H. Dickinson$^{1}$,
B. Mingo$^{2}$,
E. Whitehead$^{1}$,
\newauthor S. V. White$^{3}$\\
$^{1}$School of Physical Sciences, Open University, Walton Hall, MK7 6AA, UK.\\
 $^{2}$Centre for Astrophysics Research, University of Hertfordshire, College Lane, Hatfield AL10 9AB, UK.\\
 $^{3}$South African Astronomical Observatory (SAAO), PO Box 9, Observatory, 7935, South Africa}

\date{Accepted XXX. Received YYY; in original form ZZZ}

\pubyear{\the\year{}}

\begin{document}
\label{firstpage}
\pagerange{\pageref{firstpage}--\pageref{lastpage}}
\maketitle

\begin{abstract}
\oldrev{Long-term radio galaxy evolution depends on the interaction between jet power and the surrounding environment. Since most radio-loud active galactic nuclei (RLAGN) reside in galaxy groups, studying their energy injection histories is crucial for understanding AGN feedback}. We present two new MeerKAT observations at $1.28$ and $2.62$ GHz of the nearby ($z=0.0212$), tailed Fanaroff-Riley type 1 (FRI) radio galaxy NGC $1044$, located in a well-studied galaxy group environment. We investigate the total intensity, spectral and \oldrev{polarization} properties at high frequency and spatial resolution for the first time. We characterise the outer regions $>300$ kpc from the core for the first time and show that they exhibit strong spectral steepening. The resulting spectral age is substantially shorter than plausible dynamical timescales. Reconciling these timescales likely requires a combination of undetected older plasma, particle re-acceleration, and \oldrev{a model where the internal energy contained in the entrained and heated thermal plasma is larger than that of the relativistic electrons and magnetic field}. The \oldrev{apparent magnetic field orientation} \rev{matches} that of other tailed FRIs: $\vec{B}$ is predominantly perpendicular to the jet flow in the centre and parallel at the edges. The magnitude of the rotation measure, RM, is low and \oldrev{shows no clear large-scale radial trend.} \rev{This is consistent with either environmental interactions or a passive Faraday screen with a flat $\sigma_{\rm RM}$ profile.}  The average RM scatter, $\langle \sigma_{\rm RM} \rangle$, is consistent with that of other tailed FRIs in sparse environments, in agreement with \rev{the low environmental density measured} from \textit{XMM-Newton} observations.

\end{abstract}




\section{Introduction}

Radio-loud active galactic nuclei (RLAGN) are a class of active galaxies that produce collimated outflows of radio emission (jets), which extend beyond their host galaxy. AGN regulate their energy budget by transferring energy from the central supermassive black hole (SMBH) to the surrounding gas. This process is known as AGN feedback \citep[see e.g.][]{2012Fabian,2020H+C, 2024harrison_feedback,2025Mukherjee}.  AGN feedback is required to explain the observed galaxy luminosity function as well as correlations between SMBH mass and  the mass, luminosity, and stellar velocity dispersions of galaxy bulges \citep[e.g.][]{2003Benson, 2006Croton}. Jets from RLAGN are a key mechanism through which feedback can occur.

Galaxy groups are the typical environments for massive elliptical galaxies, which are known to host the majority of RLAGN \citep[][]{1998Eke,2005Best, 2019Croston}. Understanding the energy injection histories of RLAGN in galaxy groups is therefore crucial for advancing our knowledge of AGN feedback and the broader process of galaxy evolution. 

Tailed Fanaroff-Riley Type I \citep[FRI;][]{F+R1974} (centre-brightened) radio galaxies are ideal for studying the long-term energy injection history of RLAGN. They are typically large with steep spectrum tails and so represent examples of the later stages of low-power radio galaxy evolution. While bent-tailed sources, i.e. wide and narrow angle tails (WATs, NATs), are typically found to inhabit clusters \citep[see e.g.][]{1976Owen, 1976RudnikOwenNATs,1993ODonoghue,2023ODea_WATS}, there are many examples of tailed sources found in poorer (group) environments.

One such source is NGC $1044$, a nearby \citep[$z=0.021208$,][]{1990Willick}, large ($\sim 25$ arcmin), bright ($1.3$ Jy at $1.4$ GHz), tailed FRI in a galaxy group \citep{2008Croston_XMM}.  Its radio structure is similar to other more famous northern tailed FRI galaxies, such as $3$C$449$ and $3$C$31$ \citep[e.g. ][]{1999Feretti3C449,2008Laing_3c31_VLA, 2018Heesen_3c31}. It has a bright inner jet region,  followed by sharp bends and asymmetric lobes that transition into tails. NGC $1044$ has been observed at $72-231$ MHz by the Murchison Widefield Array (MWA) as part of the GaLactic and Extragalactic All-sky MWA (GLEAM) Survey \citep{2020WII, 2020WI}, $144$ MHz by the LOw Frequency ARray \citep[LOFAR,][]{2026DR3} and $1.4$ GHz by the Very Large Array \citep[VLA,][]{2008Croston_XMM}. Despite the extensive low-frequency radio coverage, existing observations lack high frequency coverage as well as  sufficient sensitivity and spatial resolution to fully characterise the spectral and \oldrev{polarization} properties of the source. In particular, they do not provide constraints on the spatially resolved spectral curvature and magnetic field structure of the jets and extended tails. The GLEAM \citep{2020WI} and LOFAR \citep{2026DR3}
images reveal indications of extended structure on scales extending out to distances of $>300$ kpc, beyond the structure visible in the high frequency VLA map, but this is poorly constrained due to the low sensitivity and resolution of the images.
NGC $1044$ has also been studied with \textit{XMM-Newton}, which has characterised its galaxy group environment on $100$-kpc scales, resulting in well-constrained gas density and pressure profiles that are useful for modelling the internal physical conditions and evolution of the jet \citep{2008Croston_XMM}. 

In this work, we present two new high-frequency MeerKAT observations of NGC $1044$, providing the highest-resolution and sensitivity radio images of the source to date. These data allow us to map the radio emission in unprecedented detail, enabling robust constraints on the spectral and \oldrev{polarization} properties out to large distances. The outline of this paper is as follows: in Section~\ref{section:obs+data reduction} we explain the full intensity and \oldrev{polarization} data reduction. In Section~\ref{section: stokes I} we analyse the full intensity maps, including jet power, spectral index and age. In Section~\ref{polarization results} we present the \oldrev{polarization} analysis results, including: fractional linear \oldrev{polarization}, magnetic field structure, rotation measure and de\oldrev{polarization}. We then discuss our findings in relation to other known tailed FRI radio galaxies in Section \ref{Discussion} before summarising our conclusions. Throughout this paper, we use a cosmology in which $H_0= 70$ km s$^{-1}$ Mpc$^{-1}$, $\Omega_{m}=0.3$, $\Omega_{\Lambda}=0.7$. \oldrev{With this cosmology, at the source redshift \citep[$z=0.021208$,][]{1990Willick} $1$ arcsecond corresponds to $0.43$ kpc.  For a flux density, $S_\nu$, and frequency, $\nu$, we adopt the spectral index, $\alpha$, sign convention $S_\nu \propto \nu^{-\alpha}$, such that steeper spectra have larger positive values of $\alpha$.}

\section{Observations and data reduction}\label{section:obs+data reduction}

\subsection{MeerKAT data reduction}
We observed NGC $1044$ at L ($856-1711$ MHz) and S ($2187-3062$ MHz) band  with $4$k channels using the MeerKAT telescope. For observation details, see Table \ref{Obs details}.

\begin{table}
    \centering
    \begin{tabular}{ccc}
        \hline
       
        \multicolumn{3}{c}{MeerKAT observational details for NGC $1044$}\\
        \hline
        & L-band & S-band \\
       
        Observation ID & 1728590175 & 1712391677\\
      
        Frequency range (MHz) & 856-1711& 2187-3062\\
 
        Central Frequency (MHz) &1283.8955 &2624.8932\\
    
        Channels & 4096& 4096 \\
     
         Channel width (kHz) & 209.0 & 213.6 \\
        
        Bandpass and flux calibrator &J0408-6545  &J0408-6545 \\
        
        Amplitude and phase calibrator & J0323+0534 &J0323+0534 \\
       
       \oldrev{Polarization} angle calibrator & J0521+1638& None \\
       
       Antennas & 62 & 59 \\
  
       Scans & 38 & 36\\
      
       Time on source (hrs) & 6.11 & 6.44 \\
       
       Date & 10-11/10/2024 & 06/04/2024 \\
       \hline 
    \end{tabular}
    \caption{Details of the new MeerKAT observations presented in this paper.}
    \label{Obs details}
\end{table}

\subsubsection{S-band data calibration}\label{sec:stokes i cal}
We processed the \oldrev{S-band} MeerKAT observations using \textsc{Oxkat} \citep{2020Heywood}, a series of semi-automated scripts for processing MeerKAT data\footnotemark \footnotetext{\url{https://github.com/IanHeywood/oxkat/tree/master}}. \oldrev{As we intend to carry out polarization analysis for the L-band data, a different calibration strategy was required to process it. This is described in Section \ref{subsection polarisation cal}.}  \textsc{Oxkat} uses multiple astronomy packages, including \textsc{astropy} \citep{2013astropy}, \textsc{tricolour} \citep{2022Tricolour} for flagging, \textsc{CASA} \citep{2007CASA} for averaging, splitting, cross calibration, direction-independent (DI) self-calibration  flagging, \textsc{cubical} \citep{2018Cubical} for DI and direction-dependent (DD) self-calibration, \textsc{WSCLEAN} \citep{2014wsclean} for imaging and \textsc{ShadeMS} \citep{2022Shadems} for diagnostic plots. 

Here we summarise the steps of the \textsc{oxkat} pipeline. For a more detailed description see Section $2$ of \cite{2022HeywoodMightee}. First,  observational information is gathered from the measurement set and compiled into a JSON file for use in later steps, in a similar manner to  \textsc{CASA}'s \textit{listobs}. Next, first generation calibration (`$1$GC') is performed, in which the calibrator sources are used to derive corrections for instrumental (bandpass, gain, delay) and propagation (radio frequency interference or RFI and ionospheric phase delay) effects which are applied to the target data. \rev{We used the best current model for J$0408-6545$, stated in the MeerKAT flux and bandpass calibration documentation\footnote{\url{https://skaafrica.atlassian.net/wiki/spaces/ESDKB/pages/1481408634/Flux+and+bandpass+calibration}}. } After that, the target visibilities are automatically flagged using \textsc{tricolour} \citep{2022Tricolour} and initial imaging is performed. Finally, the initial images of the target data are used to create a  model of the sky, so that DI self-calibration, also known as second generation calibration  (`$2$GC') can be performed. After calibrating the data with \textsc{Oxkat}, we performed additional phase and amplitude self-calibration to remove the artefacts from nearby bright sources.

\subsubsection{\oldrev{L-band data} calibration} \label{subsection polarisation cal}

We used \textsc{polkat}\footnotemark \footnotetext{\url{https://github.com/AKHughes1994/polkat/tree/polkat_QC_selfcal}} \citep{2025polkat} to perform the calibration of the MeerKAT L-band data. \textsc{polkat} is a modified version of \textsc{Oxkat} (see Section \ref{sec:stokes i cal}), enhanced to support full \oldrev{polarization} calibration and imaging. The key differences between the pipelines are in stage `$1$GC'. \textsc{polkat} determines corrections for \oldrev{polarization} leakage (signal from one channel falsely appearing in another due to electronic imperfections) and cross-hand phase and delay using a \oldrev{polarized} calibrator source.

First we ran  \textsc{polkat} to completion and inspected the diagnostic plots. After doing so, we decided to run the pipeline for a second time with the following flags: scans $28,30,32$ $\&$ $34$ of channels $<512$ due to RFI as well as antennas $6$ and $10$ due to higher than expected leakage. We then reduced the noise levels and imaging artefacts by performing additional rounds of self-calibration, using a pipeline developed by \textcolor{blue}{Y. Gong (in prep.)} which executes the following steps: 
\begin{enumerate}
    \item  Phase self-calibration.
    \item Phase offset and delay calibrations.
    \item Peeling: This stage involved subtracting bright sources outside of the area of interest ($3000 \times 3000$ pixels) using the final image from the last stage as a model. The purpose of this was to reduce memory requirements for later steps.
    \item Two rounds of frequency-independent phase and amplitude self-calibration (also known as complex gain or G-term self-calibration) using \textsc{Quartical}'s \citep{2018Cubical,2022Keynon} diag\_complex solver with a solution interval of $1024$ frequency channels and $4$ seconds of integration time. The diag\_complex function solves the phase and amplitude for each independent X and Y per solution interval per antenna.
    \item   Frequency-dependent amplitude  self-calibration.
\end{enumerate}

To confirm the quality of the resulting calibration, we compared the flux, \oldrev{polarization} angle and fractional linear \oldrev{polarization} of J$0521+1638$ to the known values at $1.28$ GHz  \citep[see][]{2024TaylorA} and found that they agreed within their respective uncertainties. From the full intensity (Stokes I), linear \oldrev{polarization} along the horizontal and vertical axes (Stokes Q) and linear \oldrev{polarization} at $\pm 45 \degree$ (Stokes U) images we derived fractional \oldrev{polarization}  and \oldrev{polarization} angle images, defined respectively as follows:
\begin{equation}
    p = \frac{ \sqrt{Q^2 + U^2}}{I}
    \label{equation: fractional pol}
\end{equation}
\begin{equation}
    \chi=\frac{1}{2}\arctan \left( \frac{U}{Q} \right)
\end{equation}

\subsubsection{Additional calibration of Stokes I to prepare for spectral analysis}\label{section:spectral cal}

\oldrev{Due to the large field of view of our images, the MeerKAT primary beam affects the observed signal at large distances. This is a particularly important consideration for our  spectral analysis. The primary beam response, $B_{\rm pb}$, is a function  of both angular distance from the pointing centre, $\theta$, and frequency. This \rev{effect} is therefore expected to be negligible near the pointing centre and increase towards the edge of the primary beam. The impact of this effect can be approximated by assuming $B_{\rm pb}$ has a Gaussian form:}
\begin{equation}
    B_{\rm pb}(\theta, \nu)= \exp \left[ -4\log(2)\left(\frac{\theta}{\theta_0}\right)^2\left(\frac{\nu}{\nu_0}\right)^2 \right]
    \label{eq: pb response}
\end{equation}
\rev{where $\theta_0 = 57.5'$
is the FWHM of the primary beam at the reference frequency \citep{2023Wagenveld}}, $\nu$, and \rev{$\nu_0=1.5$ GHz} is the central frequency. This is equivalent to a spectral index, $\alpha$, change of:
\begin{equation}
    \Delta \alpha(\theta, \nu)= \ -8\log(2)\left(\frac{\theta}{\theta_0}\right)^2\left(\frac{\nu}{\nu_0}\right)^2 
\end{equation}

\oldrev{The primary beam response will increase the measured spectral index away from the pointing centre. Due to the wide bandwidth of our observations, a  frequency dependent primary beam correction is required. In reality, the MeerKAT primary beam is not symmetric in every direction. \textsc{CASA} is able to perform wideband primary beam corrections with the function \textit{widebandpbcorr}, but it currently does not include models for the MeerKAT primary beam \citep{2023Wagenveld}. Instead we chose to divide our measurement sets into subbands and apply a primary beam correction to each subband separately with the  \textit{apply-primary-beam} function in \textsc{WSCLEAN} \citep{2014wsclean}. We used Eq. \ref{eq: pb response} to determine how many subbands would be sufficient. We decided to use $12$ subbands, for which the variation in $B_{\rm pb}$ across each individual subband is reduced to only $1$ and $4$ per cent in the L and S-band data, respectively.} \rev{We also produced multi-frequency synthesis (MFS) images with the \textsc{WSCLEAN} \textit{-join-channels} option, which jointly images all frequency channels to create a single broadband image. In this approach, the image channel weights are placed onto one grid and then adjusted automatically to create the best possible single image, with the highest signal-to-noise ratio and $uv$ coverage. The MFS images are not used for spectral analysis, but are used to highlight morphological features elsewhere in the paper.}

\oldrev{After doing the primary beam correction, we performed the following additional steps on the Stokes I data of  both MeerKAT observations:}

\oldrev{\begin{enumerate}
    \item We matched the largest angular scales sampled in each subband by applying a minimum $uv$-distance cut of $254\lambda$ to the L-band data. This removes large-scale structure that is sampled only by the L-band, ensuring matched baselines and consistent spatial sampling between the L and S-band images.
    \item We tapered the L and S-band primary-beam corrected subband maps to the same beam size to ensure we were sampling the same structure at both frequencies.
   \item We checked that the astrometry of the L and S-band images were aligned. We chose $20$ background point sources at random using \textsc{photutils}, fit Gaussians to them and checked for differences in their positions in the two maps. We determined that no astrometric correction was needed, as the standard deviation of the RA and DEC offset distributions were $0.03$ and $0.07$ arcsec respectively.
   \item To check there were no significant residual background offset that could systematically affect the derived spectral indices, we confirmed that the zero levels on each of the primary-beam corrected subband images was consistent with zero. 
\end{enumerate}}

\subsubsection{Flux scale}\label{sec:flux scale}
\begin{figure}
    \centering
    \includegraphics[width=\linewidth]{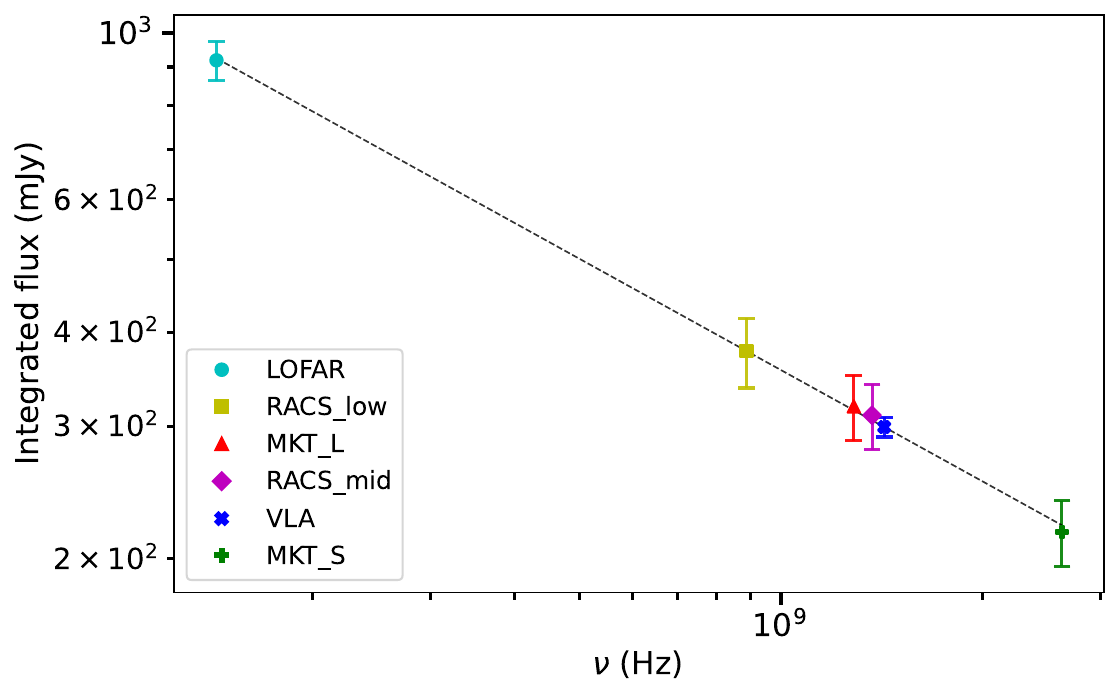}
    \caption{Variation of flux with frequency within a $57$ arcsecond region centred on the northern radio lobe of NGC $1044$, to show the flux scale accuracy of the calibrated MeerKAT maps. The error bars  include both the statistic measurement uncertainty and the systematic uncertainties. }
    \label{figure: flux scale test}
\end{figure}

To test the accuracy of the flux scale for both the L and S-band maps we compared the flux density of 10 point sources in the field of view as well as different parts of NGC $1044$ (north lobe, south lobe) across multiple surveys at different frequencies (described in Section \ref{sec: summary of radio maps}) using \textsc{radioflux}\footnote{\url{ https://github.com/mhardcastle/radioflux}}. \rev{The resulting flux densities are consistent with measurements at other frequencies, see Fig. \ref{figure: flux scale test}.} With the data available, we cannot say for certain whether the integrated spectrum would remain a power-law beyond the $1.4$ GHz VLA measurement \citep{2008Croston_XMM}. However, the S-band point does not lie above the power-law fit, providing some confidence in the \rev{flux-scale}. For all of our analysis, we assume a $10$ per cent uncertainty on the flux scale of both MeerKAT maps.


\subsection{\oldrev{Polarization imaging and RM synthesis}}\label{section:Polarization imaging and RM synthesis}

 Magnetized thermal plasma along the line-of-sight (LOS) can cause  the plane of \oldrev{polarization} of linearly \oldrev{polarized} light to rotate, which is known as Faraday rotation. This occurs because the magnetised medium causes the left and right circularly \oldrev{polarized} components to propagate at different speeds, which results in $\chi$ changing as a function of wavelength, defined by:
 \begin{equation}
     \centering
      \chi  = \chi_0 + RM \lambda^2
 \end{equation}
where  $\lambda$ is the observation wavelength, RM is the rotation measure in  rad m$^{-2}$ and  $\chi_0$ is the intrinsic \oldrev{polarization} angle in radians. The rotation measure contribution within a specific distance along the line of sight to an observer is defined by the Faraday depth, $\phi$ \citep{1966Burn}, given as,
\begin{equation}
    \phi(L) = 0.81 \int^{\rm obs}_{\rm L} n_{\rm e} B_{||}dl
    \label{equation: RM}
\end{equation}
where $n_e$ is the electron density in cm$^{-3}$, $B_{||}$ is the magnetic field strength along the LOS in $\mu$G, $dl$ is the path length in parsecs and $L$ is a specific point along the LOS.

To study the polarimetric behaviour of NGC $1044$ we performed RM synthesis \citep{1966Burn, 2005BrentjensRMsynth}. In RM synthesis, \rev{the complex polarized flux density,} $P=Q+iU$ (as a function of the square of the observed wavelength), is Fourier transformed to obtain the Faraday dispersion function (FDF), \rev{$F({\phi})$, which represents the polarized flux density as a function of $\phi$.} To do RM synthesis we used \textsc{RM-Tools}\footnotemark \footnotetext{\url{https://github.com/CIRADA-Tools/RM-Tools}}  \citep{2020RMTools, 2026Van_RMTOOls}, which can handle non-uniform sampling in the square of wavelength. First we prepared Stokes Q, U and I image cubes to be used as input to \textit{rmsynth$3$d}. We used \textsc{WSCLEAN} \citep{2014wsclean} to image the data in $80$ channels, such that each channel had a bandwidth of $16.7$ MHz and a Briggs robust weighting of $r=-0.3$ as this provided the best balance between recovering extended emission and achieving good image resolution. We then measured the root mean square (rms) noise in each channel and flagged any channels which had an rms noise $>9\times10^{-4}$ Jy in the Stokes I map. This threshold was chosen based on the distribution of rms noise values across channels, such that channels with significantly elevated noise were excluded while retaining as much  of the data as possible. We combined the remaining $54$ channels with a bandwidth of  $0.91 - 1.44$ GHz into image cubes. To reduce computation time, we re-binned the cubes to a pixel scale of $1$ pix $=4.4$ arcsec. The maximum Faraday depth, $|\phi_{\rm max}|$, to which RM synthesis is sensitive is given by:
\begin{equation}
    |\phi_{\rm max}|=\frac{\sqrt{3}}{\delta\lambda^2}
\end{equation}
where $\delta\lambda^2$ is the channel width in wavelength squared \citep{2005BrentjensRMsynth}. For our data, this yields $|\phi_{\rm max}| \sim 1443$ rad m$^{-2}$. The full-width at half maximum (FWHM) of the Rotation Measure Spread Function (RMSF), $\delta\phi$, serves as the resolution in Faraday depth and is given by: 
\begin{equation}
    \delta\phi = \frac{3.8}{\Delta(\lambda^2)}
    \label{fraday res eq}
\end{equation}
where $\Delta\lambda^2 = \lambda_{\rm max}^2 - \lambda_{\rm min}^2$. From eq. \ref{fraday res eq} the Faraday depth resolution of our data is $\sim 53$  rad m$^{-2}$.

\rev{We verified that the frequency variation of the total intensity would not impact our results by performing \textit{rmsynth$3$d} for a second time, but on $Q/I$ and $U/I$ cubes instead of the Stokes $Q$ and $U$ cubes. We found no significant differences in the recovered Faraday depths (median absolute difference $0.10$ rad m$^{-2}$; $95$ per cent of pixels differed by less than $2.2$ rad m$^{-2}$), consistent with the expectations of \citet{2005BrentjensRMsynth}.}

 After running \textit{rmsynth$3$d}, we subsequently ran the \textit{rmclean$3$d} task using the dirty FDF map from \textit{rmsynth$3$d}. We set the cleaning threshold to $10 \mu$Jy, which is $5$ times the rms value in the dirty map. Next we accounted for ionospheric RM, by using \textsc{ALBUS}\footnotemark \footnotetext{\url{https://github.com/twillis449/ALBUS_ionosphere/tree/master}} \citep{ALBUS}, which returned only a  small correction of $-1.5$ rad m$^{-2}$ on average. Finally, we estimated the contribution of the Galactic foreground using the catalogue of \cite{2022Hutschenreuter}. NGC $1044$, at Galactic co-ordinates of ($163.31057607^\circ, -45.36612019^\circ$), has a foreground RM of $-4.8 \pm  5.7$ rad m$^{-2}$. Given the large uncertainty, we consider the foreground RM contribution to be negligible. For the RM synthesis results, see Section \ref{RM results}.

\subsection{LOFAR data}\label{sec: summary of radio maps}
NGC$1044$ has been observed in the radio at multiple frequencies. We summarise the properties of the maps used in the figures and analysis of this paper in Table. \ref{tab:map properties}. Included in this is the LOFAR Data Release $3$ \citep[DR3,][]{2026DR3} map that has been separately processed using \textsc{ddf-pipeline}\footnotemark \footnotetext{\url{https://github.com/mhardcastle/ddf-pipeline}}, described by \cite{2019Shimwell}. NGC $1044$ is at low declination, which makes observing it with northern telescopes like LOFAR difficult. As a result, the LOFAR map is not of sufficient resolution or fidelity for spectral analysis. We use the LOFAR map to check the flux scale in Section \ref{sec:flux scale} as well as for comparisons related to morphology.

\begin{table*}
    \centering
    \begin{tabular}{ccccccc}

        \hline
       Map & \shortstack{Frequency \\ (GHz)} &\shortstack{Resolution \\ (arcsec)} &
\shortstack{rms noise \\ ($\mu$Jy/beam)} &
\shortstack{Theoretical noise$^*$ \\ ($\mu$Jy/beam)}  & Peak/rms & Reference\\
       \hline
       MeerKAT S-band & 2.624 & $7$ &  $3.8$ & $2.8$& $9473$ & This work \\
       
       VLA & 1.425 & 13 & 169 & & 426 & \cite{2008Croston_XMM}\\
   
       RACS mid &1.367 &13 &213 & &320 & \cite{2023RACS}\\
   
        MeerKAT L-band & 1.283 & $7$ & $7.2$ & $5.6$ & $6142$ & This work\\ 
     
       RACS low & 0.887 & 25 & 946& & 130 & \cite{2023RACS}\\
     
       LOFAR & 0.144 &$20$ & $250$&  & $760$\\
       \hline
       
    \end{tabular}
    \caption{Details of the new and previously published maps used in this work. $^*$The theoretical noise estimations for the MeerKAT maps are for a Briggs robust of $-0.5$ and no-tapering.}
    \label{tab:map properties}
\end{table*}

\section{Results}
\subsection{Total Intensity}\label{section: stokes I}
\subsubsection{Morphology}\label{section: morph}

\begin{figure*}
     \includegraphics[width=\linewidth]{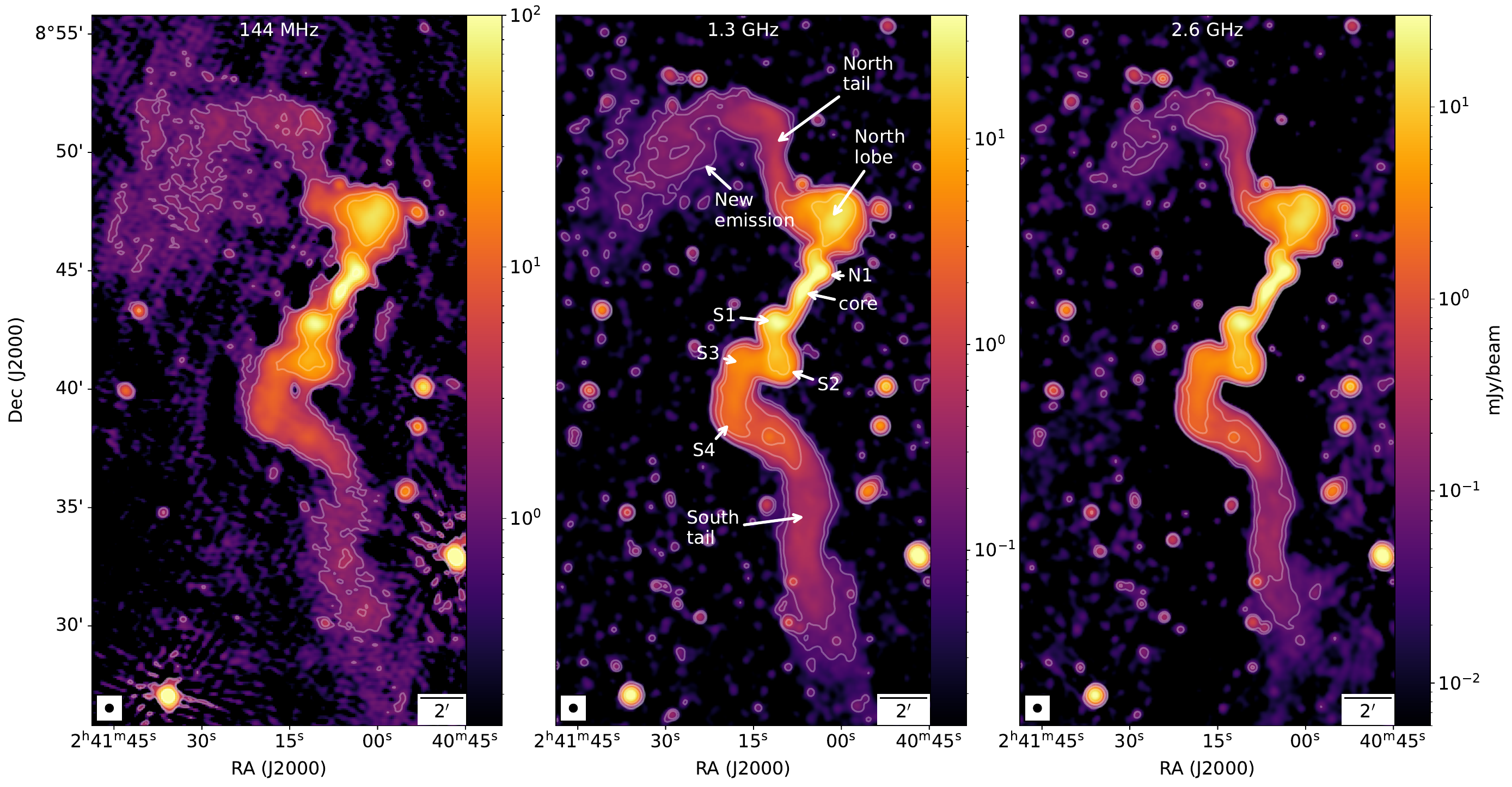}
     \caption{LOFAR $144$ MHz (left), MeerKAT $1.28$ GHz (middle) and $2.62$ GHz  (right) maps at $20.0$ arcsecond resolution. In each map the  beam size is indicated in the lower left corner and the contours represent $5, 10, 50, 100, 500$ $\times$ the rms noise.}
     \label{fig: I maps}
\end{figure*}

Fig. \ref{fig: I maps} shows the new L (middle) and S-band (right) \rev{MFS} Stokes I maps at $20.0$ arcsec resolution, alongside the LOFAR map, to highlight the extended structures. The emission extends further than any previous studies have revealed.  The LOFAR image shows an angular extent of $22.6$ arcmin at $144$ MHz. At high frequency, the extended tails were previously undetected. The existing $1.4$ GHz VLA map showed an angular extent of only $11$ arcmin at $13$ arcsec resolution \citep{2008Croston_XMM}. Our new L-band MeerKAT data show that NGC $1044$ has an angular extent of $24.1$ arcmin in declination from $+8$:$28$ to $+8$:$52$ at $20$ arcsec resolution. This corresponds to a projected linear size of $641$ kpc. The newly detected emission increases the length of the southern tail by $1.5$ arcmin compared to the LOFAR map.  We also see for the first time that the end of the north tail ends in a loop-like shape, detected at a signal-to-noise (S/N) $>5$.

\begin{figure}
    \centering
    \includegraphics[width=\linewidth]{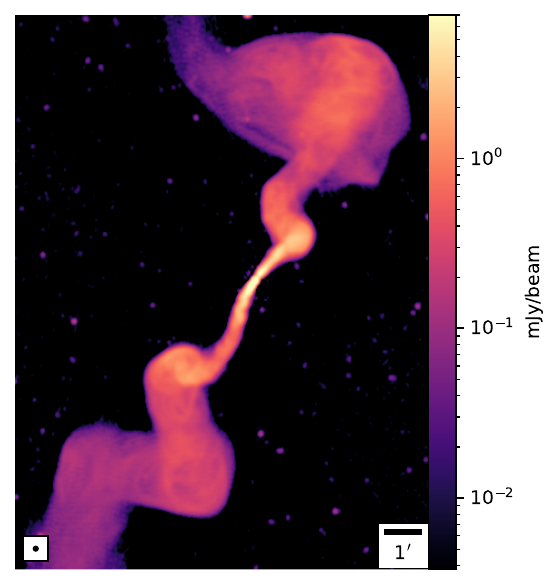}
    \caption{S-band ($2.62$ GHz) MeerKAT image of the inner jet region of NGC $1044$ at $3.94$ arcsecond resolution.}
    \label{fig:s band zoom}
\end{figure}

Due to the high resolution and sensitivity \oldrev{of MeerKAT}, we achieve rms noise levels of $7.2$ and $3.8$ $\mu$Jy/beam at $7$ arcsecond resolution, for the L and S-band images respectively. With these images we were  able to observe previously unseen detailed structures in NGC $1044$. Fig \ref{fig:s band zoom} highlights these structures at S-band, for the highest angular resolution we were able to achieve: $3.9$ arcsec. In this image we are able to see filamentary and vortex-like, elongated structures in the northern lobe (N$2$) and southern bends (S$2$).

\oldrev{We used this full-resolution S-band map to place constraints on the orientation of NGC$1044$. To do this we measured the ratio of the jet to counter-jet flux density, also known as the sidedness ratio, $R$, which can be used to estimate the inclination of the jet to the line of sight before the jets decelerate. Assuming symmetrical, cylindrical, relativistic jets with constant velocity emitting isotropically in the fluid rest frame, R can be written as:}
\begin{equation}
    R=\frac{I_{\rm jet}}{I_{\rm cjet}}=\left(\frac{1+\beta \cos{\theta_{\rm jet}}}{1-\beta \cos{\theta_{\rm jet}}}\right)^{2+\alpha}
\end{equation}
\oldrev{\citep{1979Blanford, 2020Ruffa}, where $\theta_{\rm jet}$ is the angle to the line of sight of the approaching jet (the jet inclination angle), $\beta=v/c$, $v$ is the flow velocity and $\alpha$ is the spectral index. We placed two box regions of width equal to three times the beam width on either side of the core, separated by one beam width ($1.7$ kpc). Within this distance range of $0.85-5.9$ kpc, we find $R=2.55$ which suggests $\theta_{\rm jet}=70-80$ degrees (assuming $\alpha=0.5$ and jet speeds in the range $v=0.5-0.9c$). \rev{Under the assumption that the observed sidedness is primarily due to relativistic Doppler boosting, this suggests that the southern jet is marginally approaching the observer.} However, this distance range is likely to span the region in which the jet may flare and decelerate. Our result therefore provides a relatively crude estimate of the inner jet orientation, but supports an orientation relatively close to the plane of the sky.    }

\subsubsection{Spectral Index}\label{section: spectral index}

In radio galaxies, energetic electrons are subject to acceleration at multiple sites and by different mechanisms. At shock front boundaries, electrons can gain energy  by repeatedly scattering off magnetic inhomogeneities upstream and downstream of the shock. This is a first-order Fermi acceleration process known as diffusive shock acceleration \oldrev{(DSA, \citealt{1978Belle,1978blanford} or see  \citealt{2020Matthews} for a review).} Second-order Fermi acceleration can occur at  shear layers on smaller scales \citep{2002Rieger}, but it is not as efficient.  After an acceleration event, the electrons are expected to suffer cooling due to synchrotron and inverse-Compton losses. The shape of the radio synchrotron spectrum at a particular location is therefore determined by the acceleration, expansion and diffusion history of the radio plasma at that position.






\begin{figure*}
    \includegraphics[width=\linewidth]{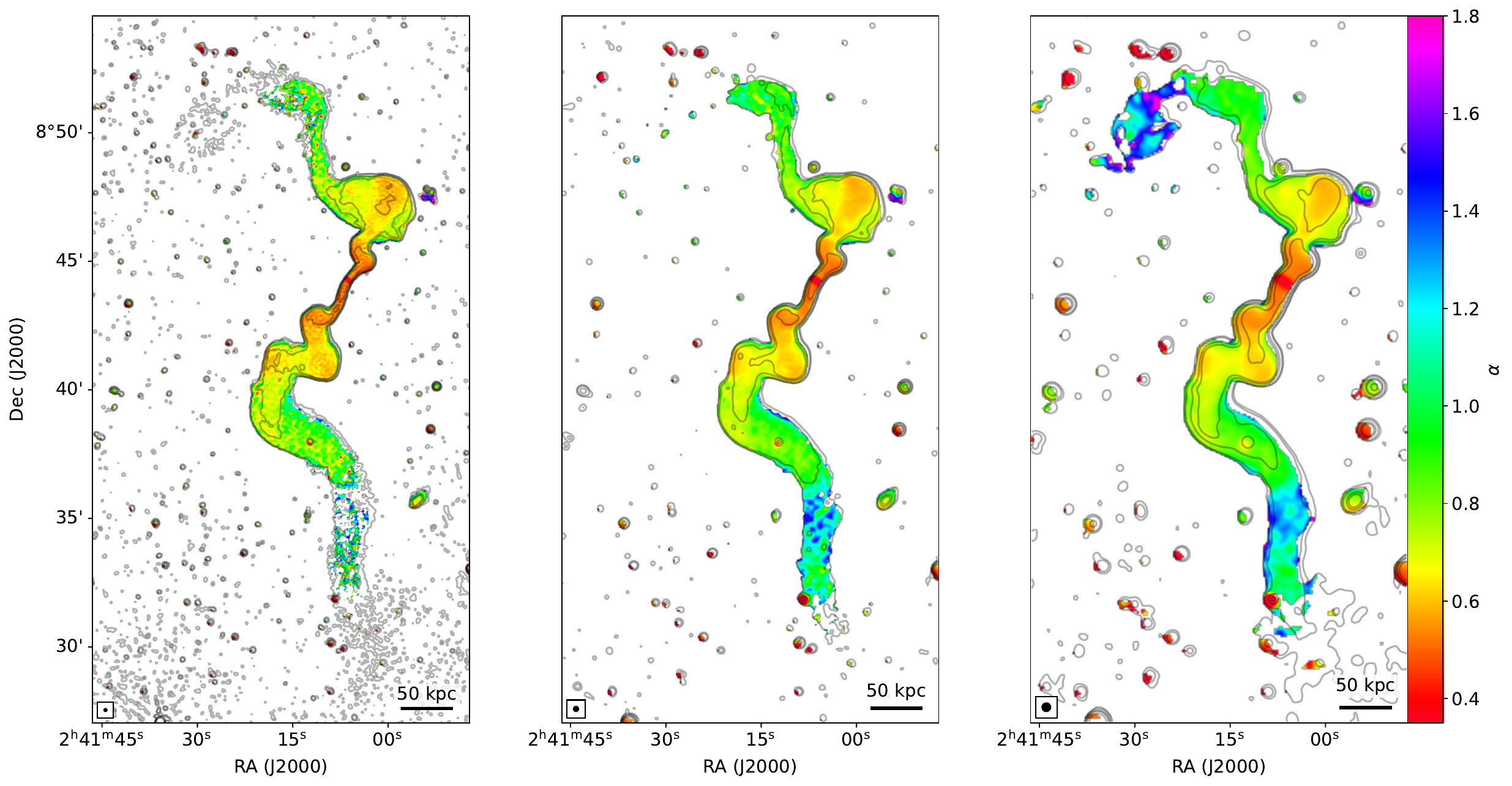}
    \caption{Spectral index maps  from MeerKAT L to S band  of NGC $1044$ at $7$ (left), $12$ (middle) and $20$ (right) arcsecond resolution, where the beam size is indicated by the solid circle in the bottom left corner. In each map, the contours represent $4, 10, 50, 100, 500$ $\times$ the rms noise of the \oldrev{MFS primary beam corrected S-band map.}}
    \label{fig: spectral index}
\end{figure*}

We \oldrev{used} the Broadband Radio Astronomy ToolS \citep[\textsc{brats}\footnotemark\footnotetext{\url{https://github.com/JeremyHarwood/BRATS}},][]{2013HarwoodBRATS,2015Harwood} software to map the spectral index \oldrev{on the maps described in Section \ref{section:spectral cal}}. We assumed a $10$ per cent uncertainty on both flux scales and set the sigma parameter in \textsc{BRATS} to $4$. This is the initial source detection level based on the rms noise in both maps. Fig. \ref{fig: spectral index} shows the resulting spectral index maps at $7$ and $12$ arcsecond resolution. The spectral index at the base of the jets is $\sim 0.45$, \oldrev{which is consistent, within the large uncertainty arising from our conservative assumptions about flux scale uncertainties, with the theoretical value of $0.5$ predicted by DSA for a strong, non-relativistic shock in the test-particle approximation \citep{1978Belle}. Observations of FRI radio galaxies have shown that the spectral index at the base of the jets is typically slightly higher than this value \citep{2005Young, 2013Laing_spectra_FRI_base}}. The spectral index of the inner jet region steepens either side of the core rather symmetrically up to $\alpha \approx 0.6$ at distances of $45-60$ kpc from the centre. In the northern lobe, $90$ kpc from the centre, the spectral structure becomes complex. There is a central band of emission with $\alpha \approx 0.6$, surrounded by steeper spectrum emission $\alpha = 0.7-0.9$. Beyond this, the lobes transition into tails, where the spectral index continues to steepen with distance. The average spectrum steepens as the radio plasma propagates out, as expected from particle ageing. There are no obvious asymmetries between the spectral index distribution of the north and south tails.

\begin{figure}
    \centering
    \includegraphics[width=\linewidth]{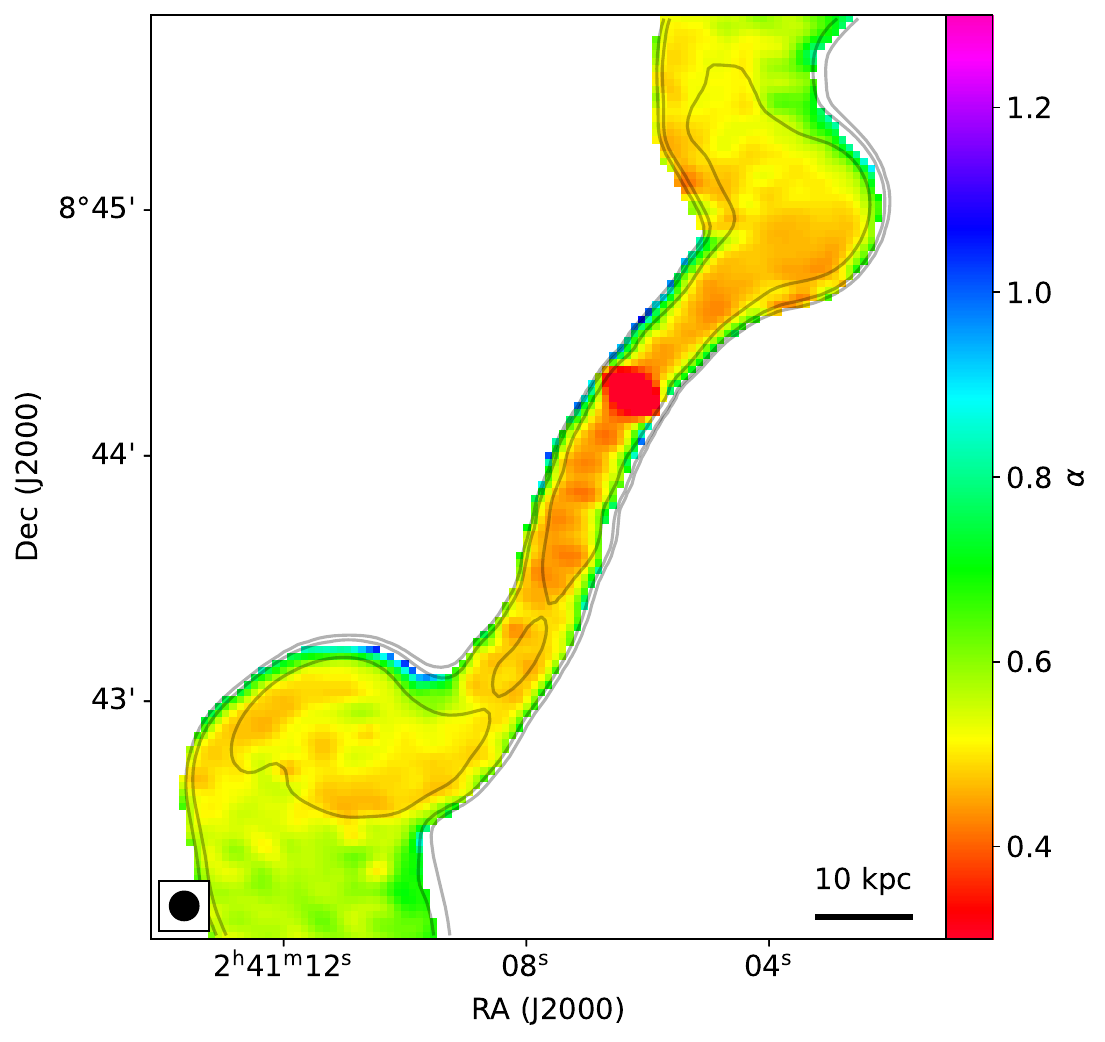}
        \caption{\oldrev{Spectral index  from MeerKAT L to S band of the inner jet region of NGC $1044$ at $7.0 \times 7.0$ arcsecond resolution using a sigma parameter of $50$. The contours represent $50, 100, 500$ $\times$ the rms noise of the MFS primary beam corrected S-band map. \rev{Real structure must be on scales larger than the beam, so the single pixels along the source boundary with $\alpha>1$ are likely to  be artefacts.}}}
    \label{fig:spec index inner reg}
\end{figure}

To look at the inner region in more depth, we chose to increase the sigma parameter to $50$ to account for dynamic range limitations and limit edge effects. A zoomed-in view of the inner region is shown in Fig. \ref{fig:spec index inner reg}.  We find flatter spectrum emission surrounded by steeper spectrum emission of $\alpha = 0.5-0.7$. 

\subsubsection{Spectral Ageing}\label{section:spectral ageing}

\oldrev{In this section we use} \textsc{brats} to create spatially resolved spectral ageing maps, for various spectral ageing models. \textsc{brats} initialises a power-law distribution of electron \oldrev{energies, $N(E)= N_0E^{-\delta}$,  which generates a synchrotron spectrum $S(\nu)=C\nu^{-\alpha_{\rm inj}}$ where $\alpha_{\rm inj}= (\delta-1)/2$ is the injection spectral index, $\delta$ is the electron energy power-law index and $C$ is a constant of proportionality}. \textsc{brats} then divides the source into a number of regions. \oldrev{In each region, the initial spectrum is} \rev{evolved} to determine the flux values at a given frequency and age. These model fluxes are then compared to observations and the goodness of fit is determined with a chi-squared analysis. This process is repeated over a range of ages and a best fitting spectral age is determined for each region. 

For this work, we assume\oldrev{: a constant $B$, $\alpha_{\rm inj}=0.5$, the Jaffe-Perola model \citep[hereafter referred to as the JP model,][]{1973JPmodel}, no adiabatic losses, no particle acceleration and no mixing. In the JP model, electrons are scattered in pitch angle on a timescale shorter than their radiative lifetime, maintaining an isotropic pitch-angle distribution. We also tested the Kardashev-Pacholczyk model \citep[or KP model,][]{1962KP,1970KP} which assumes a constant pitch angle, and found little change to the results.}

\begin{figure}
    \centering
    \includegraphics[width=0.75\linewidth]{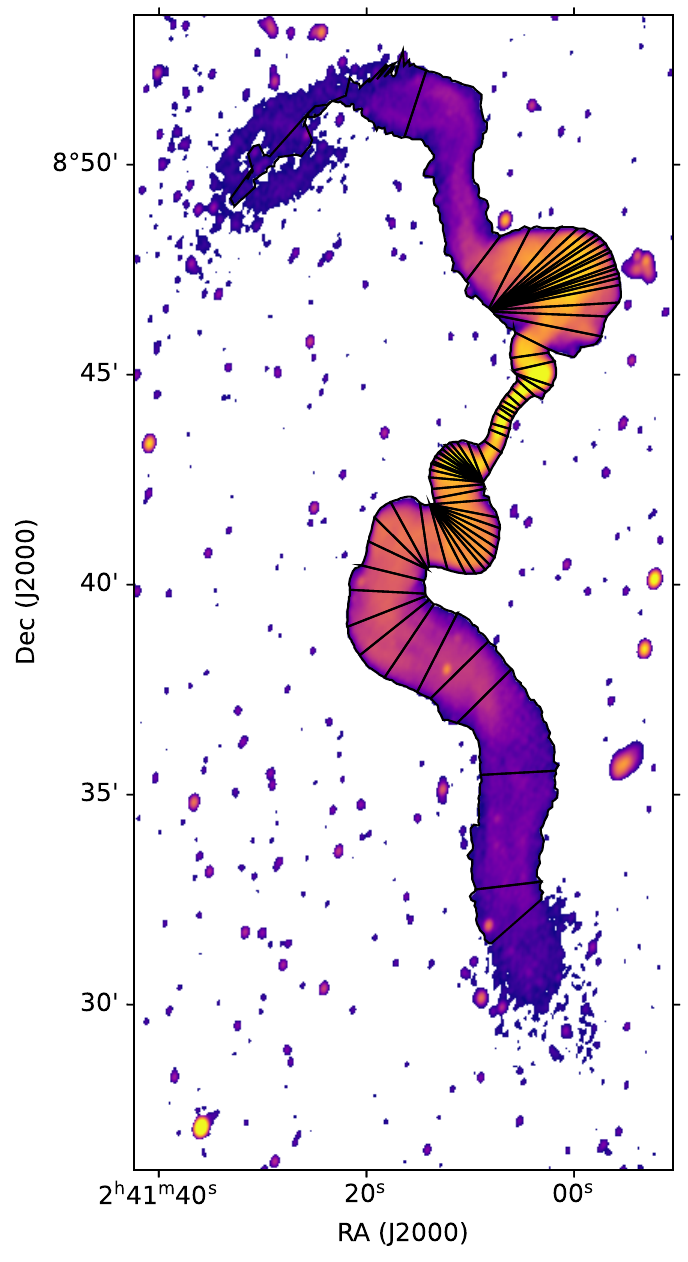}
    \caption{ L-band map with a $5$ $\times$ rms noise mask. The black lines represent the regions in which we derive magnetic field and pressure profiles.}
    \label{fig:Liz regions}
\end{figure}

 To estimate $B$ we first split NGC $1044$ into different regions, which were automatically defined (see Fig. \ref{fig:Liz regions}). To do this we fitted a ridgeline to the points of highest radio flux density along the jets and tails using the RL-Xid method of  \cite{Barkus2022}\footnotemark\footnotetext{\url{https://github.com/BonnyBlu/RL-Xid}}. We extended RL-Xid to detect the edges of the jet and divide it into sections in which we could derive physical parameters. 

 \oldrev{The total energy density, $U_{\rm tot}$, of a synchrotron emitting source is given by the sum of the energy densities contained within the relativistic particles and the magnetic field:}
\begin{equation}
     U_{\rm tot} =  U_{\rm B} + U_{\rm R} +U_{\rm NR} =  U_{\rm B} + (1+\kappa)U_{\rm R}
\end{equation}
\oldrev{where $U_{\rm B}$ is the magnetic energy density, $U_{\rm R}$ is the energy density of the radiating particles, $U_{\rm NR}$ is the energy density of the non-radiating particles and $\kappa$ is the ratio of energy density contained in non-radiating to radiating particles.}
Rearranging this, $\kappa$ can be expressed as:
\begin{equation}
    \kappa = \frac{ U_{\rm tot}-U_{\rm B}}{U_{\rm R}}-1
    \label{eq: kappa}
\end{equation}

\oldrev{Given that radio synchrotron emission provides a combined constraint on both  $U_{\rm R}$ and $B$, it is common to assume equipartition between  $U_{\rm R}$ and $U_{\rm B}$ \citep{1956Burbidge} to obtain an \rev{estimate of the total energy that is close to the minimum} required to produce the observed radio emission. In this work we define $B_{\rm eq}$ to be the equipartition magnetic field strength.}

We used \textsc{pysynch}\footnotemark \footnotetext{\url{https://github.com/mhardcastle/pysynch}}  \citep{1998pysynch} to calculate $B$ in each region. We assume a power-law electron energy distribution  with minimum and maximum Lorentz factors of $\gamma_{\rm min}=10$ and $\gamma_{\rm max}=10^4$ respectively. The magnetic field strength was constrained to be within the range of $1\times10^{-11}$ to $1\times10^{-7}$ T.
We repeated this under three sets of conditions, these are as follows:

\textit{Case 1 - Equipartition and $\kappa=0$}
\\ We assume equipartition between the radiating particles and the magnetic field, with no non-radiating particles ($\kappa=0$).

\textit{Case 2 - $B=0.4B_{\rm eq}$  and $\kappa=0$:}
\\ The true minimum $B$ may be overestimated by assuming equipartition. In FRIIs, the internal pressure at the lobe mid-point has been found to reliably predict the external pressure when assuming $B=0.4B_{\rm eq}$ \citep{2017Croston}. Inverse Compton limits for a small sample of FRIs suggest that it is unlikely for $B/B_{\rm eq}$ to be substantially lower than this \citep{2018Croston}. 

\textit{Case 3 - Pressure-balanced solution:}\\ X-ray studies have shown that FRI lobes at equipartition with no non-radiating particles will be underpressured relative to their external medium \citep[see e.g.][]{1988Morganti,2008Croston_XMM, 2018Croston}, indicating that an additional pressure component is required. Case $3$ is therefore a pressure-balance solution, \oldrev{that requires the internal energy budget to be dominated by non-radiating particles}. 

We adopt case $3$ as our preferred model because cases $1$ and $2$ are not consistent with the external pressure constraints for NGC$1044$ \citep{2008Croston_XMM} and
models where the jets are underpressured are not physical.  \rev{In case $3$ we assume that the magnetic and total particle energy densities are equal ($U_{\rm B}=(1+\kappa)U_{\rm R}$).} \oldrev{With these three cases} we examine the range of physically plausible values for $B$. For an FRI, magnetically dominated models are not dynamically plausible \oldrev{\citep[see e.g.][]{2014Croston3C31}}. \oldrev{If instead the internal energy contained within the entrained and heated thermal plasma exceeded that of the magnetic field}, the magnetic field strength would decrease, consistent with the parameter space explored in cases $1$ and $2$.

To constrain $\kappa$ for case $3$ we used X-ray observations of the environment \citep{2008Croston_XMM} and the L-band MeerKAT map of this work. \oldrev{Assuming pressure balance \rev{and the equation of state for relativistic plasma}, $U_{\rm tot}$} is given by:
\begin{equation}
     U_{\rm tot} = 3P_{\rm ext} =  U_{\rm B} + (1+\kappa)U_{\rm R} = 2U_{\rm B} = \frac{B^2}{\mu_0}
    \label{equation:equipartition Utot}
\end{equation}
where $P_{\rm ext}$ is the external pressure taken from Fig. $11$ of \cite{2008Croston_XMM} and $\mu_0$ is the permeability of free space. 

Using Eq. \ref{equation:equipartition Utot},  we derived the case $3$ magnetic field strength in each region.  With these magnetic field strengths we used the `fixed' method in \textsc{pysynch} to estimate  $U_{\rm R}$ \oldrev{and hence $\kappa$ from Eq. \ref{eq: kappa}}.

\begin{figure}
    \centering
    \includegraphics[width=\linewidth]{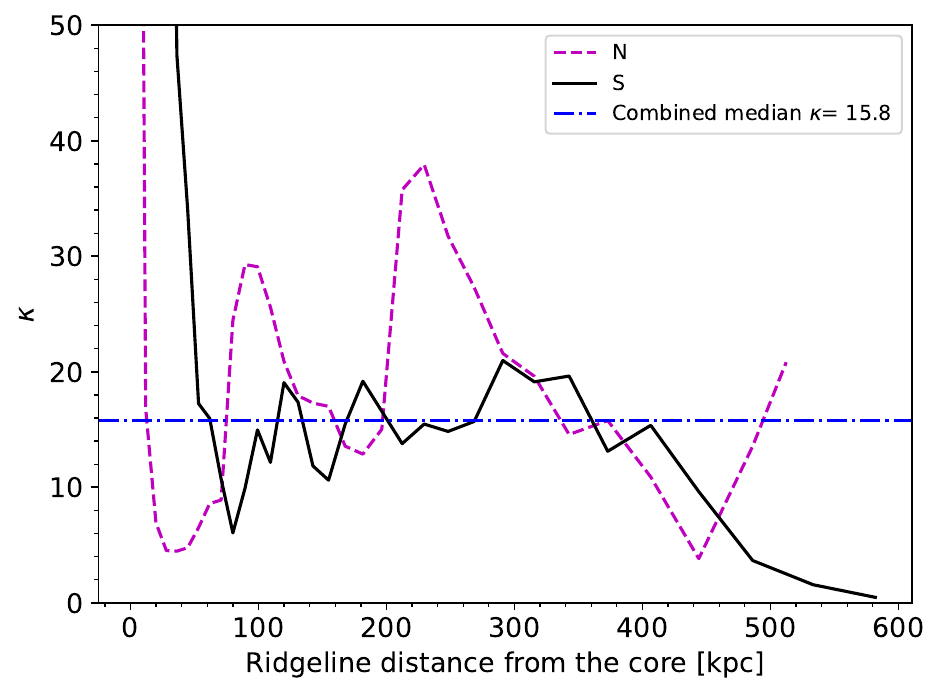}
    \caption{$\kappa$ profiles for the North and South jets of NGC$1044$. The horizontal line indicates the median value.}
    \label{fig:kappa profiles}
\end{figure}

Fig. \ref{fig:kappa profiles} shows the evolution of $\kappa$ with ridgeline distance. We find $\kappa$ initially drops steeply then varies between $4$ and $40$ across the source\footnote{The variation is likely partly due to systematic uncertainties in the geometry.}. By combining the data from the North and South profiles, we calculate a median value for $\kappa$ of $15.8$. \oldrev{This value is adopted throughout the rest of the paper.}

\begin{figure*}
    \centering
    \includegraphics[width=\linewidth]{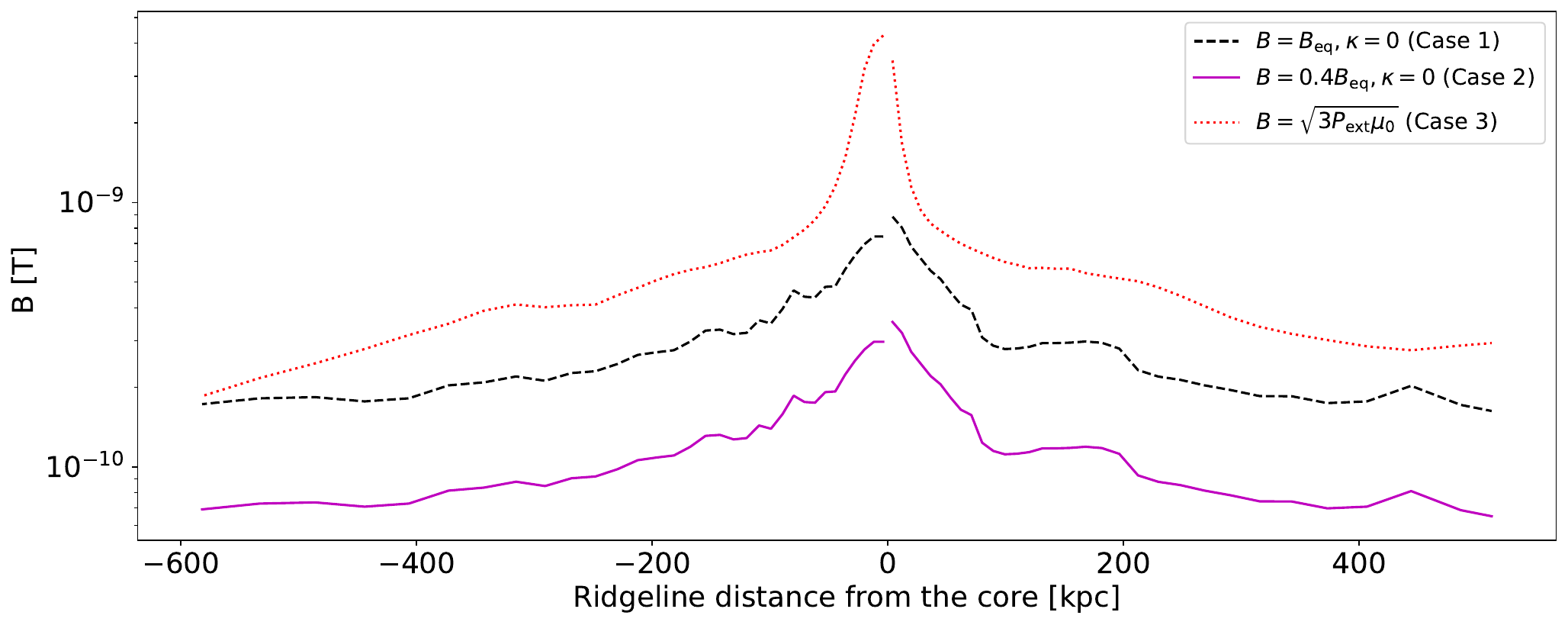}
    \caption{Magnetic field profiles derived using \textsc{pysynch} in the regions shown in Fig. \ref{fig:Liz regions}. Positive and negative  distance values indicate the North and South side of the core, respectively. We have assumed equipartition for all of the profiles, but have used different values for $\kappa$ - the ratio of energy density contained in non-radiating to radiating particles. The solid line represents the minimum energy assumption where $\kappa=0$. }
    \label{fig:B field profiles}
\end{figure*}

\begin{figure*}
    \centering
    \includegraphics[width=\linewidth]{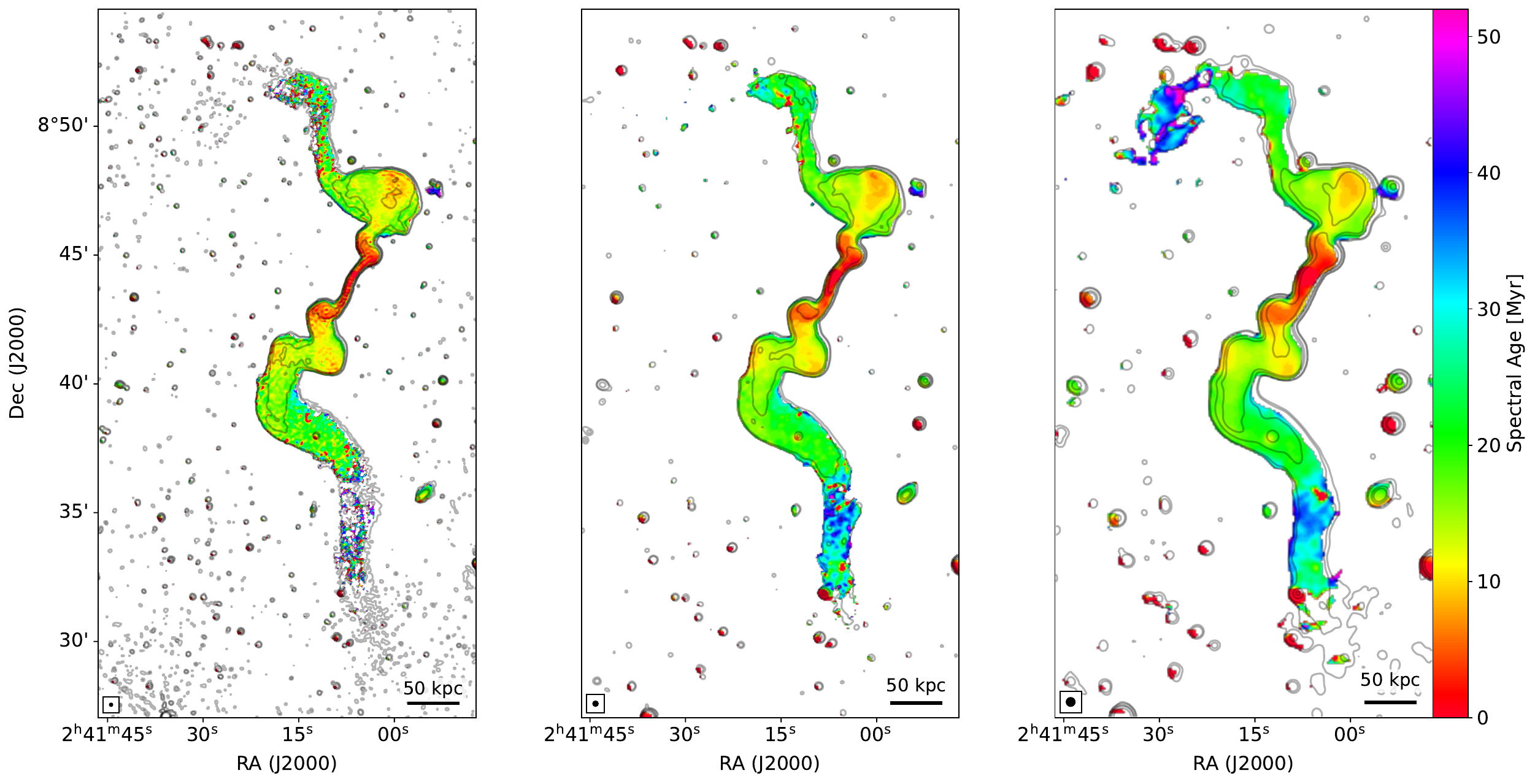}
    \includegraphics[width=\linewidth]{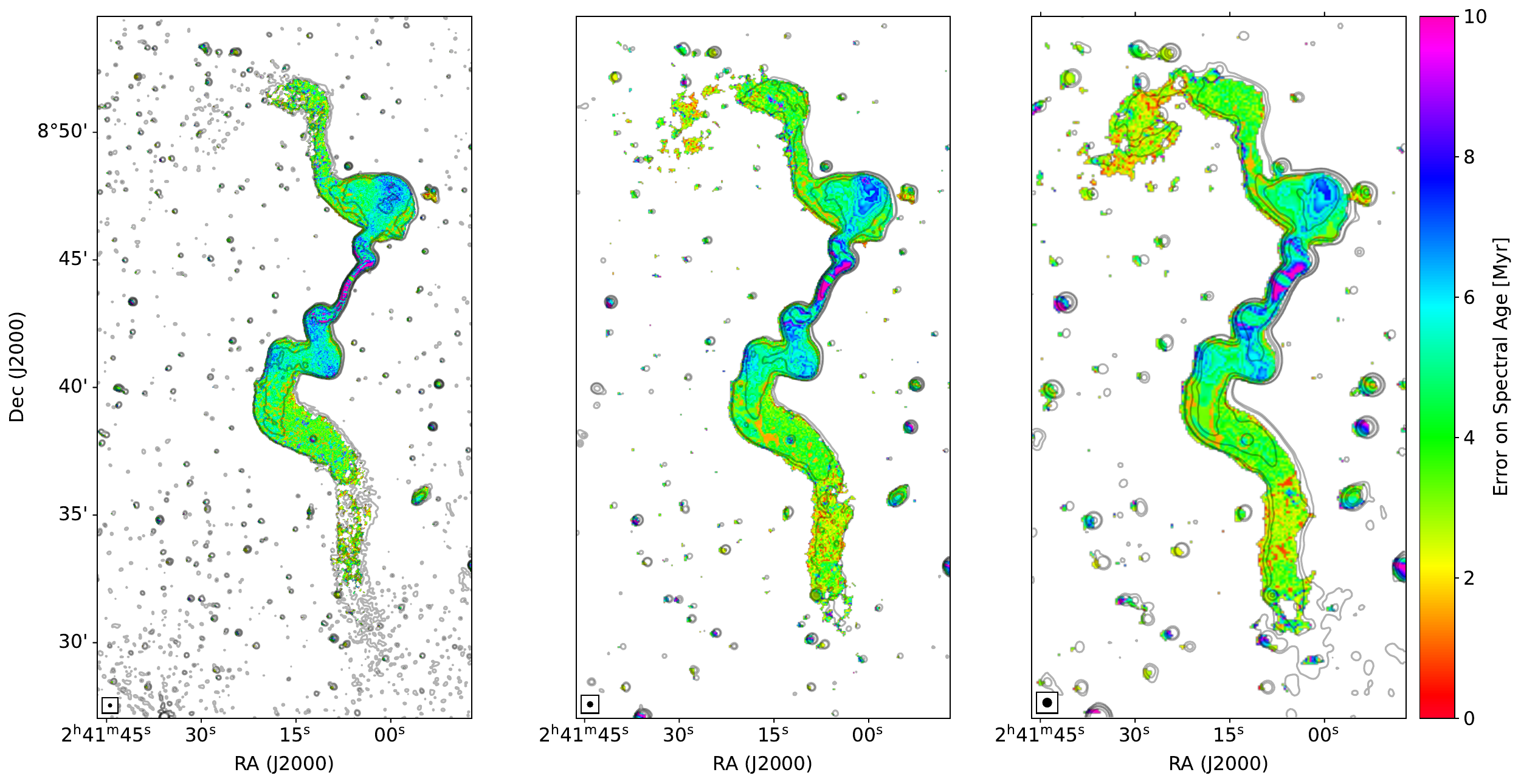}
    \caption{Top: Spectral ageing maps from MeerKAT L to S band of NGC $1044$ at 7 (left), 12 (middle) and 20 (right) arcsecond resolution for case $3$  and the JP model \citep{1973JPmodel}. In each map, the contours represent $4, 10, 50, 100, 500$ $\times$ the rms noise  of the \oldrev{MFS primary beam corrected S-band map.}. Bottom: corresponding error maps.}
    \label{fig:spec age JP kappa=5.8}
\end{figure*}

For each case, we generated a magnetic field profile, shown in Fig. \ref{fig:B field profiles}. In order to obtain a single estimate for the magnetic field strength for NGC $1044$ in these cases (required input for \textsc{brats}), we calculate the mean of each profile. Although the magnetic field strength does vary with distance from the core, the variation is relatively smooth, is not dominated by any one region and spans less than an order of magnitude. As a result, we believe the mean value of each profile is representative of the source as a whole.  We produced spectral age maps for cases $2$ and $3$   where $B_{\rm average}=1.38$ and $7.94 \times 10^{-10}$ T respectively, to represent the plausible range of magnetic field strengths for the source. We show case $3$ in Fig. \ref{fig:spec age JP kappa=5.8} as an example. 

For case $3$, which satisfies all physical requirements on the magnetic field strength and is therefore adopted as the preferred solution, the spectral age of the inner jet is $\tau_{\rm sp} \approx 0-5$ Myr out to $\sim 1.5 '$. In the northern lobe, there is a central band where  $\tau_{\rm sp}$ increases up to $ 7-12 $ Myr,  surrounded by an older shell of $\tau_{\rm sp}\approx 15-25$ Myrs. The northern tail then grows in age with distance, up to $ \sim 45$ Myr at the edge of the detected emission. In the southern direction, following the inner  $\sim 1.5 '$, the jet sharply bends. The central jet flow is seen to have a spectral age of $5-8$ Myr, surrounded by older plasma of up to $\tau_{\rm sp} \approx 15$ Myr. After the bends,  the spectral age of the southern tail smoothly increases with distance from $\sim 15$ to $45$ Myrs. Comparing the north and south directions, there are no obvious asymmetries in the spectral age distribution. This is consistent with what we detect in the spectral index profiles. \\For case $2$, the overall spatial distributions of $\tau_{\rm sp}$ are the same as for case $3$, though the values are much bigger. For case $2$, the maximum spectral age is $\tau_{\rm sp} \approx 110$ Myr.


\subsection{Polarimetry}\label{polarization results}

\subsubsection{Linear \oldrev{polarized} intensity}
\begin{figure}
    \centering
    \includegraphics[width=0.99\linewidth]{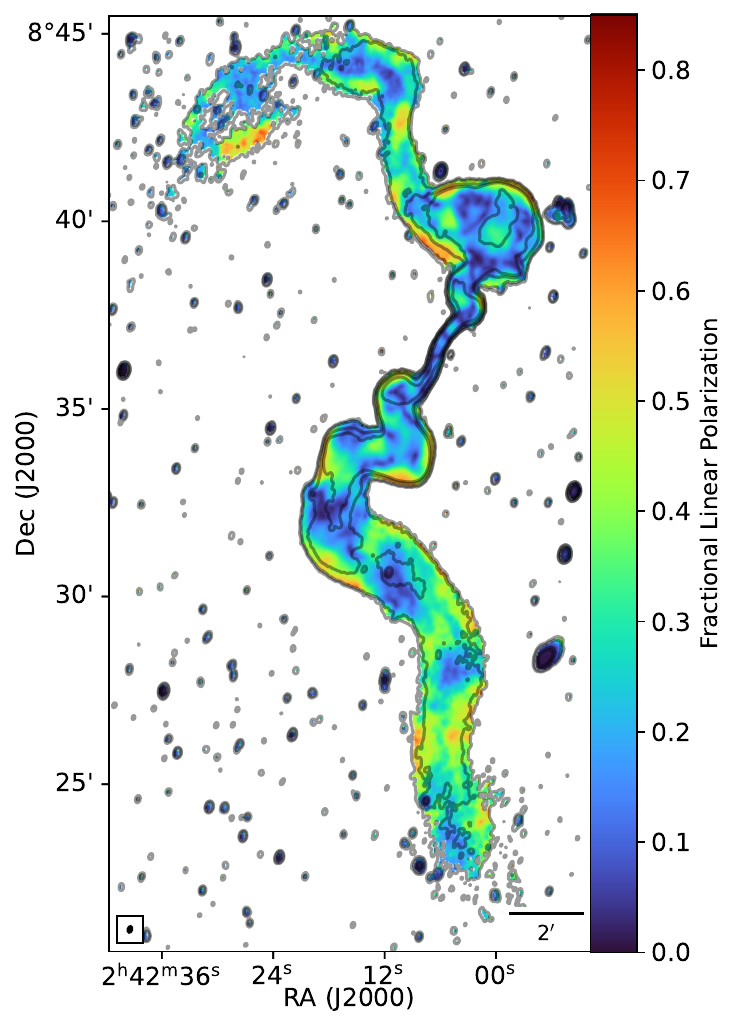}
    \caption{\rev{Fractional linear \oldrev{polarization} map of NGC $1044$ derived from the channelized L-band data using an inverse-variance weighted average of the bias-corrected polarized intensities. Contour levels represent $5\sigma,10\sigma,50\sigma,100\sigma$ levels of the Stokes I map where the rms $= 7 \mu$Jy/beam.}}
    \label{figure: frac pol}
\end{figure}

Fig. \ref{figure: frac pol} shows the  fractional linear \oldrev{polarization} map of NGC $1044$. \rev{Due to Faraday rotation, averaging Stokes $Q$ and $U$ across a broad frequency range can lead to partial cancellation of the polarized signal, causing the measured polarized intensity to be artificially reduced (bandwidth depolarization). To minimise this effect, the polarized intensity was calculated independently in each unflagged frequency channel of the Stokes $Q$ and $U$ cubes described in Section~\ref{section:Polarization imaging and RM synthesis}, with a first-order correction for Rician bias \citep{1995Gudb}. Since the channels have different noise levels, the resulting values of polarized intensity were combined using an inverse-variance weighted mean, to maximise the signal-to-noise ratio of the final polarized intensity map. The fractional polarization  was then calculated by dividing the weighted mean polarized intensity by an identically weighted mean of the channelized Stokes $I$ maps. } The inner $3$ arcmin of the source  shows minimal \oldrev{polarization} ($p \le 0.1$), surrounded by plasma with $p\approx0.3$. The outer edges of the jet bends, at $3.8,4.4$ and $6.8$ arcmin south of the centre, show a high degree of \oldrev{polarization} ($p \approx 0.5-0.6$). $3.5$ arcmin north of the centre, in the northern lobe, the \oldrev{polarization} structure becomes complex. There is moderately \oldrev{polarized} ($p\approx 0.3$) emission surrounding emission with $p\le 0.15$. The edges of the northern lobe are highly \oldrev{polarized} with $p\ge 0.6$.  

The northern tail ($7.7$ arcmin north of the source centre) shows interesting \oldrev{polarization} structure. There is a line of minimally \oldrev{polarized} emission throughout the middle of the tail, surrounded by areas of high \oldrev{polarization} at the edges. This could be due to beam de\oldrev{polarization} where unresolved structures smaller than the beam size are averaged out. The southern edge of the  faint, previously undetected region of the northern tail is highly \oldrev{polarized} ($p \approx 0.5-0.8$). 

The \oldrev{polarization} structure of the southern tail is less ordered. There are patches of minimally \oldrev{polarized} emission throughout  the middle of the tail (for example at $5.6, 6.4$ and $8.9$ arcmin south of the centre), between emission with $p\approx 0.3-0.5$.  Like the northern tail, the southern tail has areas of high \oldrev{polarization} at the edges. 


We derive the apparent direction of the magnetic field in Section \ref{RM results}, accounting for rotation measure.

\subsubsection{Faraday rotation measure}\label{RM results}

\begin{figure*}
    \centering
     
    \includegraphics[width=0.85\linewidth]{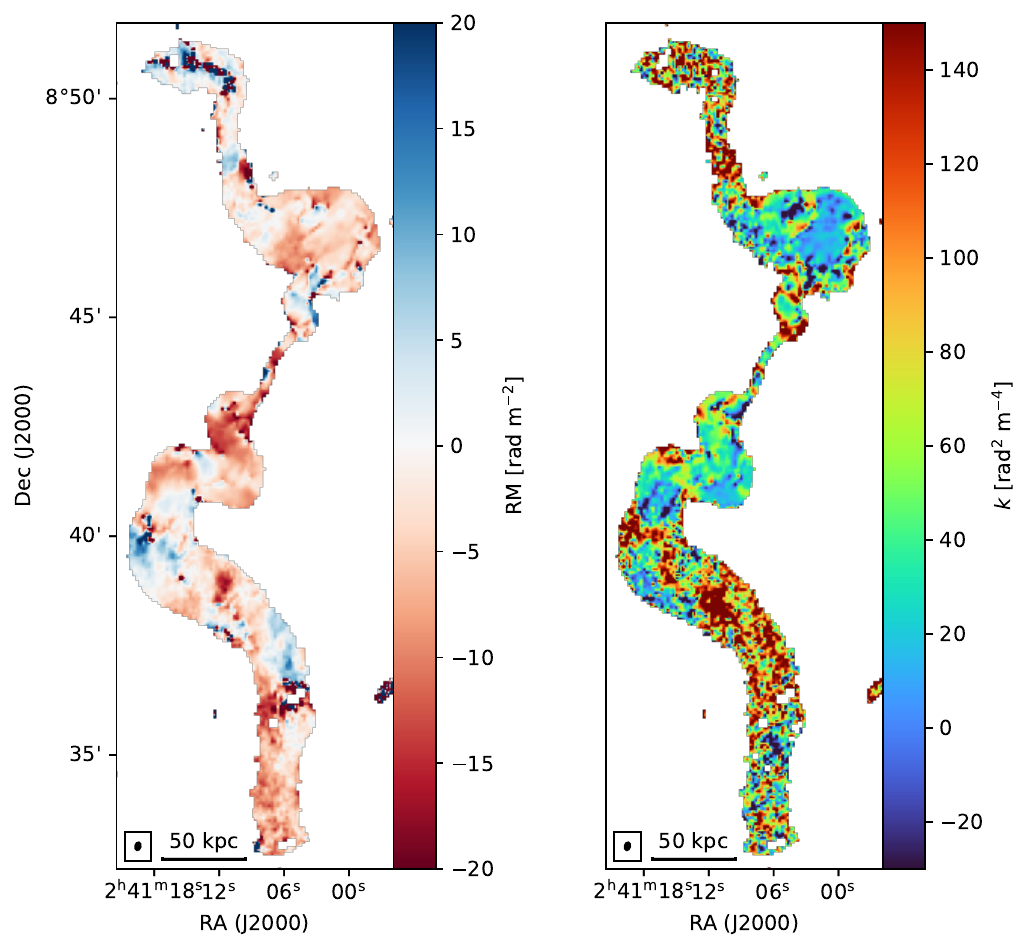}
   
    \caption{Left: Faraday rotation measure. Right: Burn law, $k$, computed from a weighted least-squares fit to the relation $\ln P(\lambda) = \ln P(0) - k\lambda^4$ from $0.91-1.44$ GHz.}
    \label{fig:  RM +burns + DP}
\end{figure*}

\begin{figure*}

    \includegraphics[width=\linewidth]{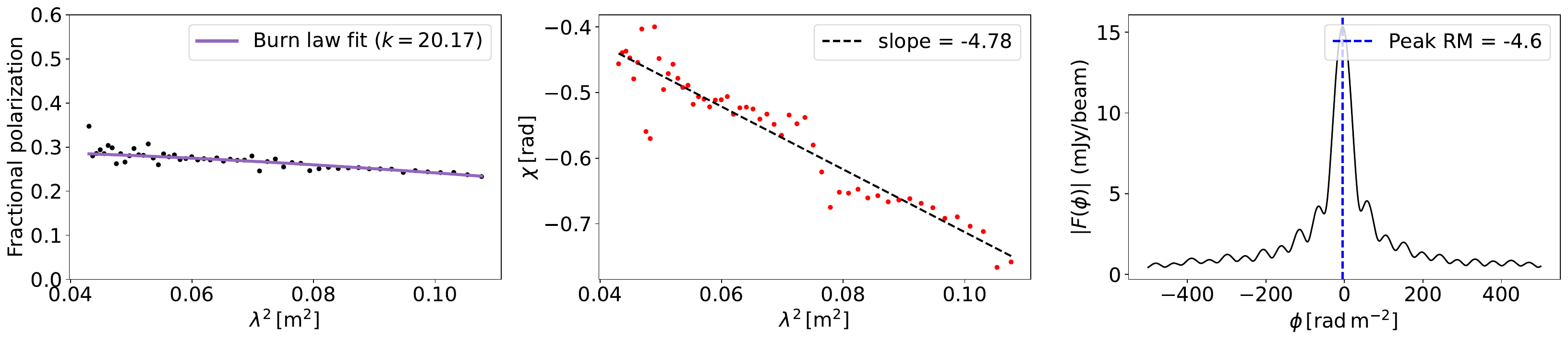}
    \includegraphics[width=\linewidth]{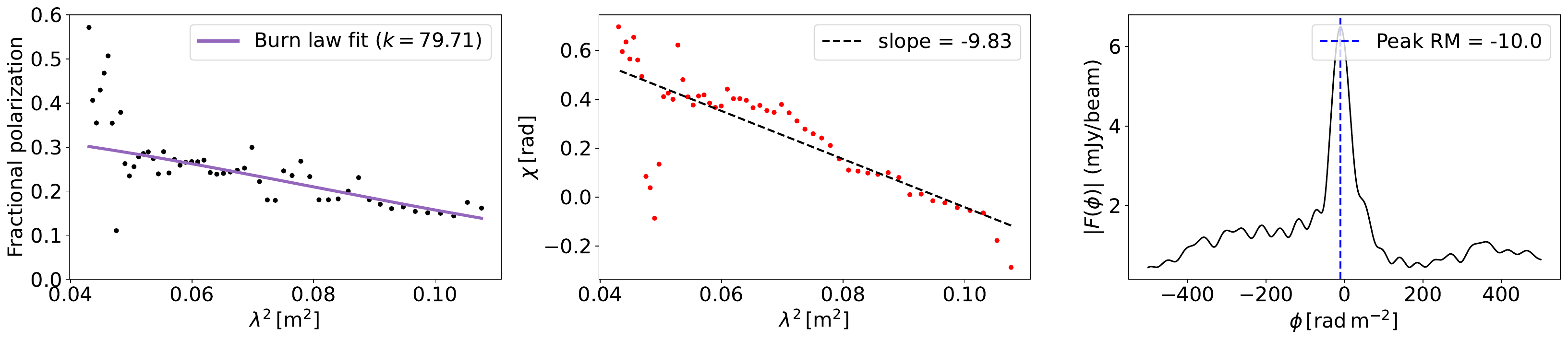}
    \includegraphics[width=\linewidth]{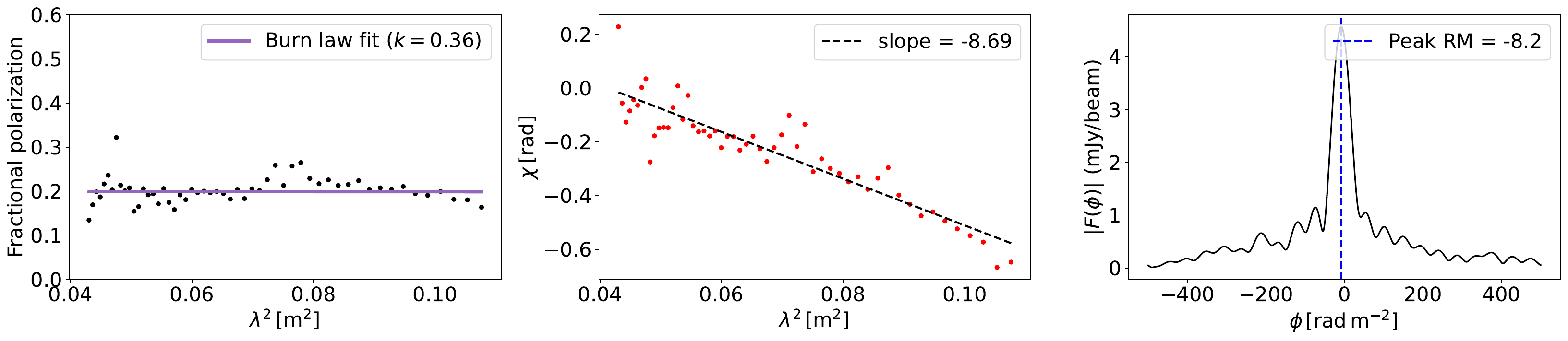}
    \includegraphics[width=\linewidth]{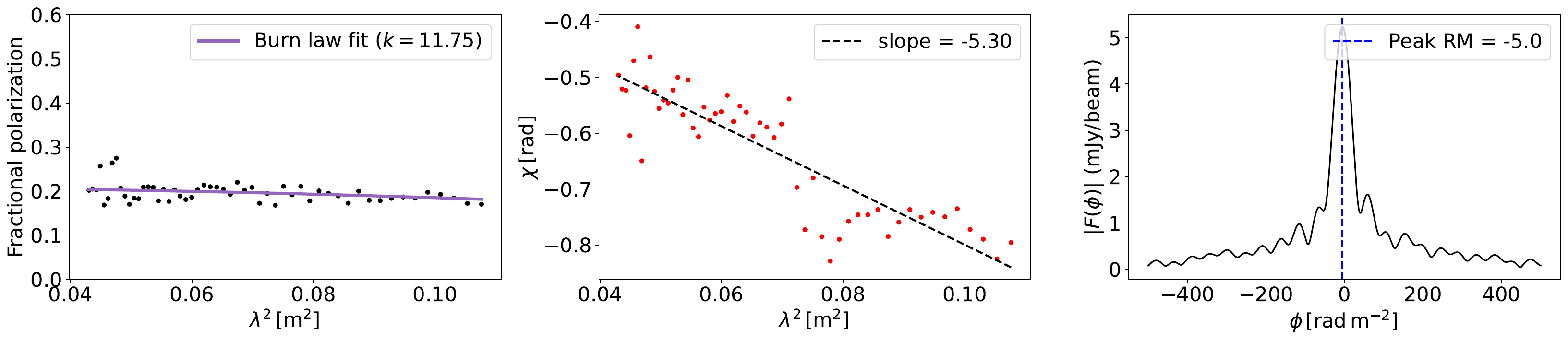}
    \caption{The polarization behaviour of example LOS across NGC $1044$. Left column: fractional polarization versus $\lambda^2$. \oldrev{The solid line represents the Burn Law, $k$, fit.} Middle column: polarization
angle versus $\lambda^2$ superimposed by a linear fit (black dashed line). Right column: the RM-cleaned Faraday spectra are represented. RM values shown in the legend
of this column indicate the position in Faraday depth of the Faraday spectrum’s highest peak.}
\label{fig: RM FDF}
\end{figure*}

We performed pixel-by-pixel RM synthesis of NGC $1044$ to produce the RM map in Fig. \ref{fig:  RM +burns + DP} (left). The values shown in this map represent the Faraday depth corresponding to the highest peak of the cleaned Faraday spectrum. Parts of the tails are not present in all of the image channels at $>4\sigma$, which is why the full extent of the tails is not visible in the final RM map. This ensures that the maximum Faraday depth and resolution are as high as possible.  We present plots of the wavelength dependence of \oldrev{polarization} fraction and angle, and goodness of fit for the peak RM fitting, for example lines of sight \oldrev{chosen at random} in Fig. \ref{fig: RM FDF}. \oldrev{With the Faraday depth resolution of $53$ rad m$^{-2}$ that we have, we investigated what fraction of pixels were single-peaked or otherwise in RM. We defined a pixel as `single-peaked' if there were no other significant (above $3$ rms) peaks in the FDF spectrum reaching at least $20$ per cent of the amplitude of the highest peak. With this definition and Faraday resolution, we found that only $0.6$ per cent (or $24$) pixels were multi-peaked. We tried varying the rms cut and percentage height in this definition and always found that the number of pixels classed as `multi-peaked' was less than $1$ per cent. Most lines of sight are therefore consistent with a single dominant Faraday peak at the resolution of the observations, although additional unresolved Faraday complexity may be present below the Faraday-depth resolution. The small number of pixels showing Faraday complexity are concentrated in regions  N$1$ and S$3$ of Fig. \ref{fig: I maps}.} 

\begin{figure*}
    \includegraphics[width=\linewidth]{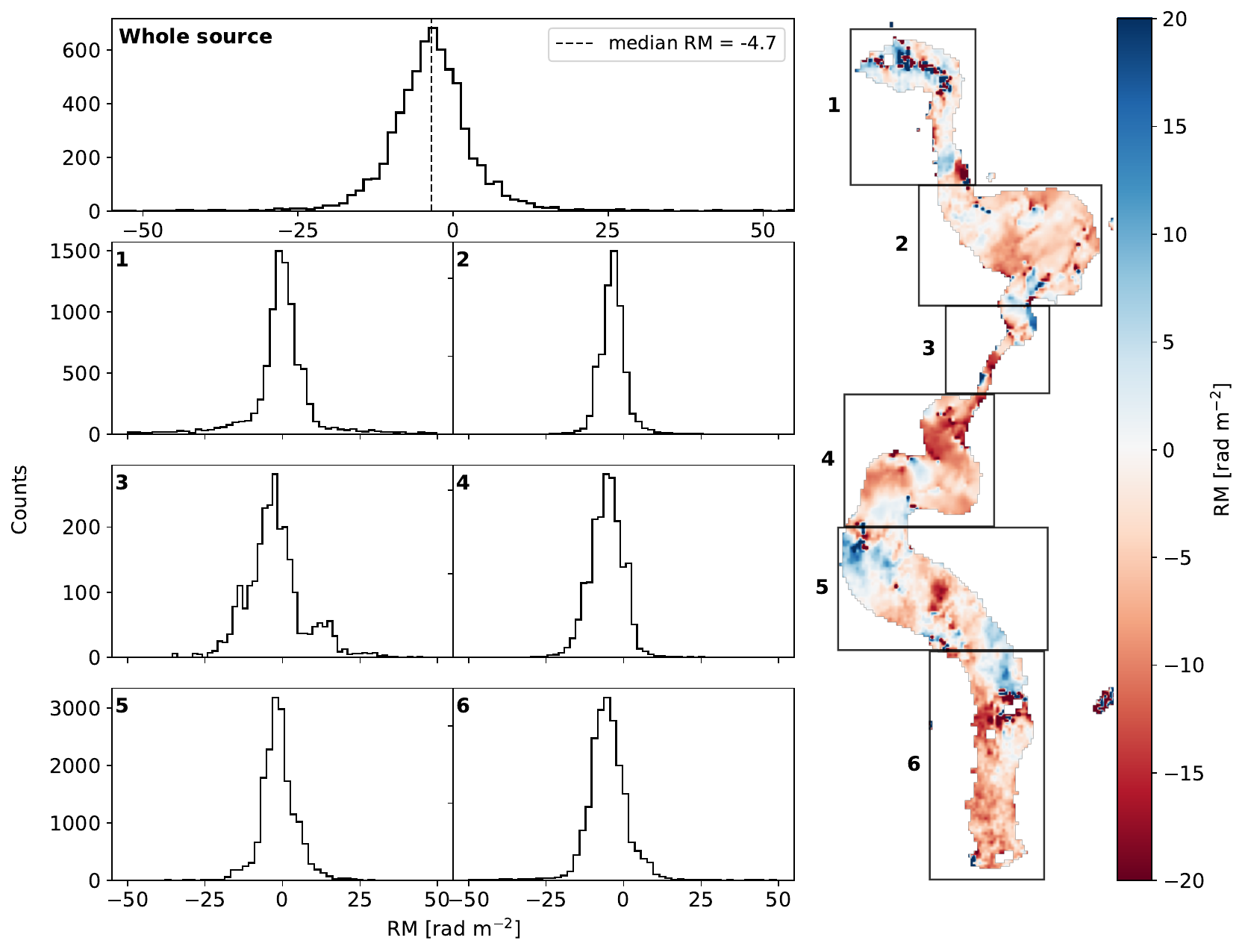}
    \caption{Left: \oldrev{RM distributions of NGC $1044$ across the whole source and in six box regions. }Right: RM map overlaid with the box regions used to compute the histograms on the left.}
    \label{fig: RM hists in regions}
\end{figure*}

The range of RM values for NGC $1044$ is small, see Fig. \ref{fig: RM hists in regions}. The median RM value is $-4.7$ rad m$^{-2}$ and the majority of RM values are between $-20$ and $+20$ rad m$^{-2}$. The resolution of the Faraday spectrum (the RMSF) is too low to resolve the intrinsic and Galactic contribution of $-4.8 \pm 5.7$ rad m$^{-2}$ \citep{2022Hutschenreuter}. However, the variation in RM across the source cannot be fully explained by the Galactic foreground alone. The observed RM fluctuations occur on angular scales comparable to the source size. Galactic RM variations are expected to be smooth on these scales, so the observed structure instead indicates the presence of a local screen from the
galaxy group and/or interactions between NGC $1044$ and that group. 

There are no clear large-scale radial trends of the RM with distance. However, there are regions with moderately high RM to the north and south of the jet base, which have opposite sign, indicating a difference in the dominant direction of an ordered $B$ field component. There is some evidence, especially in the southern tail, that the RM changes sign at the locations of jet bends. We analysed the spatial variation of the RM structure by calculating $<$RM$>$ and the RM dispersion, $\sigma_{\rm RM}$, in $6$ box regions across the source (shown in Fig. \ref{fig: RM hists in regions}). \oldrev{The uncertainty on $<$RM$>$ was calculated as the standard deviation of RM values in the box divided by the square root of the number of independent beams in the region, $\sqrt{N_{\mathrm{beam}}}$. }

To \oldrev{calculate $\sigma_{\rm RM}$}, we first looked at the shapes of the RM distribution in each region, to see if there were any differences between regions and to decide on the best method to quantify $\sigma_{\rm RM}$. The RM distributions are non-Gaussian, so we determined that the best way to compute $\sigma_{\rm RM}$ was to use the median absolute deviation (MAD). The MAD measures the statistical dispersion on the RM whilst being resilient to outlying high value pixels, making it a more suitable method for our data than the standard deviation as the spread of RM values is low. \oldrev{We multiplied the measured MAD values by $1.48$ so they could be used as consistent estimator of the standard deviation of a Gaussian distribution.}

\oldrev{We made a first-order correction on the $\sigma_{\rm RM}$ calculated from the \oldrev{scaled} MAD, by subtracting the fitting error, $\sigma_{\rm fit}$ in quadrature, to give $\sigma_{\rm RM} = \sqrt{\sigma_{\rm RM,MAD}^2-\sigma_{\rm fit}^2}$ \citep[see e.g.][]{2008Laing_3c31_magnetic}. This correction was small with $\sigma_{\rm fit}$ ranging from $0.46$ to $2.96$ rad m$^{-2}$.}

We quantified the uncertainty on  $\sigma_{\rm RM}$ by using bootstrapping resampling with replacement. For each region, we generated $10,000$ bootstrap resamples of equal size to the RM distribution of the region. The MAD was recomputed for each resample and the standard error of the resulting bootstrap was returned. To account for correlated pixels within the beam, we scaled the standard error by $\sqrt{N_{\mathrm{pix}} / N_{\mathrm{beam}}}$, where $N_{\mathrm{pix}}$ is the number of pixels in the region. The resulting $<$RM$>$  and $\sigma_{\rm RM}$ profiles are shown in Fig. \ref{fig:RM, sigma RM profiles}. 

\begin{figure}
    \centering
    \includegraphics[width=\linewidth]{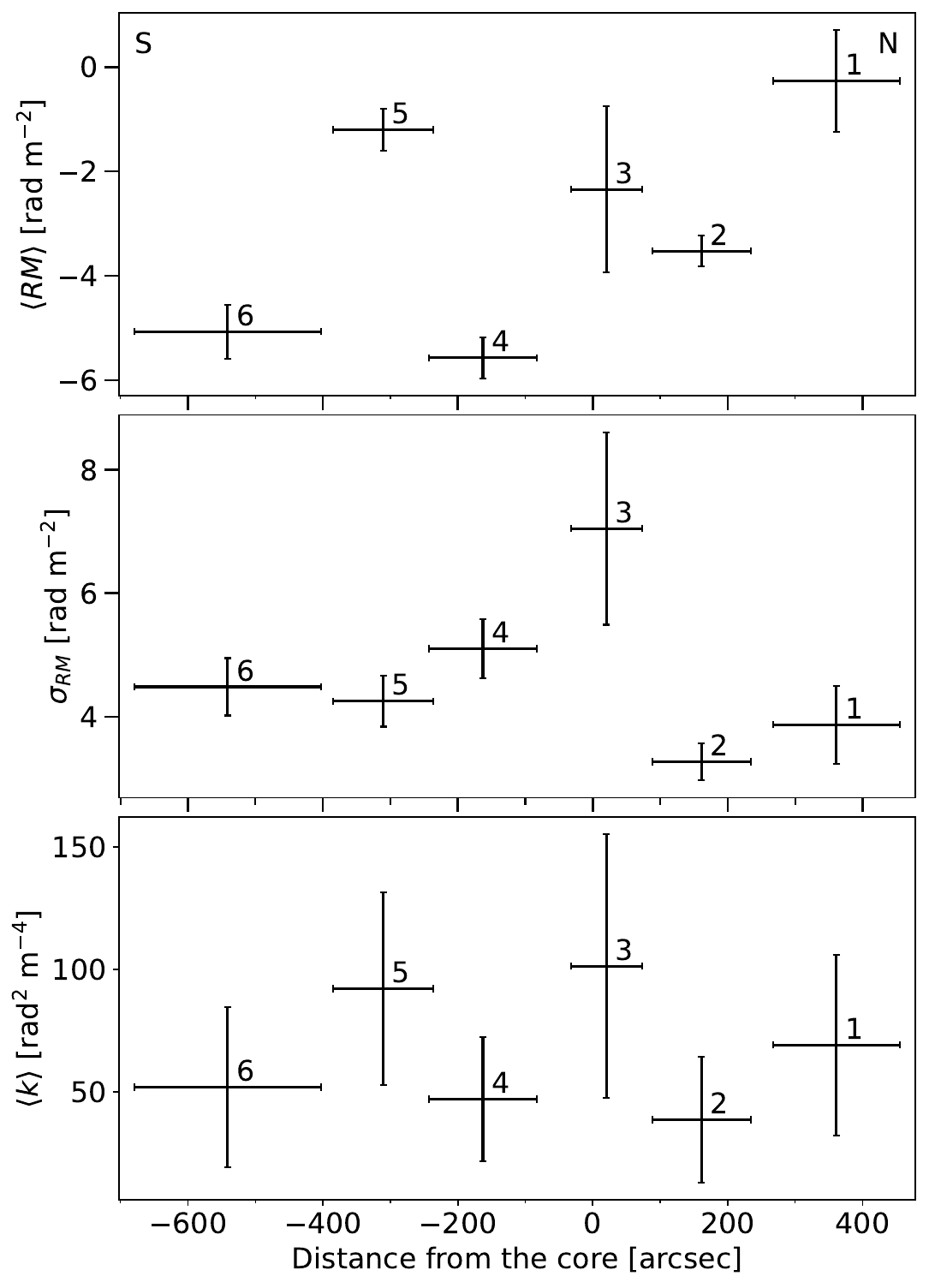}
    \caption{\oldrev{Variation of $\langle RM \rangle$ (top), $\sigma_{\rm RM}$ (middle) and $\langle k \rangle$ (bottom) with distance from the core of NGC $1044$. In each panel the horizontal errorbars represent the box width. The vertical errorbars on $\langle RM \rangle$  and $\langle k \rangle$ represent the standard error on the mean value. The uncertainty on  $\sigma_{\rm RM}$ is described in Section \ref{RM results}. } }
    \label{fig:RM, sigma RM profiles}
\end{figure}

The mean $\sigma_{\rm RM}$ across all of the boxes is \oldrev{$4.7 \pm 0.5$} rad m$^{-2}$. As indicated by the RM map, there are \oldrev{no clear large-scale trends of RM with distance}.  The central region (Region $3$ of Fig. \ref{fig: RM hists in regions}) seems to have a very different RM distribution than the other regions. This is also reflected by a higher $\sigma_{\rm RM}$ value. We cannot say for certain what is driving this, but one possibility is that the RM structure of the inner jets is complex, containing multiple structures with some that are unresolved.

\begin{figure}
    \centering
    \includegraphics[width=0.9\linewidth]{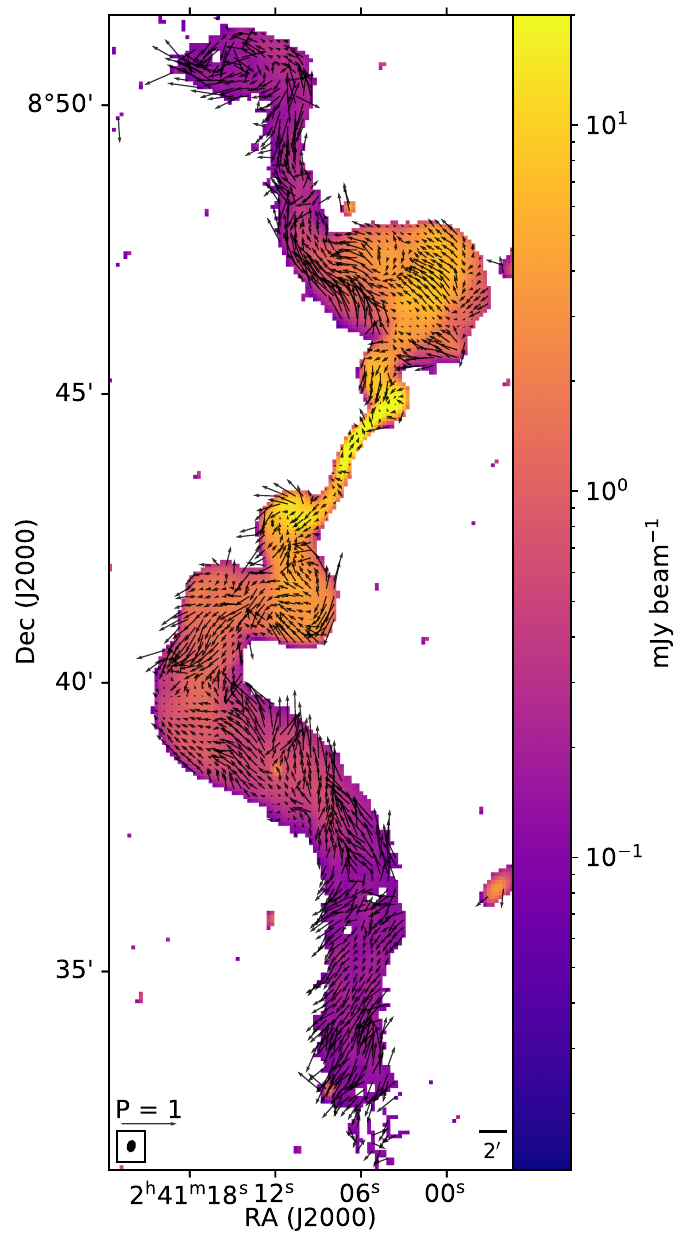}
    \caption{\rev{The apparent magnetic field vectors, $(\chi_0 + \pi/2)  + RM\lambda^2$, where $\chi_0$ is the observed $E$ vector position angle and $\lambda^2=0.05$. The vector lengths are proportional to the fractional linear \oldrev{polarization}. The colour-bar is the L-band surface brightness, measured from the total intensity image. }}
    \label{fig: b vectors}
\end{figure}

Fig. \ref{fig: b vectors} shows the apparent $B$ direction of NGC $1044$, corrected for RM at the central frequency of the L-band maps ($1.28$ GHz or $\lambda^2=0.05$m). At the base of the jets, either side of the core, $B$ is perpendicular to the jet flow, indicating a toroidal magnetic field structure.  The $B$ field in the north lobe is perpendicular to the jet flow along the high surface brightness region at the centre. At the northern lobe boundary, $\vec{B}$ is directed out to the environment. However, at the base of the northern lobe, $\vec{B}$ is parallel to the edge. Moving toward the tails, $\vec{B}$ becomes parallel to the edges of the jets. At the end of the visible emission of the northern tail in this map, $\vec{B}$ converges at the tip.


\subsubsection{Structure Function}
To assess the the two-dimensional spatial fluctuations in RM, we used the RM structure function, $S$, given by \citet{1984Simonetti_StructureFunc, 1996Minter_structureFunc}:
\begin{equation}
    S(r)=\langle [RM(r+r')-RM(r')]^2 \rangle
\end{equation}
where $r$ and $r'$ are vectors and $\langle \rangle$ is an average over $r'$.

The structure function is useful for studying small-scale spatial variations in RM by removing any constant contributions \citep{1984Simonetti_StructureFunc}. If the electron density is uniform (see Eq. \ref{equation: RM}), then $S$ can be used to study the power spectrum of the magnetic field directly. If this assumption is not true, $S$ can still be used to assess fluctuations in electron density and magnetic field strength on different scales \citep{2003Enblin+Vogt_StructureFunc,2008Laing_3c31_magnetic}.  On small scales, fluctuations smaller than the beam size can be smoothed. \oldrev{This  can suppress the amplitude of $S$ at small separations.} On larger scales, $S$ is limited by the size and geometry of the RM-emitting region (i.e. the lobe) \oldrev{because there are fewer independent measurements per bin}. We indicate the narrowest width of the source in region with a vertical dashed line. Beyond this, $S$  becomes increasingly influenced by edge effects and difficult to interpret.

\oldrev{The structure function has a positive noise bias, which is expected to be of the form $2\sigma_{\rm fit}^2$, for random, uncorrelated noise where $\sigma_{\rm fit}$ is the rms error on the RM in the region \citep{2008Laing_3c31_magnetic}. We correct for this bias by subtracting $2\sigma_{\rm fit}^2$ from the raw structure function values. }

\begin{figure}
    \centering
    \includegraphics[width=\linewidth]{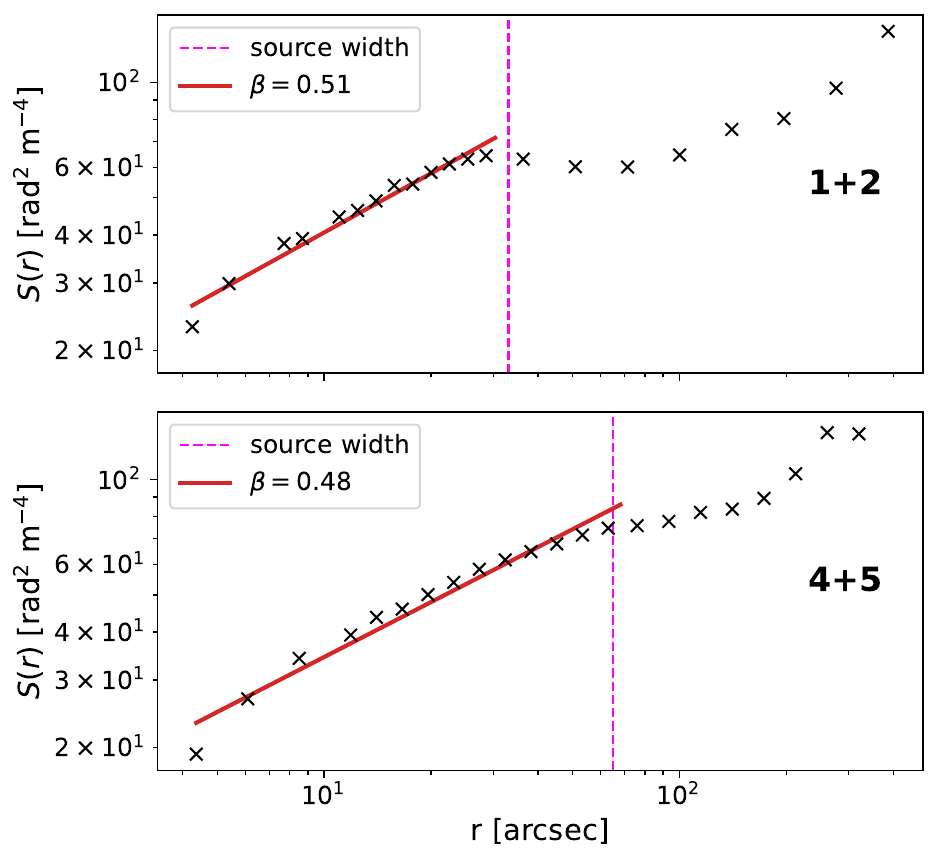}
    \caption{\oldrev{Rotation measure structure function computed in two regions, made using a combination of boxes defined in Fig. \ref{fig:RM, sigma RM profiles}. The vertical dashed line represents the average smallest width of the source in the combined region.}}
    \label{fig:SF}
\end{figure}

\oldrev{Given that $\sigma_{\rm RM}$ does not change much across the source (see \ref{fig:RM, sigma RM profiles}), we decided to compute $S$ in two larger regions. These were formed by combining regions $1$ and $2$ and regions $4$ and $5$ defined in Fig. \ref{fig: RM hists in regions}.  Fig. \ref{fig:SF} shows $S$ in these two regions. Region $3$ was excluded due to its high value of $\sigma_{\rm RM}$. For both combined regions, the bias correction was small, with  $\sigma_{\rm fit}=1.32$ and $1.12$ rad m$^{-2}$ for region $1+2$ and region $4+5$ respectively.} In general, the structure functions initially follow a power-law \oldrev{and increase with distance} until they reach a local maximum, typically on scales equal to the width of the source in the region considered. After this peak, the evolution of the structure function differs by region. \oldrev{However, as discussed above, $S$ is poorly constrained at these separations, making its large-scale behaviour difficult to interpret without simulations.}  

The observed flattening of the structure function at large scales has been observed before in observations and simulations \citep{2008Laing_3c31_magnetic, 2011espinosa, 2012Guidettti_B20755,2024Jerrim_FRII_RM_Sim}. Some find this change in gradient is a result of the jet interacting with its environment during source
expansion \citep{2011espinosa}. Others attribute this to ICM turbulence \citep{2008Laing_3c31_magnetic,2010Guidetti3c449, 2011_Guidetti}. Most recently, \cite{2024Jerrim_FRII_RM_Sim} found that the shape of the jet cocoon (or RM window) influences the RM  structure function the most, but that after the turnover the environment (density, magnetic field structure) influences its behaviour.

 We fitted power laws to each structure function up to the point where they break by measuring the power-law index gradient between points and declaring a break if the gradient changed by more than $50$ per cent.  The slope of the power law, $\beta$, was then calculated up to this point. The true shape of the RM power spectrum  is expected to  be a broken or cut-off power law \citep{2008Laing_3c31_magnetic, 2012Guidettti_B20755}, but such modelling is beyond the scope of this paper. We can, however, compare the relative differences in $\beta$ between regions. $\beta$ is \oldrev{very similar for both regions, measuring at $0.51$ for region $1+2$ and $0.48$ for region $4+5$. Assuming an RM power spectrum that has a power law form $\hat{C}(f_\perp)=f_\perp^{-q}$ for all spatial frequencies, $f_\perp$, these correspond to RM power spectrum indices, $q$, of $2.51$ and $2.48$ respectively \citep[given that $q=\beta +2 $, see e.g. Section B$1$ of ][]{2008Laing_3c31_magnetic}. As has been found for other tailed FRIs \citep{2008Laing_3c31_magnetic,2010Guidetti3c449}, these values are lower than the Kolmogorov value of $q=11/3$ expected for both hydrodynamic turbulence \citep{1941Kolmogorov} and the magnetohydrodynamic cascade model of \cite{1997Goldreich_Sridhar}.}  
\subsubsection{De\oldrev{polarization}}

If the thermal plasma is mixed with the emitting material, or if there are variations of foreground RM within the beam, the emission tends to
de\oldrev{polarize} with increasing wavelength. One way to  characterise the dependence of the degree of \oldrev{polarization} on wavelength, $P(\lambda)$, is through the Burn law \citep{1966Burn}, given by:
\begin{equation}
    P(\lambda)=P(0)e^{-k\lambda^4}
\end{equation}
where $P(0)$ is the intrinsic value of the degree of \oldrev{polarization}, $k=2|\nabla RM|^2\sigma^2$ \oldrev{in the case of foreground rotation where the RM varies smoothly across the beam)}, $\sigma=8$ln$(2)^{-1/2}$FWHM. A larger value of $k$ corresponds to stronger de\oldrev{polarization}. In reality, the dependence of de\oldrev{polarization} on wavelength will not always follow the Burn law because there is not one single de\oldrev{polarization} scale. \oldrev{\cite{2008Laing_3c31_magnetic} showed that this \rev{functional form} gives a good approximation to the degree of polarization in the short-wavelength (or low depolarization) \rev{limit for a smooth variation of foreground rotation.}}

Fig. \ref{fig:  RM +burns + DP} \oldrev{(right)} shows the Burn law map  from $0.91-1.44$ GHz, computed from a weighted least-squares fit to the relation $\ln P(\lambda) = \ln P(0) - k\lambda^4$. The mean value of $k$ is $70$ rad$^2$m$^{-4}$.  We include only pixels that have a reduced chi-squared, $\chi^2_{\rm \nu}$, less than $2$ for the Burn law fit;\oldrev{ this corresponds to $93$ per cent of the total pixels.} This is why some pixels in the RM map are missing from the de\oldrev{polarization} map. The most de\oldrev{polarized} parts of the source are the centre of the northern tail, the northern inner  bends and patches of the southern tail. We note that the strongly de\oldrev{polarized} emission is not located at the edges of the source, where it would be seen as individual pixels at the boundaries of the emission where the signal-to-noise ratio is low. Additionally, these areas of highest de\oldrev{polarization} roughly correspond to the areas of lowest fractional linear \oldrev{polarization} in Fig. \ref{figure: frac pol}. There is also some spatial correlation between regions where the  RM magnitude suddenly reverses and high de\oldrev{polarization}.



\section{Discussion}\label{Discussion}


\oldrev{We have presented two new MeerKAT observations at L ($1.28$ GHz) and S-band ($2.62$ GHz) of the tailed FRI radio galaxy NGC $1044$ and studied its spectropolarimetric properties. In this section we place these results in the context of other tailed FRIs,  particularly  $3$C$31$ \citep{2008Laing_3c31_VLA} and  $3$C$449$  \citep{Katz-Stone_1997_3c499,1999Feretti3C449,2026Ricci_3c449}, which are also in group environments and have similar morphologies to NGC $1044$. We first discuss the sound crossing time, expansion speed and inferred jet power before relating the rotation measure properties to that of external environment. }

\subsection{Source age and expansion speed}\label{sec: discussion:source age and epxansion speed}

The spectral index of NGC $1044$ steepens as the radio plasma propagates out, as expected from particle ageing. This behaviour is consistent with numerous FRI sources \citep[see e.g.][]{1999Parma_specage}. There are no obvious asymmetries between the spectral index evolution in the north and south tails. This is also true for $3$C$31$ but not for $3$C$449$, which shows strong asymmetry \citep[][]{Katz-Stone_1997_3c499,1999Feretti3C449, 2026Ricci_3c449}.
Our best estimate of $\tau_{\rm sp}$ is $45 $ Myrs for $B=7.94 \times 10^{-10}$ T, $\alpha_{\rm inj}=0.5$ and the JP model \citep{1973JPmodel} (see case $3$ in Section \ref{section:spectral ageing}).  This is broadly consistent with both $3$C$449$ and $3$C$31$, given \oldrev{their respective sizes (see Table \ref{Table: spec age, tcs and jet powers})}.

FRI sources have typically been found to be older than their spectral ages \citep{19972Eilek_spec_age,1992Andernach,2002Parma,2003Croston_3C449}. This can be due to the true oldest plasma being below the surface brightness detection limit or in-situ particle acceleration which would alter the shape of the synchrotron spectrum. \oldrev{To assess whether the spectral age of NGC$1044$ is representative of the true source age, we compute the sound-crossing time, $\tau_{\rm cs}$ \citep{2013Wykes}, which is the time taken for the oldest radio plasma to reach its observed size by propagating at the local sound speed. Since the sound speed is the slowest possible propagation speed for pressure-driven expansion, we consider $\tau_{\rm cs}$  as an upper limit for the dynamical age, $\tau_{\rm dyn}$. }  Making the crude assumption of a constant expansion speed for the tip of the jet/tail, $\tau_{\rm dyn}$ can be \rev{estimated} by: 
\begin{equation}
    \tau_{\rm dyn} = \frac{l}{v_{\rm exp}}
\end{equation}
where $l$ is the source size and $v_{\rm exp}$ is the expansion speed. 

The dynamical age can be \oldrev{re-written} in terms of  $\tau_{\rm cs}$ and the average Mach number, $\mathcal{M}$: 
\begin{equation}
    \tau_{\rm dyn} = \frac{l}{\mathcal{M}c_{\rm s}}=\frac{\tau_{\rm cs}}{\mathcal{M}}
\end{equation}
where $c_{\rm s}$ \oldrev{is the sound speed in the X-ray emitting ambient
medium},  given by\rev{:}
\begin{equation}
    c_{\rm s} =\sqrt{\frac{\gamma kT}{\mu m_{\rm AMU}}}
\end{equation}
\oldrev{with} $\gamma$ the adiabatic index, $k$ the Boltzmann constant, $T$  the temperature of the gaseous medium, $\mu$  the mean molecular mass and $m_{\rm AMU}$ the atomic mas unit. Using $kT=1.13$ keV, taken from Table $3$ of \cite{2008Croston_XMM}, \oldrev{and} $\gamma=4/3$, we estimate $c_{\rm s}= 493 $ km s$^{-1}$. Estimating the distance travelled by the radio plasma to the north and south as $238$ and $374$ kpc yields $\tau_{\rm cs, N}=474$ Myrs and $\tau_{\rm cs, S}=743$ Myrs, respectively. Taking the mean of the north and south, $\tau_{\rm cs, avg}=608.5$ Myrs.


If we assume that $\tau_{\rm sp}$ is equal to $\tau_{\rm dyn}$ (only true in the scenario when no in-situ particle acceleration has occurred), we can derive $\mathcal{M}$:
\begin{equation}
    \mathcal{M} = \frac{\tau_{\rm cs}}{\tau_{\rm sp}}
\end{equation}

Section~\ref{section:spectral ageing} showed that $\tau_{\rm sp}$ depends on the assumed particle content and whether the source is in equipartition.\oldrev{ For $\tau_{\rm sp} \approx 45$ Myrs}, we calculate Mach numbers of $\mathcal{M}_{\rm N}=10.5$ and $\mathcal{M}_{\rm S}=16.5$. These correspond to expansion speeds of $v_{\rm exp,N}=10.5\times10^{-3}c$ and $v_{\rm exp,S}=16.5\times10^{-3}c$ for the northern and southern tails, respectively. 

\oldrev{In Table \ref{Table: spec age, tcs and jet powers} we compare the average Mach number and other properties of NGC$1044$ with that of $3$C$31$ and $3$C$449$. The average Mach number of NGC $1044$ is comparable to the magnetically-dominated and particle-dominated models of $3$C$449$ \citep{2026Ricci_3c449}, but a factor of $\sim2$ larger than $3$C$31$ \citep{2018Heesen_3c31}. Reducing our Mach number to be consistent with} $3$C$31$ would require a lower magnetic field strength. It is possible that our case $3$ $B$ value is slightly overestimated, since it is based on the mean of the magnetic-field profile. This was necessary to obtain a single $B$ field estimate of the source in order to model the spectral age, but in reality the electrons will spend more of their lifetime at lower values. Another possibility is that $B$ is somewhere  between the case $2$ and $3$ values, but to retain pressure balance with the surrounding external medium, $\kappa$ would then need to be greater.


Here we test whether there is a $B$ value for which the two ages could be reconciled. The maximum $\tau_{\rm sp}$ occurs at $B=B_{\rm CMB}/\sqrt{3}=3.34 \times 10^{-10}$ T. This value for $B$ is within the parameter space already explored in Section \ref{section:spectral ageing}. For this B, we calculate a maximum spectral age of $t_{\rm max}=120.6$ Myrs.  This value is very similar to the upper limit for $\tau_{\rm sp}$ we derived in Section \ref{section:spectral ageing} and remains much smaller than  $\tau_{\rm cs,avg} = 608.5$ Myrs.

In summary, to reconcile $\tau_{\rm sp}$ and $\tau_{\rm cs}$, it is likely that a combination of undetected older plasma, re-acceleration and a sub-equipartition magnetic field strength in a proton-dominated model is needed.

\subsection{Jet Power}

\oldrev{In this section we use the spectral age (Section \ref{section:spectral ageing}) and sound-crossing (Section \ref{sec: discussion:source age and epxansion speed}) time to estimate the jet power, $Q$, of NGC $1044$. The total internal energy of the source is defined as: }
\begin{equation}
    E_{\rm tot} = (U_{\rm R} + U_{\rm NR} + U_{\rm B}) \times V
    \label{equation total e of radio source}
\end{equation}
where $V$ is the total volume of the source. 

\oldrev{$Q$ is given by:}
\begin{equation}
    Q = \frac{E_{\rm tot} + P_{\rm ext}V}{\tau}
    \label{eq:jet power}
\end{equation}
\oldrev{where $P_{\rm ext}V$ is the work done to push against the surrounding medium in order to expand the radio lobe to its current size and} $\tau$ is the source age.

\oldrev{We use Eq. \ref{eq:jet power} to calculate $Q$ assuming $B=7.94\times10^{-10}$ T (Case $3$), using two estimates of the source age ($\tau_{\rm sp}$ and  $\tau_{\rm cs}$) and two estimates of $E_{\rm tot}$, yielding $4$ estimates of $Q$.  First we assume equipartition (see Section \ref{section:spectral ageing}) to estimate the minimum total energy. Under equipartition, Eq. \ref{equation total e of radio source} becomes:} 
\begin{equation}
E_{\rm min}=2U_{\rm B}V
\label{eq:min energy}
\end{equation}

We then compare this with a \oldrev{pressure-balanced} model that includes non-radiating
particles, adopting $\kappa=15.8$ (Section
\ref{section:spectral ageing}) and estimating $U_{\rm R}$ by
summing over the regions shown in Fig.~\ref{fig:Liz regions}. 

\begin{enumerate}[label=\roman*)]

\item $Q$ using the spectral age $\tau_{\rm sp}=45$ Myr:

The equipartition assumption yields
$Q_{\rm min,sp}=8.89\times10^{35}$ W
($8.89\times10^{42}$ erg\,s$^{-1}$).
Including non-radiating particles increases the inferred jet power to
$Q_{\rm sp}=2.86\times10^{37}$ W
($2.86\times10^{44}$ erg\,s$^{-1}$).

\item $Q$ using the sound-crossing time
$\tau_{\rm cs,avg}=608.5$ Myr:

The equipartition assumption yields
$Q_{\rm min,cs,avg}=6.58\times10^{35}$ W
($6.58\times10^{42}$ erg\,s$^{-1}$),
while including non-radiating particles gives
$Q_{\rm cs,avg}=2.12\times10^{36}$ W
($2.12\times10^{43}$ erg\,s$^{-1}$).

\end{enumerate}

\oldrev{As discussed in Section \ref{sec: discussion:source age and epxansion speed}, $\tau_{\rm cs}$ likely represents an upper limit to the true source age, and hence produces a lower limit on $Q$. The true value of $Q$ is therefore expected to lie between  $Q_{\rm sp}$ and $Q_{\rm cs,avg}$ a range consistent with that of other tailed FRIs (see Table \ref{Table: spec age, tcs and jet powers}).} 

\begin{table*}
    \centering
    \begin{tabularx}{\textwidth}{ l X c c c c c c c c l }

        \hline
       Source & $B$ model & \shortstack{$B$ \\ ($\times 10^{-10}$ T)} & \shortstack{ $\tau_{\rm sp}$ \\(Myrs)} & \shortstack{ $\tau_{\rm ad}$ \\  (Myrs)} & \shortstack{$\tau_{\rm cs, avg}$ \\ (Myrs)} & $\mathcal{M}$& \shortstack{$Q_{\rm cs}$ \\ ($\times 10^{36}$ W)} &  \shortstack{$Q_{\rm sp}$ \\ ($\times 10^{36}$ W)} & \shortstack{$Q_{\rm other}$ \\ ($\times 10^{36}$ W)} & Refs \\
       \hline

       NGC$1044$ & Pressure-balance  &$7.94$ & $45$ & -- & $608.5$ & $13.5$ & $2.12$ & $28.6$ & -- &This work\\
       
       \multirow{3}{*}{3C$449$} & Equipartition & 2.3& 150 & -- & 522.5  & 3.5 & -- & -- & \multirow{3}{*}{4.57} & \multirow{3}{*}{$1,2$} \\ & Magnetically-dominated & 12  & 35 & -- & 522.5  & 14.9  & -- & -- & & \\ & Particle-dominated & 0.2 & 65  & -- & 522.5  & 8  & -- & -- & & \\
       
       $3$C$31$  & Pressure-balance &-- &-- & $200$& $1000$& $5$& --& --& $9-14$  & $3,4$\\
       \hline
    \end{tabularx}
    \caption{\oldrev{Comparison of the dynamical properties of NGC $1044$ to $3$C$31$ and $3$C$449$. The columns, in order, give: the source name, the model to determine $B$ where relevant, $B$, spectral age ($\tau_{\rm sp}$), advection timescale ($\tau_{\rm ad}$), average sound-crossing timescale ($\tau_{\rm cs,avg}$), Mach number ($\mathcal{M}$), jet power estimated from $\tau_{\rm cs,avg}$ ($Q_{\rm cs}$), jet power estimated from $\tau_{\rm sp}$ ($Q_{\rm sp}$), and alternative jet-power estimates reported in the literature ($Q_{\rm other}$). References: 1) \protect \cite{2026Ricci_3c449}, 2) \protect \cite{2015Nemmen}, 3) \protect \cite{2018Heesen_3c31}, 4) \protect \cite{2002Laing_dynamic}.}
    \label{Table: spec age, tcs and jet powers}}
\end{table*}

\subsection{\oldrev{Polarization} interpretation}
We presented the first \oldrev{polarization} analysis of NGC $1044$, using the L-band MeerKAT map. The fractional linear \oldrev{polarization} and $B$ field structure of NGC $1044$ are very similar to $3$C$449$ \citep{1999Feretti3C449} and $3$C$31$ \citep{2008Laing_3c31_VLA}. In all three sources, minimal \oldrev{polarization} is found at the centre of the tails, whilst the edges are highly \oldrev{polarized}.  The magnetic field of the three sources is \oldrev{predominantly} perpendicular to the jet flow but is parallel to the edges of the tails. \cite{laing2002_3c31_vmodel} suggested a model for $3$C$31$ where the magnetic field structure can be divided into three parts: inner, flaring and  outer regions.  In general the inner regions tend to be unresolved. In the outer regions, the radial field vanishes and the toroidal component becomes dominant. This results in the magnetic field being parallel to the edges in the tails. \oldrev{Similar behaviour has since been observed in a number of FRIs \citep{2014Laing_Bridle}}. The outer regions of NGC $1044$ are consistent with this interpretation.

\begin{figure}
    \centering
    \includegraphics[width=\linewidth]{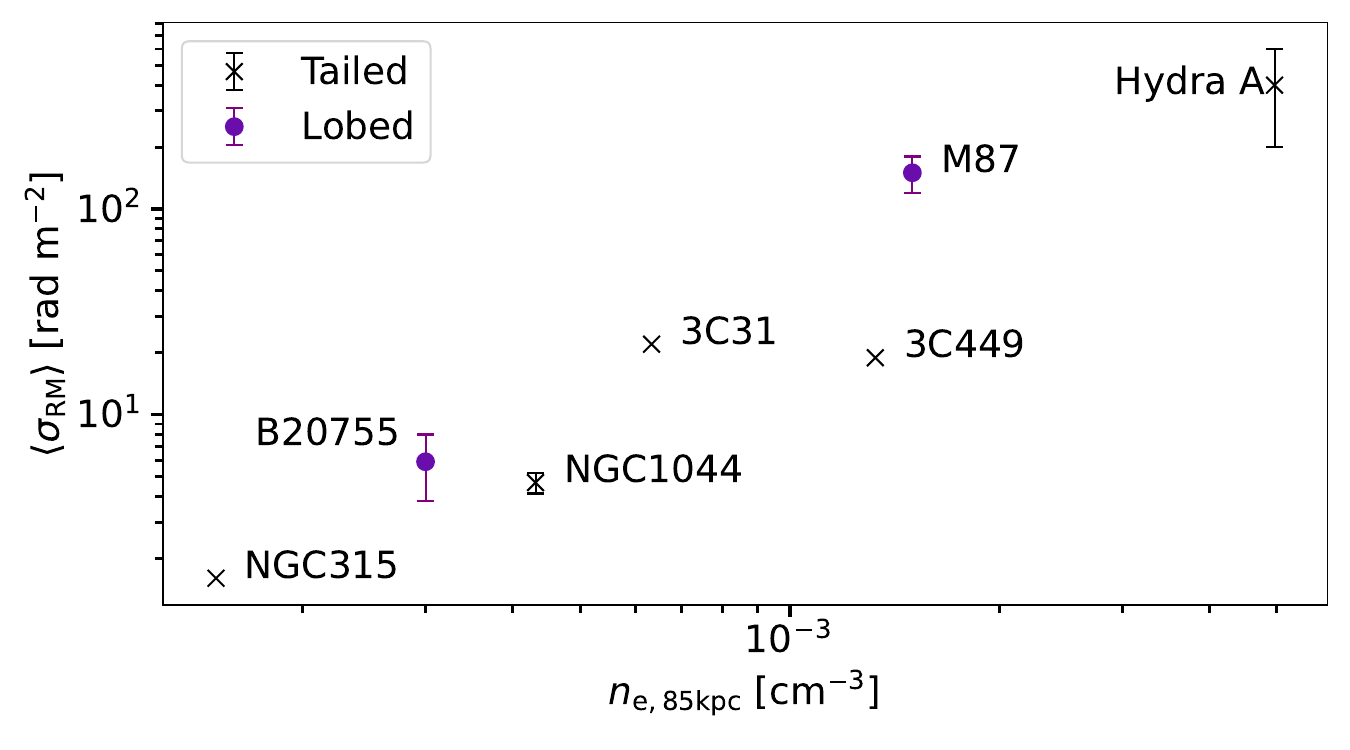}
    \caption{Average $\sigma_{\rm RM}$ versus electron density at $85$ kpc (the lobe midpoint of NGC$1044$) for a variety of FRIs. Tailed and lobed sources are indicated by triangles and circles respectively.  Data sources for NGC$315$: \citep{2006Laing_RMNGC315,2008Croston_XMM}, B$2 0755+37$: \citep{2012Guidettti_B20755}, NGC$1044$: \citep[][this work]{2008Croston_XMM}, $3$C$31$: \citep{2008Laing_3c31_magnetic,2014Croston3C31}, $3$C$449$: \citep{2008Croston_XMM, 2010Guidetti3c449}, M$87$: \citep{2016Algaba_RMM87, 2026_M87_Xrism} and Hydra A: \citep{2001David,2014Croston3C31, 2023Baido_RM_HydraA}. }
    
    \label{fig:sigma RM v density for multiple FRIs}
\end{figure}

To study the interaction of NGC$1044$ with its environment we examined its RM structure. Here we discuss what the RM structure tells us about the environment of NGC$1044$ and how this compares to other FRI radio galaxies. The spread of RM values for NGC$1044$ is relatively small ($-20<$RM$<20$ rad m$^{-2}$, $\langle \sigma_{\rm RM} \rangle = 4.7 \pm 0.5$  rad m$^{-2}$).   \oldrev{NGC$1044$ does not show a clear large-scale trend in its RM structure with distance from the centre. We do not observe the symmetric decrease in RM or $\sigma_{\rm RM}$ amplitude with distance from the nucleus  seen in $3$C$449$ \citep{1999Feretti3C449, 2010Guidetti3c449} or the strong asymmetry between the tails seen in $3$C$31$ \citep{2008Laing_3c31_magnetic}.} \rev{This appears to be consistent with our tentative orientation constraint (see Section \ref{section: morph}) that the jets of NGC $1044$ are likely being viewed side-on. In this scenario, we would not expect to see asymmetry in RM fluctuations. However, it is difficult to be certain of this given the very low RM amplitude.} We find that the RM values of NGC $1044$ are more similar to that of FRIs which are in sparse group environments such as  NGC$315$ \citep{2006Laing_NGC315} and B$2 0755+37$ \citep{2012Guidettti_B20755},  like NGC $1044$ \citep{2008Croston_XMM}, rather than central galaxies in rich groups  like 3C$31$ and 3C$449$  \citep[][]{2008Laing_3c31_magnetic, 2010Guidetti3c449}. We investigate the potential relationship between the average scatter about the rotation measure, $\langle \sigma_{\rm RM} \rangle$, and electron density, $n_{\rm e}$, at $85$kpc (the  lobe mid-point of NGC$1044$) in Fig. \ref{fig:sigma RM v density for multiple FRIs} for a sample of FRIs in group or cluster environments. We use the quoted $\langle \sigma_{\rm RM} \rangle$ values where stated in the literature, otherwise we derived them from the published $\sigma_{\rm RM}$ profiles.  We note here that although $85$kpc is the lobe mid-point of NGC $1044$, this will not necessarily represent the lobe mid-point of the other FRI sources, especially those classified as giant radio galaxies (NGC $315$ and  $3$C$31$). We considered testing the same relationship at larger distances but the X-ray environment of NGC $1044$ is only constrained out to $100$ kpc. In addition, the results of Fig. \ref{fig:sigma RM v density for multiple FRIs} do not show a systematic trend with physical size. 

With these values we find a strong correlation between $\langle \sigma_{\rm RM} \rangle$ and $n_{\rm e, 85kpc}$, which has previously been observed by \cite{2006Dolag} and \cite{2012Guidettti_B20755}. Sources in a richer group or cluster environment tend to have higher $\langle \sigma_{\rm RM} \rangle$. A correlation between environment density and $\langle \sigma_{\rm RM} \rangle$ implies that the surrounding plasma generates the Faraday rotation. However, this relationship is unable to distinguish between models where the dominant contribution is from the undisturbed intergalactic medium (IGM) at large distances or from compressed material close to the lobes \citep{2012Guidettti_B20755}. Nevertheless, this appears to show that high-quality rotation measure information for FRI radio galaxies could be used to make inferences about environmental density for systems where direct environmental measurements are unavailable.

In terms of the Faraday screen itself, RM and $\sigma_{\rm RM}$ do not follow  a clear \oldrev{large-scale} relationship with radius (see Fig. \ref{fig:RM, sigma RM profiles}). \oldrev{We observed a  high value of $ \langle \sigma_{\rm RM} \rangle$ in the central region (box $3$), this may be caused by increased density and  magnetic field fluctuations  associated with the denser galaxy-scale environment, which has a core radius of $13.3$ arcsec \citep{2008Croston_XMM}. The relatively constant $\sigma_{\rm RM}$ at larger distances could be associated with the more extended group-scale gas component \citep[with a core radius of $416$ arcsec,][]{2008Croston_XMM}. This is suggestive of a foreground Faraday screen in which the central enhancement in $\sigma_{\rm RM}$ traces the denser gas associated with the host galaxy, while the outer regions trace density and magnetic field fluctuations within the intragroup medium, in a similar manner to $3$C$449$ \citep{2010Guidetti3c449}, but for lower densities and field strengths. However, the Faraday screen could also be influenced by  interactions between the radio source and its environment.} 

\section{Conclusions}
We have presented two new MeerKAT observations of NGC $1044$ at $1.28$ and $2.62$ GHz. We performed spectral and \oldrev{polarization} analysis of the jets and tails, to the highest spatial resolution to date. Our main conclusions are as follows:
\begin{enumerate}
    \item We confirmed the presence of extended tails extending $>300$ kpc from the core.
    \item The tails show strong spectral steepening, as expected, with a very flat $\alpha$ at the base of the jets.
    \item We determined a spectral age of $\tau \approx 45 $ Myrs \oldrev{using the JP model \citep{1973JPmodel}, \rev{assuming} an internal energy budget that is dominated by non-radiating particles, $B=7.94 \times 10^{-10}$ T and $\alpha_{\rm inj}=0.5$}.
    \item We determined the sound crossing time to be $608.5$ Myrs, which if equated to the spectral age, requires an average expansion  Mach  number of $\mathcal{M} \approx 13$ over the source lifetime.
    \item Since plausible expansion speeds are likely to require  $\mathcal{M}$ to be $\sim2$ times smaller, the true source age is likely to be between the spectral age and the sound crossing time.
    \item  The amplitude of the \oldrev{polarization} rotation measure of NGC$1044$ is consistent other FRIs in sparse environments. We find a strong positive correlation between $\langle \sigma_{\rm RM} \rangle$ and environmental density, supporting work by \cite{2006Dolag} and \cite{2012Guidettti_B20755}.
    \item There are \oldrev{no  clear large-scale radial relationships between RM or $\sigma_{\rm RM}$ and distance from the jet launch site. \rev{This behaviour is consistent with either environmental interactions affecting the Faraday screen or a passive foreground screen with a relatively flat $\sigma_{\rm RM}$ profile.} We do, however, observe a higher value of $\sigma_{\rm RM}$ in the inner region (box $3$) which may be caused by increased density and magnetic field fluctuations associated with the denser galaxy-scale environment. }
\end{enumerate}

\section*{Acknowledgements}
LC acknowledges support from the UK Research \& Innovation (UKRI) Science and Technology Facilities Council (STFC) for a  studentship [grant number ST/Y509449/1]. JHC acknowledges the support of UKRI STFC under grant [ST/X001164/1]. MJH thanks UKRI STFC for support [ST/Y001249/1]. BM acknowledges support from UKRI STFC for an Ernest Rutherford Fellowship [grant number ST/Z510257/1].

\oldrev{We would like to thank the referee, Robert Laing, for their insightful comments which have improved the quality of this paper.}

This research made use of the University of Hertfordshire high-performance computing facility and the LOFAR-UK computing facility located at the University of Hertfordshire and supported by STFC [ST/P000096/1].

The MeerKAT telescope is operated by the South African Radio Astronomy Observatory, which is a facility of the National Research Foundation, an agency of the Department of Science and Innovation.
This work has made use of the “MPIfR S-band receiver system” designed, constructed and maintained by funding of the MPI für Radioastronomy and the Max-Planck-Society.

LOFAR is the Low Frequency Array designed and constructed by ASTRON. It has observing, data processing, and data storage facilities in several countries, which are owned by various parties (each with their own funding sources), and which are collectively operated by the ILT foundation under a joint scientific policy. The ILT resources have benefited from the following recent major funding sources: CNRS-INSU, Observatoire de Paris and Université d'Orléans, France; BMBF, MIWF-NRW, MPG, Germany; Science Foundation Ireland (SFI), Department of Business, Enterprise and Innovation (DBEI), Ireland; NWO, The Netherlands; The Science and Technology Facilities Council, UK; Ministry of Science and Higher Education, Poland; The Istituto Nazionale di Astrofisica (INAF), Italy.

This research made use of the Dutch national e-infrastructure with support of the SURF Cooperative (e-infra 180169) and the LOFAR e-infra group. The Jülich LOFAR Long Term Archive and the German LOFAR network are both coordinated and operated by the Jülich Supercomputing Centre (JSC), and computing resources on the supercomputer JUWELS at JSC were provided by the Gauss Centre for Supercomputing e.V. (grant CHTB00) through the John von Neumann Institute for Computing (NIC).

\section*{Data Availability}
\oldrev{The image products presented in this paper are publicly available at \url{https://github.com/lucy-clews/NGC1044-MeerKAT-data-products}. Measurement sets and image cubes can be supplied upon request.}
\appendix



\bibliographystyle{mnras}
\bibliography{bib} 

@software{2020Heywood,
       author = {{Heywood}, Ian},
        title = "{oxkat: Semi-automated imaging of MeerKAT observations}",
 howpublished = {Astrophysics Source Code Library, record ascl:2009.003},
         year = 2020,
        month = sep,
          eid = {ascl:2009.003},
       adsurl = {https://ui.adsabs.harvard.edu/abs/2020ascl.soft09003H}
}

@ARTICLE{2013astropy,
       author = {{Astropy Collaboration} and {Robitaille}, Thomas P. and {Tollerud}, Erik J. and {Greenfield}, Perry and {Droettboom}, Michael and {Bray}, Erik and {Aldcroft}, Tom and {Davis}, Matt and {Ginsburg}, Adam and {Price-Whelan}, Adrian M. and {Kerzendorf}, Wolfgang E. and {Conley}, Alexander and {Crighton}, Neil and {Barbary}, Kyle and {Muna}, Demitri and {Ferguson}, Henry and {Grollier}, Fr{\'e}d{\'e}ric and {Parikh}, Madhura M. and {Nair}, Prasanth H. and {Unther}, Hans M. and {Deil}, Christoph and {Woillez}, Julien and {Conseil}, Simon and {Kramer}, Roban and {Turner}, James E.~H. and {Singer}, Leo and {Fox}, Ryan and {Weaver}, Benjamin A. and {Zabalza}, Victor and {Edwards}, Zachary I. and {Azalee Bostroem}, K. and {Burke}, D.~J. and {Casey}, Andrew R. and {Crawford}, Steven M. and {Dencheva}, Nadia and {Ely}, Justin and {Jenness}, Tim and {Labrie}, Kathleen and {Lim}, Pey Lian and {Pierfederici}, Francesco and {Pontzen}, Andrew and {Ptak}, Andy and {Refsdal}, Brian and {Servillat}, Mathieu and {Streicher}, Ole},
        title = "{Astropy: A community Python package for astronomy}",
      journal = {\aap},
         year = 2013,
        month = oct,
       volume = {558},
          eid = {A33},
        pages = {A33},
          doi = {10.1051/0004-6361/201322068},
archivePrefix = {arXiv},
       eprint = {1307.6212},
 primaryClass = {astro-ph.IM},
       adsurl = {https://ui.adsabs.harvard.edu/abs/2013A&A...558A..33A}
}

@INPROCEEDINGS{2007CASA,
       author = {{McMullin}, J.~P. and {Waters}, B. and {Schiebel}, D. and {Young}, W. and {Golap}, K.},
        title = "{CASA Architecture and Applications}",
    booktitle = {Astronomical Data Analysis Software and Systems XVI},
         year = 2007,
       editor = {{Shaw}, R.~A. and {Hill}, F. and {Bell}, D.~J.},
       series = {Astronomical Society of the Pacific Conference Series},
       volume = {376},
        month = oct,
        pages = {127},
       adsurl = {https://ui.adsabs.harvard.edu/abs/2007ASPC..376..127M}
}

@ARTICLE{2018Cubical,
       author = {{Kenyon}, J.~S. and {Smirnov}, O.~M. and {Grobler}, T.~L. and {Perkins}, S.~J.},
        title = "{CUBICAL - fast radio interferometric calibration suite exploiting complex optimization}",
      journal = {\mnras},
         year = 2018,
        month = aug,
       volume = {478},
       number = {2},
        pages = {2399-2415},
          doi = {10.1093/mnras/sty1221},
archivePrefix = {arXiv},
       eprint = {1805.03410},
 primaryClass = {astro-ph.IM},
       adsurl = {https://ui.adsabs.harvard.edu/abs/2018MNRAS.478.2399K}
}

@INPROCEEDINGS{2022Shadems,
       author = {{Smirnov}, Oleg M. and {Heywood}, Ian and {Perkins}, Simon J. and {van Rooyen}, Ruby},
        title = "{ShadeMS: Rapid Plotting of Big Radio Interferometry Data}",
    booktitle = {Astronomical Data Analysis Software and Systems XXX},
         year = 2022,
       editor = {{Ruiz}, Jose Enrique and {Pierfedereci}, Francesco and {Teuben}, Peter},
       series = {Astronomical Society of the Pacific Conference Series},
       volume = {532},
        month = jul,
        pages = {385},
       adsurl = {https://ui.adsabs.harvard.edu/abs/2022ASPC..532..385S}
}

@ARTICLE{2014wsclean,
       author = {{Offringa}, A.~R. and {McKinley}, B. and {Hurley-Walker}, N. and {Briggs}, F.~H. and {Wayth}, R.~B. and {Kaplan}, D.~L. and {Bell}, M.~E. and {Feng}, L. and {Neben}, A.~R. and {Hughes}, J.~D. and {Rhee}, J. and {Murphy}, T. and {Bhat}, N.~D.~R. and {Bernardi}, G. and {Bowman}, J.~D. and {Cappallo}, R.~J. and {Corey}, B.~E. and {Deshpande}, A.~A. and {Emrich}, D. and {Ewall-Wice}, A. and {Gaensler}, B.~M. and {Goeke}, R. and {Greenhill}, L.~J. and {Hazelton}, B.~J. and {Hindson}, L. and {Johnston-Hollitt}, M. and {Jacobs}, D.~C. and {Kasper}, J.~C. and {Kratzenberg}, E. and {Lenc}, E. and {Lonsdale}, C.~J. and {Lynch}, M.~J. and {McWhirter}, S.~R. and {Mitchell}, D.~A. and {Morales}, M.~F. and {Morgan}, E. and {Kudryavtseva}, N. and {Oberoi}, D. and {Ord}, S.~M. and {Pindor}, B. and {Procopio}, P. and {Prabu}, T. and {Riding}, J. and {Roshi}, D.~A. and {Shankar}, N. Udaya and {Srivani}, K.~S. and {Subrahmanyan}, R. and {Tingay}, S.~J. and {Waterson}, M. and {Webster}, R.~L. and {Whitney}, A.~R. and {Williams}, A. and {Williams}, C.~L.},
        title = "{WSCLEAN: an implementation of a fast, generic wide-field imager for radio astronomy}",
      journal = {\mnras},
         year = 2014,
        month = oct,
       volume = {444},
       number = {1},
        pages = {606-619},
          doi = {10.1093/mnras/stu1368},
archivePrefix = {arXiv},
       eprint = {1407.1943},
 primaryClass = {astro-ph.IM},
       adsurl = {https://ui.adsabs.harvard.edu/abs/2014MNRAS.444..606O}
}

@INPROCEEDINGS{2022Tricolour,
       author = {{Hugo}, Benjamin V. and {Perkins}, S. and {Merry}, B. and {Mauch}, T. and {Smirnov}, O.~M.},
        title = "{Tricolour: An Optimized SumThreshold Flagger for MeerKAT}",
    booktitle = {Astronomical Data Analysis Software and Systems XXX},
         year = 2022,
       editor = {{Ruiz}, Jose Enrique and {Pierfedereci}, Francesco and {Teuben}, Peter},
       series = {Astronomical Society of the Pacific Conference Series},
       volume = {532},
        month = jul,
        pages = {541},
          doi = {10.48550/arXiv.2206.09179},
archivePrefix = {arXiv},
       eprint = {2206.09179},
 primaryClass = {astro-ph.IM},
       adsurl = {https://ui.adsabs.harvard.edu/abs/2022ASPC..532..541H}
}

@ARTICLE{2022HeywoodMightee,
       author = {{Heywood}, I. and {Jarvis}, M.~J. and {Hale}, C.~L. and {Whittam}, I.~H. and {Bester}, H.~L. and {Hugo}, B. and {Kenyon}, J.~S. and {Prescott}, M. and {Smirnov}, O.~M. and {Tasse}, C. and {Afonso}, J.~M. and {Best}, P.~N. and {Collier}, J.~D. and {Deane}, R.~P. and {Frank}, B.~S. and {Hardcastle}, M.~J. and {Knowles}, K. and {Maddox}, N. and {Murphy}, E.~J. and {Prandoni}, I. and {Randriamampandry}, S.~M. and {Santos}, M.~G. and {Sekhar}, S. and {Tabatabaei}, F. and {Taylor}, A.~R. and {Thorat}, K.},
        title = "{MIGHTEE: total intensity radio continuum imaging and the COSMOS/XMM-LSS Early Science fields}",
      journal = {\mnras},
         year = 2022,
        month = jan,
       volume = {509},
       number = {2},
        pages = {2150-2168},
          doi = {10.1093/mnras/stab3021},
archivePrefix = {arXiv},
       eprint = {2110.00347},
 primaryClass = {astro-ph.GA},
       adsurl = {https://ui.adsabs.harvard.edu/abs/2022MNRAS.509.2150H}
}

@software{2025polkat,
       author = {{Hughes}, Andrew K. and {Cowie}, Fraser J. and {Heywood}, Ian and {Hugo}, Ben},
        title = "{polkat: Semi-automate full polarization of MeerKAT observations}",
 howpublished = {Astrophysics Source Code Library, record ascl:2502.026},
         year = 2025,
        month = feb,
          eid = {ascl:2502.026},
       adsurl = {https://ui.adsabs.harvard.edu/abs/2025ascl.soft02026H}
}

@ARTICLE{2024TaylorA,
       author = {{Taylor}, A.~R. and {Legodi}, L.~S.},
        title = "{A MeerKAT Polarization Survey of Southern Calibration Sources}",
      journal = {\aj},
         year = 2024,
        month = jun,
       volume = {167},
       number = {6},
          eid = {273},
        pages = {273},
          doi = {10.3847/1538-3881/ad4150},
archivePrefix = {arXiv},
       eprint = {2405.04131},
 primaryClass = {astro-ph.GA},
       adsurl = {https://ui.adsabs.harvard.edu/abs/2024AJ....167..273T}
}

@ARTICLE{1966Burn,
       author = {{Burn}, B.~J.},
        title = "{On the depolarization of discrete radio sources by Faraday dispersion}",
      journal = {\mnras},
         year = 1966,
        month = jan,
       volume = {133},
        pages = {67},
          doi = {10.1093/mnras/133.1.67},
       adsurl = {https://ui.adsabs.harvard.edu/abs/1966MNRAS.133...67B}
}

@ARTICLE{2022Hutschenreuter,
       author = {{Hutschenreuter}, S. and {Anderson}, C.~S. and {Betti}, S. and {Bower}, G.~C. and {Brown}, J. -A. and {Br{\"u}ggen}, M. and {Carretti}, E. and {Clarke}, T. and {Clegg}, A. and {Costa}, A. and {Croft}, S. and {Van Eck}, C. and {Gaensler}, B.~M. and {de Gasperin}, F. and {Haverkorn}, M. and {Heald}, G. and {Hull}, C.~L.~H. and {Inoue}, M. and {Johnston-Hollitt}, M. and {Kaczmarek}, J. and {Law}, C. and {Ma}, Y.~K. and {MacMahon}, D. and {Mao}, S.~A. and {Riseley}, C. and {Roy}, S. and {Shanahan}, R. and {Shimwell}, T. and {Stil}, J. and {Sobey}, C. and {O'Sullivan}, S.~P. and {Tasse}, C. and {Vacca}, V. and {Vernstrom}, T. and {Williams}, P.~K.~G. and {Wright}, M. and {En{\ss}lin}, T.~A.},
        title = "{The Galactic Faraday rotation sky 2020}",
      journal = {\aap},
         year = 2022,
        month = jan,
       volume = {657},
          eid = {A43},
        pages = {A43},
          doi = {10.1051/0004-6361/202140486},
archivePrefix = {arXiv},
       eprint = {2102.01709},
 primaryClass = {astro-ph.GA},
       adsurl = {https://ui.adsabs.harvard.edu/abs/2022A&A...657A..43H}
}

@ARTICLE{2005BrentjensRMsynth,
       author = {{Brentjens}, M.~A. and {de Bruyn}, A.~G.},
        title = "{Faraday rotation measure synthesis}",
      journal = {\aap},
         year = 2005,
        month = oct,
       volume = {441},
       number = {3},
        pages = {1217-1228},
          doi = {10.1051/0004-6361:20052990},
archivePrefix = {arXiv},
       eprint = {astro-ph/0507349},
 primaryClass = {astro-ph},
       adsurl = {https://ui.adsabs.harvard.edu/abs/2005A&A...441.1217B}
}

@software{2020RMTools,
       author = {{Purcell}, C.~R. and {Van Eck}, C.~L. and {West}, J. and {Sun}, X.~H. and {Gaensler}, B.~M.},
        title = "{RM-Tools: Rotation measure (RM) synthesis and Stokes QU-fitting}",
 howpublished = {Astrophysics Source Code Library, record ascl:2005.003},
         year = 2020,
        month = may,
          eid = {ascl:2005.003},
archivePrefix = {ascl},
       eprint = {2005.003},
       adsurl = {https://ui.adsabs.harvard.edu/abs/2020ascl.soft05003P}
}

@ARTICLE{2002Rieger,
       author = {{Rieger}, F.~M. and {Mannheim}, K.},
        title = "{Particle acceleration in rotating and shearing jets from AGN}",
      journal = {\aap},
         year = 2002,
        month = dec,
       volume = {396},
        pages = {833-846},
          doi = {10.1051/0004-6361:20021457},
archivePrefix = {arXiv},
       eprint = {astro-ph/0210286},
 primaryClass = {astro-ph},
       adsurl = {https://ui.adsabs.harvard.edu/abs/2002A&A...396..833R}
}

@ARTICLE{2013HarwoodBRATS,
       author = {{Harwood}, Jeremy J. and {Hardcastle}, Martin J. and {Croston}, Judith H. and {Goodger}, Joanna L.},
        title = "{Spectral ageing in the lobes of FR-II radio galaxies: new methods of analysis for broad-band radio data}",
      journal = {\mnras},
         year = 2013,
        month = nov,
       volume = {435},
       number = {4},
        pages = {3353-3375},
          doi = {10.1093/mnras/stt1526},
archivePrefix = {arXiv},
       eprint = {1308.4137},
 primaryClass = {astro-ph.CO},
       adsurl = {https://ui.adsabs.harvard.edu/abs/2013MNRAS.435.3353H}
}

@ARTICLE{2015Harwood,
       author = {{Harwood}, Jeremy J. and {Hardcastle}, Martin J. and {Croston}, Judith H.},
        title = "{Spectral ageing in the lobes of cluster-centre FR II radio galaxies}",
      journal = {\mnras},
         year = 2015,
        month = dec,
       volume = {454},
       number = {4},
        pages = {3403-3422},
          doi = {10.1093/mnras/stv2194},
archivePrefix = {arXiv},
       eprint = {1509.06757},
 primaryClass = {astro-ph.GA},
       adsurl = {https://ui.adsabs.harvard.edu/abs/2015MNRAS.454.3403H}
}

@ARTICLE{1973JPmodel,
       author = {{Jaffe}, W.~J. and {Perola}, G.~C.},
        title = "{Dynamical Models of Tailed Radio Sources in Clusters of Galaxies}",
      journal = {\aap},
         year = 1973,
        month = aug,
       volume = {26},
        pages = {423},
       adsurl = {https://ui.adsabs.harvard.edu/abs/1973A&A....26..423J}
}

@ARTICLE{1962KP,
       author = {{Kardashev}, N.~S.},
        title = "{Nonstationarity of Spectra of Young Sources of Nonthermal Radio Emission}",
      journal = {\sovast},
         year = 1962,
        month = dec,
       volume = {6},
        pages = {317},
       adsurl = {https://ui.adsabs.harvard.edu/abs/1962SvA.....6..317K}
}

@BOOK{1970KP,
       author = {{Pacholczyk}, A.~G.},
        title = "{Radio astrophysics. Nonthermal processes in galactic and extragalactic sources}",
         year = 1970,
       adsurl = {https://ui.adsabs.harvard.edu/abs/1970ranp.book.....P}
}

@ARTICLE{2025Mukherjee,
       author = {{Mukherjee}, Dipanjan},
        title = "{Jet Feedback on kpc Scales: A Review}",
      journal = {Galaxies},
         year = 2025,
        month = sep,
       volume = {13},
       number = {5},
          eid = {102},
        pages = {102},
          doi = {10.3390/galaxies13050102},
archivePrefix = {arXiv},
       eprint = {2506.03888},
 primaryClass = {astro-ph.GA},
       adsurl = {https://ui.adsabs.harvard.edu/abs/2025Galax..13..102M}
}

@ARTICLE{Barkus2022,
       author = {{Barkus}, B. and {Croston}, J.~H. and {Piotrowska}, J. and {Mingo}, B. and {Best}, P.~N. and {Hardcastle}, M.~J. and {Mostert}, R.~I.~J. and {R{\"o}ttgering}, H.~J.~A. and {Sabater}, J. and {Webster}, B. and {Williams}, W.~L.},
        title = "{The application of ridgelines in extended radio source cross-identification}",
      journal = {MNRAS},
         year = 2022,
        month = jan,
       volume = {509},
       number = {1},
        pages = {1-15},
          doi = {10.1093/mnras/stab2952},
archivePrefix = {arXiv},
       eprint = {2110.05254},
 primaryClass = {astro-ph.GA},
       adsurl = {https://ui.adsabs.harvard.edu/abs/2022MNRAS.509....1B}
}

@ARTICLE{1998pysynch,
       author = {{Hardcastle}, M.~J. and {Birkinshaw}, M. and {Worrall}, D.~M.},
        title = "{Magnetic field strengths in the hotspots of 3C 33 and 111.}",
      journal = {\mnras},
         year = 1998,
        month = mar,
       volume = {294},
        pages = {615-621},
          doi = {10.1111/j.1365-8711.1998.01159.x10.1046/j.1365-8711.1998.01159.x},
archivePrefix = {arXiv},
       eprint = {astro-ph/9709228},
 primaryClass = {astro-ph},
       adsurl = {https://ui.adsabs.harvard.edu/abs/1998MNRAS.294..615H}
}

@ARTICLE{2014Croston3C31,
       author = {{Croston}, J.~H. and {Hardcastle}, M.~J.},
        title = "{The particle content of low-power radio galaxies in groups and clusters}",
      journal = {\mnras},
         year = 2014,
        month = mar,
       volume = {438},
       number = {4},
        pages = {3310-3321},
          doi = {10.1093/mnras/stt2436},
archivePrefix = {arXiv},
       eprint = {1312.5183},
 primaryClass = {astro-ph.HE},
       adsurl = {https://ui.adsabs.harvard.edu/abs/2014MNRAS.438.3310C}
}

@ARTICLE{2017Croston,
       author = {{Croston}, J.~H. and {Ineson}, J. and {Hardcastle}, M.~J. and {Mingo}, B.},
        title = "{A new method for finding and characterizing galaxy groups via low-frequency radio surveys}",
      journal = {\mnras},
         year = 2017,
        month = sep,
       volume = {470},
       number = {2},
        pages = {1943-1949},
          doi = {10.1093/mnras/stx1347},
archivePrefix = {arXiv},
       eprint = {1705.09510},
 primaryClass = {astro-ph.GA},
       adsurl = {https://ui.adsabs.harvard.edu/abs/2017MNRAS.470.1943C}
}

@ARTICLE{1995Gudb,
       author = {{Gudbjartsson}, H. and {Patz}, S.},
        title = "{NMR diffusion simulation based on conditional random walk}",
      journal = {IEEE Transactions on Medical Imaging},
         year = 1995,
        month = dec,
       volume = {14},
       number = {4},
        pages = {636-642},
          doi = {10.1109/42.476105},
       adsurl = {https://ui.adsabs.harvard.edu/abs/1995ITMI...14..636G}
}

@ARTICLE{1999Parma_specage,
       author = {{Parma}, P. and {Murgia}, M. and {Morganti}, R. and {Capetti}, A. and {de Ruiter}, H.~R. and {Fanti}, R.},
        title = "{Radiative ages in a representative sample of low luminosity radio galaxies}",
      journal = {\aap},
         year = 1999,
        month = apr,
       volume = {344},
        pages = {7-16},
          doi = {10.48550/arXiv.astro-ph/9812413},
archivePrefix = {arXiv},
       eprint = {astro-ph/9812413},
 primaryClass = {astro-ph},
       adsurl = {https://ui.adsabs.harvard.edu/abs/1999A&A...344....7P}
}

@ARTICLE{2018Heesen_3c31,
       author = {{Heesen}, V. and {Croston}, J.~H. and {Morganti}, R. and {Hardcastle}, M.~J. and {Stewart}, A.~J. and {Best}, P.~N. and {Broderick}, J.~W. and {Br{\"u}ggen}, M. and {Brunetti}, G. and {Chy{\.Z}y}, K.~T. and {Harwood}, J.~J. and {Haverkorn}, M. and {Hess}, K.~M. and {Intema}, H.~T. and {Jamrozy}, M. and {Kunert-Bajraszewska}, M. and {McKean}, J.~P. and {Orr{\'u}}, E. and {R{\"o}ttgering}, H.~J.~A. and {Shimwell}, T.~W. and {Shulevski}, A. and {White}, G.~J. and {Wilcots}, E.~M. and {Williams}, W.~L.},
        title = "{LOFAR reveals the giant: a low-frequency radio continuum study of the outflow in the nearby FR I radio galaxy 3C 31}",
      journal = {\mnras},
         year = 2018,
        month = mar,
       volume = {474},
       number = {4},
        pages = {5049-5067},
          doi = {10.1093/mnras/stx2869},
archivePrefix = {arXiv},
       eprint = {1710.09746},
 primaryClass = {astro-ph.GA},
       adsurl = {https://ui.adsabs.harvard.edu/abs/2018MNRAS.474.5049H}
}

@ARTICLE{1988Morganti,
       author = {{Morganti}, R. and {Fanti}, R. and {Gioia}, I.~M. and {Harris}, D.~E. and {Parma}, P. and {de Ruiter}, H.},
        title = "{Low luminosity radio galaxies : effects of gaseous environment.}",
      journal = {\aap},
         year = 1988,
        month = jan,
       volume = {189},
        pages = {11-26},
       adsurl = {https://ui.adsabs.harvard.edu/abs/1988A&A...189...11M}
}

@ARTICLE{2008Laing_3c31_VLA,
       author = {{Laing}, R.~A. and {Bridle}, A.~H. and {Parma}, P. and {Feretti}, L. and {Giovannini}, G. and {Murgia}, M. and {Perley}, R.~A.},
        title = "{Multifrequency VLA observations of the FR I radio galaxy 3C 31: morphology, spectrum and magnetic field}",
      journal = {\mnras},
         year = 2008,
        month = may,
       volume = {386},
       number = {2},
        pages = {657-672},
          doi = {10.1111/j.1365-2966.2008.13091.x},
archivePrefix = {arXiv},
       eprint = {0803.2597},
 primaryClass = {astro-ph},
       adsurl = {https://ui.adsabs.harvard.edu/abs/2008MNRAS.386..657L}
}

@ARTICLE{19972Eilek_spec_age,
       author = {{Eilek}, J.~A. and {Melrose}, D.~B. and {Walker}, M.~A.},
        title = "{Synchrotron Aging in Filamented Magnetic Fields}",
      journal = {\apj},
         year = 1997,
        month = jul,
       volume = {483},
       number = {1},
        pages = {282-295},
          doi = {10.1086/304204},
       adsurl = {https://ui.adsabs.harvard.edu/abs/1997ApJ...483..282E}
}

@ARTICLE{2003Croston_3C449,
       author = {{Croston}, J.~H. and {Hardcastle}, M.~J. and {Birkinshaw}, M. and {Worrall}, D.~M.},
        title = "{XMM-Newton observations of the hot-gas atmospheres of 3C 66B and 3C 449}",
      journal = {\mnras},
         year = 2003,
        month = dec,
       volume = {346},
       number = {4},
        pages = {1041-1054},
          doi = {10.1111/j.1365-2966.2003.07165.x},
archivePrefix = {arXiv},
       eprint = {astro-ph/0309150},
 primaryClass = {astro-ph},
       adsurl = {https://ui.adsabs.harvard.edu/abs/2003MNRAS.346.1041C}
}

@ARTICLE{1999Feretti3C449,
       author = {{Feretti}, L. and {Perley}, R. and {Giovannini}, G. and {Andernach}, H.},
        title = "{VLA observations of the giant radio galaxy 3C 449}",
      journal = {\aap},
         year = 1999,
        month = jan,
       volume = {341},
        pages = {29-43},
          doi = {10.48550/arXiv.astro-ph/9810305},
archivePrefix = {arXiv},
       eprint = {astro-ph/9810305},
 primaryClass = {astro-ph},
       adsurl = {https://ui.adsabs.harvard.edu/abs/1999A&A...341...29F}
}

@ARTICLE{1992Andernach,
       author = {{Andernach}, H. and {Feretti}, L. and {Giovannini}, G. and {Klein}, U. and {Rossetti}, E. and {Schnaubelt}, J.},
        title = "{The large-scale radio structure of 3C 31 and 3C 449.}",
      journal = {\aaps},
         year = 1992,
        month = may,
       volume = {93},
        pages = {331-357},
       adsurl = {https://ui.adsabs.harvard.edu/abs/1992A&AS...93..331A}
}

@ARTICLE{2002Parma,
       author = {{Parma}, P. and {Murgia}, M. and {de Ruiter}, H.~R. and {Fanti}, R.},
        title = "{The lives of FR I radio galaxies}",
      journal = {\nar},
         year = 2002,
        month = may,
       volume = {46},
       number = {2-7},
        pages = {313-325},
          doi = {10.1016/S1387-6473(01)00201-9},
archivePrefix = {arXiv},
       eprint = {astro-ph/9910254},
 primaryClass = {astro-ph},
       adsurl = {https://ui.adsabs.harvard.edu/abs/2002NewAR..46..313P}
}

@ARTICLE{2003Benson,
       author = {{Benson}, A.~J. and {Bower}, R.~G. and {Frenk}, C.~S. and {Lacey}, C.~G. and {Baugh}, C.~M. and {Cole}, S.},
        title = "{What Shapes the Luminosity Function of Galaxies?}",
      journal = {\apj},
         year = 2003,
        month = dec,
       volume = {599},
       number = {1},
        pages = {38-49},
          doi = {10.1086/379160},
archivePrefix = {arXiv},
       eprint = {astro-ph/0302450},
 primaryClass = {astro-ph},
       adsurl = {https://ui.adsabs.harvard.edu/abs/2003ApJ...599...38B}
}

@ARTICLE{2024harrison_feedback,
       author = {{Harrison}, Chris M. and {Ramos Almeida}, Cristina},
        title = "{Observational Tests of Active Galactic Nuclei Feedback: An Overview of Approaches and Interpretation}",
      journal = {Galaxies},
         year = 2024,
        month = apr,
       volume = {12},
       number = {2},
          eid = {17},
        pages = {17},
          doi = {10.3390/galaxies12020017},
archivePrefix = {arXiv},
       eprint = {2404.08050},
 primaryClass = {astro-ph.GA},
       adsurl = {https://ui.adsabs.harvard.edu/abs/2024Galax..12...17H}
}

@ARTICLE{2012Fabian,
       author = {{Fabian}, A.~C.},
        title = "{Observational Evidence of Active Galactic Nuclei Feedback}",
      journal = {\araa},
         year = 2012,
        month = sep,
       volume = {50},
        pages = {455-489},
          doi = {10.1146/annurev-astro-081811-125521},
archivePrefix = {arXiv},
       eprint = {1204.4114},
 primaryClass = {astro-ph.CO},
       adsurl = {https://ui.adsabs.harvard.edu/abs/2012ARA&A..50..455F}
}

@ARTICLE{F+R1974,
           author = {{Fanaroff}, B.~L. and {Riley}, J.~M.},
            title = "{The morphology of extragalactic radio sources of high and low luminosity}",
          journal = {MNRAS},
             year = 1974,
            month = may,
           volume = {167},
            pages = {31P-36P},
              doi = {10.1093/mnras/167.1.31P},
           adsurl = {https://ui.adsabs.harvard.edu/abs/1974MNRAS.167P..31F}
    }

@ARTICLE{2006Croton,
       author = {{Croton}, Darren J. and {Springel}, Volker and {White}, Simon D.~M. and {De Lucia}, G. and {Frenk}, C.~S. and {Gao}, L. and {Jenkins}, A. and {Kauffmann}, G. and {Navarro}, J.~F. and {Yoshida}, N.},
        title = "{The many lives of active galactic nuclei: cooling flows, black holes and the luminosities and colours of galaxies}",
      journal = {\mnras},
         year = 2006,
        month = jan,
       volume = {365},
       number = {1},
        pages = {11-28},
          doi = {10.1111/j.1365-2966.2005.09675.x},
archivePrefix = {arXiv},
       eprint = {astro-ph/0508046},
 primaryClass = {astro-ph},
       adsurl = {https://ui.adsabs.harvard.edu/abs/2006MNRAS.365...11C}
}

@article{Katz-Stone_1997_3c499,
doi = {10.1086/304661},
url = {https://doi.org/10.1086/304661},
year = {1997},
month = {oct},
publisher = {},
volume = {488},
number = {1},
pages = {146},
author = {Katz-Stone, D. M. and Rudnick, L.},
title = {An Analysis of the Synchrotron Spectrum in the Fanaroff-Riley Type I Galaxy 3C 449},
journal = {The Astrophysical Journal}
}

@ARTICLE{2010Guidetti3c449,
       author = {{Guidetti}, D. and {Laing}, R.~A. and {Murgia}, M. and {Govoni}, F. and {Gregorini}, L. and {Parma}, P.},
        title = "{Structure of the magnetoionic medium around the Fanaroff-Riley Class I radio galaxy 3C 449}",
      journal = {\aap},
         year = 2010,
        month = may,
       volume = {514},
          eid = {A50},
        pages = {A50},
          doi = {10.1051/0004-6361/200913872},
archivePrefix = {arXiv},
       eprint = {1002.0811},
 primaryClass = {astro-ph.CO},
       adsurl = {https://ui.adsabs.harvard.edu/abs/2010A&A...514A..50G}
}

@ARTICLE{2008Laing_3c31_magnetic,
       author = {{Laing}, R.~A. and {Bridle}, A.~H. and {Parma}, P. and {Murgia}, M.},
        title = "{Structures of the magnetoionic media around the Fanaroff-Riley Class I radio galaxies 3C31 and Hydra A}",
      journal = {\mnras},
         year = 2008,
        month = dec,
       volume = {391},
       number = {2},
        pages = {521-549},
          doi = {10.1111/j.1365-2966.2008.13895.x},
archivePrefix = {arXiv},
       eprint = {0809.2411},
 primaryClass = {astro-ph},
       adsurl = {https://ui.adsabs.harvard.edu/abs/2008MNRAS.391..521L}
}

@ARTICLE{2012Guidettti_B20755,
       author = {{Guidetti}, D. and {Laing}, R.~A. and {Croston}, J.~H. and {Bridle}, A.~H. and {Parma}, P.},
        title = "{The magnetized medium around the radio galaxy B2 0755+37: an interaction with the intragroup gas}",
      journal = {\mnras},
         year = 2012,
        month = jun,
       volume = {423},
       number = {2},
        pages = {1335-1350},
          doi = {10.1111/j.1365-2966.2012.20961.x},
archivePrefix = {arXiv},
       eprint = {1203.4582},
 primaryClass = {astro-ph.CO},
       adsurl = {https://ui.adsabs.harvard.edu/abs/2012MNRAS.423.1335G}
}

@ARTICLE{2006Laing_NGC315,
       author = {{Laing}, R.~A. and {Canvin}, J.~R. and {Cotton}, W.~D. and {Bridle}, A.~H.},
        title = "{Multifrequency observations of the jets in the radio galaxy NGC315}",
      journal = {\mnras},
         year = 2006,
        month = may,
       volume = {368},
       number = {1},
        pages = {48-64},
          doi = {10.1111/j.1365-2966.2006.10099.x},
archivePrefix = {arXiv},
       eprint = {astro-ph/0601660},
 primaryClass = {astro-ph},
       adsurl = {https://ui.adsabs.harvard.edu/abs/2006MNRAS.368...48L}
}

@ARTICLE{2020H+C,
       author = {{Hardcastle}, M.~J. and {Croston}, J.~H.},
        title = "{Radio galaxies and feedback from AGN jets}",
      journal = "NAR",
         year = 2020,
        month = jun,
       volume = {88},
          eid = {101539},
        pages = {101539},
          doi = {10.1016/j.newar.2020.101539},
archivePrefix = {arXiv},
       eprint = {2003.06137},
 primaryClass = {astro-ph.HE},
       adsurl = {https://ui.adsabs.harvard.edu/abs/2020NewAR..8801539H}
}

@ARTICLE{1998Eke,
       author = {{Eke}, Vincent R. and {Navarro}, Julio F. and {Frenk}, Carlos S.},
        title = "{The Evolution of X-Ray Clusters in a Low-Density Universe}",
      journal = "APJ",
         year = 1998,
        month = aug,
       volume = {503},
       number = {2},
        pages = {569-592},
          doi = {10.1086/306008},
archivePrefix = {arXiv},
       eprint = {astro-ph/9708070},
 primaryClass = {astro-ph},
       adsurl = {https://ui.adsabs.harvard.edu/abs/1998ApJ...503..569E}
}

@ARTICLE{2020WI,
       author = {{White}, Sarah V. and {Franzen}, Thomas M.~O. and {Riseley}, Chris J. and {Wong}, O. Ivy and {Kapi{\'n}ska}, Anna D. and {Hurley-Walker}, Natasha and {Callingham}, Joseph R. and {Thorat}, Kshitij and {Wu}, Chen and {Hancock}, Paul and {Hunstead}, Richard W. and {Seymour}, Nick and {Swan}, Jesse and {Wayth}, Randall and {Morgan}, John and {Chhetri}, Rajan and {Jackson}, Carole and {Weston}, Stuart and {Bell}, Martin and {For}, Bi-Qing and {Gaensler}, B.~M. and {Johnston-Hollitt}, Melanie and {Offringa}, Andr{\'e} and {Staveley-Smith}, Lister},
        title = "{The GLEAM 4-Jy (G4Jy) Sample: I. Definition and the catalogue}",
      journal = "PASA",
         year = {2020},
        month = jun,
       volume = {37},
          eid = {e018},
        pages = {e018},
          doi = {10.1017/pasa.2020.9},
archivePrefix = {arXiv},
       eprint = {2004.13125},
 primaryClass = {astro-ph.GA},
       adsurl = {https://ui.adsabs.harvard.edu/abs/2020PASA...37...18W}
}

@ARTICLE{2001David,
       author = {{David}, L.~P. and {Nulsen}, P.~E.~J. and {McNamara}, B.~R. and {Forman}, W. and {Jones}, C. and {Ponman}, T. and {Robertson}, B. and {Wise}, M.},
        title = "{A High-Resolution Study of the Hydra A Cluster with Chandra: Comparison of the Core Mass Distribution with Theoretical Predictions and Evidence for Feedback in the Cooling Flow}",
      journal = {\apj},
         year = 2001,
        month = aug,
       volume = {557},
       number = {2},
        pages = {546-559},
          doi = {10.1086/322250},
archivePrefix = {arXiv},
       eprint = {astro-ph/0010224},
 primaryClass = {astro-ph},
       adsurl = {https://ui.adsabs.harvard.edu/abs/2001ApJ...557..546D}
}

@ARTICLE{2013Wykes,
       author = {{Wykes}, Sarka and {Croston}, Judith H. and {Hardcastle}, Martin J. and {Eilek}, Jean A. and {Biermann}, Peter L. and {Achterberg}, Abraham and {Bray}, Justin D. and {Lazarian}, Alex and {Haverkorn}, Marijke and {Protheroe}, Ray J. and {Bromberg}, Omer},
        title = "{Mass entrainment and turbulence-driven acceleration of ultra-high energy cosmic rays in Centaurus A}",
      journal = {\aap},
         year = 2013,
        month = oct,
       volume = {558},
          eid = {A19},
        pages = {A19},
          doi = {10.1051/0004-6361/201321622},
archivePrefix = {arXiv},
       eprint = {1305.2761},
 primaryClass = {astro-ph.HE},
       adsurl = {https://ui.adsabs.harvard.edu/abs/2013A&A...558A..19W}
}

@INPROCEEDINGS{2022Keynon,
       author = {{Kenyon}, Jonathan S. and {Perkins}, Simon and {Smirnov}, Oleg},
        title = "{QuartiCal - Embarrassingly Parallel Calibration of Radio Interferometer Data Using Numba and Dask}",
    booktitle = {Astronomical Data Analysis Software and Systems XXX},
         year = 2022,
       editor = {{Ruiz}, Jose Enrique and {Pierfedereci}, Francesco and {Teuben}, Peter},
       series = {Astronomical Society of the Pacific Conference Series},
       volume = {532},
        month = jul,
        pages = {349},
       adsurl = {https://ui.adsabs.harvard.edu/abs/2022ASPC..532..349K}
}

@ARTICLE{2002Laing_dynamic,
       author = {{Laing}, R.~A. and {Bridle}, A.~H.},
        title = "{Dynamical models for jet deceleration in the radio galaxy 3C 31}",
      journal = {\mnras},
         year = 2002,
        month = nov,
       volume = {336},
       number = {4},
        pages = {1161-1180},
          doi = {10.1046/j.1365-8711.2002.05873.x},
archivePrefix = {arXiv},
       eprint = {astro-ph/0207427},
 primaryClass = {astro-ph},
       adsurl = {https://ui.adsabs.harvard.edu/abs/2002MNRAS.336.1161L}
}

@ARTICLE{2026DR3,
       author = {{Shimwell}, T.~W. and {Hardcastle}, M.~J. and {Tasse}, C. and {Drabent}, A. and {Botteon}, A. and {Williams}, W.~L. and {Best}, P.~N. and {R{\"o}ttgering}, H.~J.~A. and {Br{\"u}ggen}, M. and {Brunetti}, G. and {Callingham}, J.~R. and {Chy{\.z}y}, K.~T. and {Conway}, J.~E. and {De Gasperin}, F. and {Haverkorn}, M. and {Horellou}, C. and {Jackson}, N. and {Miley}, G.~K. and {Morabito}, L.~K. and {Morganti}, R. and {O'Sullivan}, S.~P. and {Schwarz}, D.~J. and {Smith}, D.~J.~B. and {van Weeren}, R.~J. and {Vedantham}, H.~K. and {White}, G.~J. and {Ahmadi}, A. and {Alegre}, L. and {Arias}, M. and {Asabere}, B. and {Bahr-Kalus}, B. and {Barkus}, B. and {Bilicki}, M. and {B{\"o}hme}, L. and {Brentjens}, M. and {Brienza}, M. and {Bomans}, D.~J. and {Bonafede}, A. and {Bonato}, M. and {Bonnassieux}, E. and {Boxelaar}, J.~M. and {Camera}, S. and {Cassano}, R. and {Chilufya}, J. and {Cianfaglione}, M. and {Croston}, J.~H. and {Cuciti}, V. and {Dabhade}, P. and {De Rubeis}, E. and {de Jong}, J.~M.~G.~H.~J. and {Dallacasa}, D. and {Dettmar}, R.~J. and {Duncan}, K.~J. and {Di Gennaro}, G. and {Edler}, H.~W. and {Groeneveld}, C. and {G{\"u}rkan}, G. and {Hajduk}, M. and {Hale}, C.~L. and {Heesen}, V. and {Hoang}, D.~N. and {Hoeft}, M. and {Holties}, H. and {Horton}, M.~A. and {Iacobelli}, M. and {Jamrozy}, M. and {Jarvis}, M.~J. and {Jelic}, V. and {Kadler}, M. and {Kondapally}, R. and {Kunert-Bajraszewska}, M. and {Loose}, M. and {Magliocchetti}, M. and {Ma{\l}ek}, K. and {Manzano}, C. and {McKean}, J.~P. and {Mevius}, M. and {Mingo}, B. and {Miskolczi}, A. and {Misra}, A. and {Mold{\'o}n}, J. and {Nair}, D.~G. and {Nakoneczny}, S.~J. and {Orru}, E. and {Pashapour-Ahmadabadi}, M. and {Pasini}, T. and {Petley}, J. and {Pierce}, J.~C.~S. and {Prandoni}, I. and {Rafferty}, D. and {Rajpurohit}, K. and {Riseley}, C.~J. and {Roberts}, I.~D. and {Sethi}, S. and {Shulevski}, A. and {Stein}, M. and {Stuardi}, C. and {Sweijen}, F. and {ter Veen}, S. and {Timmerman}, R. and {Vaccari}, M. and {Wijnholds}, S.},
        title = "{The LOFAR Two-metre Sky Survey: VII. Third Data Release}",
      journal = {\aap},
         year = 2026,
        month = mar,
       volume = {707},
          eid = {A198},
        pages = {A198},
          doi = {10.1051/0004-6361/202557749},
archivePrefix = {arXiv},
       eprint = {2602.15949},
 primaryClass = {astro-ph.GA},
       adsurl = {https://ui.adsabs.harvard.edu/abs/2026A&A...707A.198S}
}

@ARTICLE{1990Willick,
       author = {{Willick}, Jeffrey A. and {Brodie}, Jean P. and {Bowyer}, Stuart},
        title = "{A Redshift Survey toward a Proposed Void of Galaxies Suggested by the Distribution of Abell Clusters}",
      journal = {\apj},
         year = 1990,
        month = jun,
       volume = {355},
        pages = {393},
          doi = {10.1086/168772},
       adsurl = {https://ui.adsabs.harvard.edu/abs/1990ApJ...355..393W}
}

@ARTICLE{2018Croston,
       author = {{Croston}, J.~H. and {Ineson}, J. and {Hardcastle}, M.~J.},
        title = "{Particle content, radio-galaxy morphology, and jet power: all radio-loud AGN are not equal}",
      journal = {\mnras},
         year = 2018,
        month = may,
       volume = {476},
       number = {2},
        pages = {1614-1623},
          doi = {10.1093/mnras/sty274},
archivePrefix = {arXiv},
       eprint = {1801.10172},
 primaryClass = {astro-ph.GA},
       adsurl = {https://ui.adsabs.harvard.edu/abs/2018MNRAS.476.1614C}
}

@ARTICLE{1978Belle,
       author = {{Bell}, A.~R.},
        title = "{The acceleration of cosmic rays in shock fronts - I.}",
      journal = {\mnras},
         year = 1978,
        month = jan,
       volume = {182},
        pages = {147-156},
          doi = {10.1093/mnras/182.2.147},
       adsurl = {https://ui.adsabs.harvard.edu/abs/1978MNRAS.182..147B}
}

@ARTICLE{1997Goldreich_Sridhar,
       author = {{Goldreich}, P. and {Sridhar}, S.},
        title = "{Magnetohydrodynamic Turbulence Revisited}",
      journal = {\apj},
         year = 1997,
        month = aug,
       volume = {485},
       number = {2},
        pages = {680-688},
          doi = {10.1086/304442},
archivePrefix = {arXiv},
       eprint = {astro-ph/9612243},
 primaryClass = {astro-ph},
       adsurl = {https://ui.adsabs.harvard.edu/abs/1997ApJ...485..680G}
}

@ARTICLE{2026Van_RMTOOls,
       author = {{Van Eck}, Cameron L. and {R. Purcell}, Cormac and {Baidoo}, Lerato and {Thomson}, Alec J.~M. and {Ma}, Yik Ki and {Oberhelman}, Lindsey and {Osinga}, Erik and {Vanderwoude}, Shannon and {West}, Jennifer L. and {Ideguchi}, Shinsuke and {Par{\'e}}, Dylan M. and {Kaczmarek}, Jane F. and {Willis}, Tony and {Akahori}, Takuya and {Anderson}, Craig S. and {Gaensler}, B.~M. and {O'Sullivan}, Shane and {Sun}, Xiaohui and {Amaral}, Ariel D. and {Riseley}, C.~J. and {Stil}, Jeroen and {Zhang}, Xiang},
        title = "{RM-Tools: Software for Analyzing Polarized Radio Spectra}",
      journal = {\apjs},
         year = 2026,
        month = mar,
       volume = {283},
       number = {1},
          eid = {28},
        pages = {28},
          doi = {10.3847/1538-4365/ae3dea},
archivePrefix = {arXiv},
       eprint = {2601.20092},
 primaryClass = {astro-ph.IM},
       adsurl = {https://ui.adsabs.harvard.edu/abs/2026ApJS..283...28V}
}

@ARTICLE{2014Laing_Bridle,
       author = {{Laing}, R.~A. and {Bridle}, A.~H.},
        title = "{Systematic properties of decelerating relativistic jets in low-luminosity radio galaxies}",
      journal = {\mnras},
         year = 2014,
        month = feb,
       volume = {437},
       number = {4},
        pages = {3405-3441},
          doi = {10.1093/mnras/stt2138},
archivePrefix = {arXiv},
       eprint = {1311.1015},
 primaryClass = {astro-ph.CO},
       adsurl = {https://ui.adsabs.harvard.edu/abs/2014MNRAS.437.3405L}
}

@ARTICLE{2023Wagenveld,
       author = {{Wagenveld}, J.~D. and {Kl{\"o}ckner}, H.-R. and {Gupta}, N. and {Deka}, P.~P. and {Jagannathan}, P. and {Sekhar}, S. and {Balashev}, S.~A. and {Boettcher}, E. and {Combes}, F. and {Emig}, K.~L. and {Hilton}, M. and {J{\'o}zsa}, G.~I.~G. and {Kamphuis}, P. and {Klutse}, D.~Y. and {Knowles}, K. and {Krogager}, J.-K. and {Mohapatra}, A. and {Momjian}, E. and {Moodley}, K. and {Muller}, S. and {Petitjean}, P. and {Salas}, P. and {Sikhosana}, S. and {Srianand}, R.},
        title = "{The MeerKAT Absorption Line Survey: Homogeneous continuum catalogues towards a measurement of the cosmic radio dipole}",
      journal = {\aap},
         year = 2023,
        month = may,
       volume = {673},
          eid = {A113},
        pages = {A113},
          doi = {10.1051/0004-6361/202245477},
archivePrefix = {arXiv},
       eprint = {2302.10696},
 primaryClass = {astro-ph.CO},
       adsurl = {https://ui.adsabs.harvard.edu/abs/2023A&A...673A.113W}
}

@ARTICLE{2015Nemmen,
       author = {{Nemmen}, Rodrigo S. and {Tchekhovskoy}, Alexander},
        title = "{On the efficiency of jet production in radio galaxies}",
      journal = {\mnras},
         year = 2015,
        month = may,
       volume = {449},
       number = {1},
        pages = {316-327},
          doi = {10.1093/mnras/stv260},
archivePrefix = {arXiv},
       eprint = {1406.7420},
 primaryClass = {astro-ph.HE},
       adsurl = {https://ui.adsabs.harvard.edu/abs/2015MNRAS.449..316N}
}

@ARTICLE{1941Kolmogorov,
       author = {{Kolmogorov}, A.},
        title = "{The Local Structure of Turbulence in Incompressible Viscous Fluid for Very Large Reynolds' Numbers}",
      journal = {Akademiia Nauk SSSR Doklady},
         year = 1941,
        month = jan,
       volume = {30},
        pages = {301-305},
       adsurl = {https://ui.adsabs.harvard.edu/abs/1941DoSSR..30..301K}
}

@ARTICLE{2005Young,
       author = {{Young}, Andrew and {Rudnick}, Lawrence and {Katz}, Debora and {DeLaney}, Tracey and {Kassim}, Namir E. and {Makishima}, Kazuo},
        title = "{Canonical Particle Acceleration in FR I Radio Galaxies}",
      journal = {\apj},
         year = 2005,
        month = jun,
       volume = {626},
       number = {2},
        pages = {748-766},
          doi = {10.1086/430107},
archivePrefix = {arXiv},
       eprint = {astro-ph/0502557},
 primaryClass = {astro-ph},
       adsurl = {https://ui.adsabs.harvard.edu/abs/2005ApJ...626..748Y}
}

@ARTICLE{2013Laing_spectra_FRI_base,
       author = {{Laing}, R.~A. and {Bridle}, A.~H.},
        title = "{The spectra of jet bases in FR I radio galaxies: implications for particle acceleration}",
      journal = {\mnras},
         year = 2013,
        month = jun,
       volume = {432},
       number = {2},
        pages = {1114-1132},
          doi = {10.1093/mnras/stt531},
archivePrefix = {arXiv},
       eprint = {1303.6664},
 primaryClass = {astro-ph.HE},
       adsurl = {https://ui.adsabs.harvard.edu/abs/2013MNRAS.432.1114L}
}

@ARTICLE{2020Matthews,
       author = {{Matthews}, James H. and {Bell}, Anthony R. and {Blundell}, Katherine M.},
        title = "{Particle acceleration in astrophysical jets}",
      journal = {\nar},
         year = 2020,
        month = sep,
       volume = {89},
          eid = {101543},
        pages = {101543},
          doi = {10.1016/j.newar.2020.101543},
archivePrefix = {arXiv},
       eprint = {2003.06587},
 primaryClass = {astro-ph.HE},
       adsurl = {https://ui.adsabs.harvard.edu/abs/2020NewAR..8901543M}
}

@ARTICLE{1978blanford,
       author = {{Blandford}, R.~D. and {Ostriker}, J.~P.},
        title = "{Particle acceleration by astrophysical shocks.}",
      journal = {\apjl},
         year = 1978,
        month = apr,
       volume = {221},
        pages = {L29-L32},
          doi = {10.1086/182658},
       adsurl = {https://ui.adsabs.harvard.edu/abs/1978ApJ...221L..29B}
}

@misc{ALBUS,
  author       = {Willis, T.},
  title        = {ALBUS: Determination of the Ionosphere Total Electron
Content (TEC) Over Any Location on the Earth as a Function of Location
and Time},
  year         = {2022},
  howpublished = {\url{https://github.com/twillis449/ALBUS_ionosphere}},
  note         = {Accessed 24 August 2026}
}

@ARTICLE{1979Blanford,
       author = {{Blandford}, R.~D. and {K{\"o}nigl}, A.},
        title = "{Relativistic jets as compact radio sources.}",
      journal = {\apj},
         year = 1979,
        month = aug,
       volume = {232},
        pages = {34-48},
          doi = {10.1086/157262},
       adsurl = {https://ui.adsabs.harvard.edu/abs/1979ApJ...232...34B}
}

@ARTICLE{2020Ruffa,
       author = {{Ruffa}, Ilaria and {Laing}, Robert A. and {Prandoni}, Isabella and {Paladino}, Rosita and {Parma}, Paola and {Davis}, Timothy A. and {Bureau}, Martin},
        title = "{The AGN fuelling/feedback cycle in nearby radio galaxies - III. 3D relative orientations of radio jets and CO discs and their interaction}",
      journal = {\mnras},
         year = 2020,
        month = dec,
       volume = {499},
       number = {4},
        pages = {5719-5731},
          doi = {10.1093/mnras/staa3166},
archivePrefix = {arXiv},
       eprint = {2010.04685},
 primaryClass = {astro-ph.GA},
       adsurl = {https://ui.adsabs.harvard.edu/abs/2020MNRAS.499.5719R}
}

@ARTICLE{2020WII,
       author = {{White}, Sarah V. and {Franzen}, Thomas M.~O. and {Riseley}, Chris J. and {Wong}, O. Ivy and {Kapi{\'n}ska}, Anna D. and {Hurley-Walker}, Natasha and {Callingham}, Joseph R. and {Thorat}, Kshitij and {Wu}, Chen and {Hancock}, Paul and {Hunstead}, Richard W. and {Seymour}, Nick and {Swan}, Jesse and {Wayth}, Randall and {Morgan}, John and {Chhetri}, Rajan and {Jackson}, Carole and {Weston}, Stuart and {Bell}, Martin and {Gaensler}, B.~M. and {Johnston-Hollitt}, Melanie and {Offringa}, Andr{\'e} and {Staveley-Smith}, Lister},
        title = "{The GLEAM 4-Jy (G4Jy) Sample: II. Host galaxy identification for individual sources}",
      journal = "PASA",
         year = {2020},
        month = jun,
       volume = {37},
          eid = {e017},
        pages = {e017},
          doi = {10.1017/pasa.2020.10},
archivePrefix = {arXiv},
       eprint = {2004.13025},
 primaryClass = {astro-ph.GA},
     adsurl = {https://ui.adsabs.harvard.edu/abs/2020PASA...37...17W}
}

@ARTICLE{2008Croston_XMM,
       author = {{Croston}, J.~H. and {Hardcastle}, M.~J. and {Birkinshaw}, M. and {Worrall}, D.~M. and {Laing}, R.~A.},
        title = "{An XMM-Newton study of the environments, particle content and impact of low-power radio galaxies}",
      journal = "MNRAS",
         year = 2008,
        month = may,
       volume = {386},
       number = {3},
        pages = {1709-1728},
          doi = {10.1111/j.1365-2966.2008.13162.x},
archivePrefix = {arXiv},
       eprint = {0802.4297},
 primaryClass = {astro-ph},
       adsurl = {https://ui.adsabs.harvard.edu/abs/2008MNRAS.386.1709C}
}

@ARTICLE{2019Croston,
       author = {{Croston}, J.~H. and {Hardcastle}, M.~J. and {Mingo}, B. and {Best}, P.~N. and {Sabater}, J. and {Shimwell}, T.~M. and {Williams}, W.~L. and {Duncan}, K.~J. and {R{\"o}ttgering}, H.~J.~A. and {Brienza}, M. and {G{\"u}rkan}, G. and {Ineson}, J. and {Miley}, G.~K. and {Morabito}, L.~M. and {O'Sullivan}, S.~P. and {Prandoni}, I.},
        title = "{The environments of radio-loud AGN from the LOFAR Two-Metre Sky Survey (LoTSS)}",
      journal = "AAP",
         year = 2019,
        month = feb,
       volume = {622},
          eid = {A10},
        pages = {A10},
          doi = {10.1051/0004-6361/201834019},
archivePrefix = {arXiv},
       eprint = {1811.07949},
 primaryClass = {astro-ph.GA},
       adsurl = {https://ui.adsabs.harvard.edu/abs/2019A&A...622A..10C}
}

@ARTICLE{2005Best,
       author = {{Best}, P.~N. and {Kauffmann}, G. and {Heckman}, T.~M. and {Brinchmann}, J. and {Charlot}, S. and {Ivezi{\'c}}, {\v{Z}}. and {White}, S.~D.~M.},
        title = "{The host galaxies of radio-loud active galactic nuclei: mass dependences, gas cooling and active galactic nuclei feedback}",
      journal = "MNRAS",
         year = 2005,
        month = sep,
       volume = {362},
       number = {1},
        pages = {25-40},
          doi = {10.1111/j.1365-2966.2005.09192.x},
archivePrefix = {arXiv},
       eprint = {astro-ph/0506269},
 primaryClass = {astro-ph},
       adsurl = {https://ui.adsabs.harvard.edu/abs/2005MNRAS.362...25B}
}

@article{laing2002_3c31_vmodel,
    author = {Laing, R. A. and Bridle, A. H.},
    title = {Relativistic models and the jet velocity field in the radio galaxy 3C 31},
    journal = {Monthly Notices of the Royal Astronomical Society},
    volume = {336},
    number = {1},
    pages = {328-352},
    year = {2002},
    month = {10},
    issn = {0035-8711},
    doi = {10.1046/j.1365-8711.2002.05756.x},
    url = {https://doi.org/10.1046/j.1365-8711.2002.05756.x},
    eprint = {https://academic.oup.com/mnras/article-pdf/336/1/328/18422361/336-1-328.pdf},
}

@ARTICLE{2006Laing_RMNGC315,
       author = {{Laing}, R.~A. and {Canvin}, J.~R. and {Cotton}, W.~D. and {Bridle}, A.~H. and {Parma}, P.},
        title = "{Faraday rotation variations along radio jets: the magnetic field in galaxy and group halos}",
      journal = {Astronomische Nachrichten},
         year = 2006,
        month = jun,
       volume = {327},
        pages = {533},
          doi = {10.1002/asna.200610580},
archivePrefix = {arXiv},
       eprint = {astro-ph/0603645},
 primaryClass = {astro-ph},
       adsurl = {https://ui.adsabs.harvard.edu/abs/2006AN....327..533L}
}

@ARTICLE{2016Algaba_RMM87,
       author = {{Algaba}, J.~C. and {Asada}, K. and {Nakamura}, M.},
        title = "{Resolving the Rotation Measure of the M87 Jet on Kiloparsec Scales}",
      journal = {\apj},
         year = 2016,
        month = jun,
       volume = {823},
       number = {2},
          eid = {86},
        pages = {86},
          doi = {10.3847/0004-637X/823/2/86},
archivePrefix = {arXiv},
       eprint = {1603.08437},
 primaryClass = {astro-ph.HE},
       adsurl = {https://ui.adsabs.harvard.edu/abs/2016ApJ...823...86A}
}

@ARTICLE{2006Dolag,
       author = {{Dolag}, K.},
        title = "{Simulating large-scale structure formation with magnetic fields}",
      journal = {Astronomische Nachrichten},
         year = 2006,
        month = jun,
       volume = {327},
        pages = {575},
          doi = {10.1002/asna.200610595},
archivePrefix = {arXiv},
       eprint = {astro-ph/0601484},
 primaryClass = {astro-ph},
       adsurl = {https://ui.adsabs.harvard.edu/abs/2006AN....327..575D}
}

@ARTICLE{2023RACS,
       author = {{Duchesne}, S.~W. and {Thomson}, A.~J.~M. and {Pritchard}, J. and {Lenc}, E. and {Moss}, V.~A. and {McConnell}, D. and {Wieringa}, M.~H. and {Whiting}, M.~T. and {Wang}, Z. and {Wang}, Y. and {Rose}, K. and {Raja}, W. and {Murphy}, Tara and {Leung}, J.~K. and {Huynh}, M.~T. and {Hotan}, A.~W. and {Hodgson}, T. and {Heald}, G.~H.},
        title = "{The Rapid ASKAP Continuum Survey IV: continuum imaging at 1367.5 MHz and the first data release of RACS-mid}",
      journal = {\pasa},
         year = 2023,
        month = aug,
       volume = {40},
          eid = {e034},
        pages = {e034},
          doi = {10.1017/pasa.2023.31},
archivePrefix = {arXiv},
       eprint = {2306.07194},
 primaryClass = {astro-ph.IM},
       adsurl = {https://ui.adsabs.harvard.edu/abs/2023PASA...40...34D}
}

@ARTICLE{2026_M87_Xrism,
       author = {{Xrism Collaboration} and {Audard}, Marc and {Awaki}, Hisamitsu and {Ballhausen}, Ralf and {Bamba}, Aya and {Behar}, Ehud and {Boissay-Malaquin}, Rozenn and {Brenneman}, Laura and {Brown}, Gregory V. and {Corrales}, Lia and {Costantini}, Elisa and {Cumbee}, Renata and {Diaz Trigo}, Maria and {Done}, Chris and {Dotani}, Tadayasu and {Ebisawa}, Ken and {Eckart}, Megan E. and {Eckert}, Dominique and {Eguchi}, Satoshi and {Enoto}, Teruaki and {Ezoe}, Yuichiro and {Foster}, Adam and {Fujimoto}, Ryuichi and {Fujita}, Yutaka and {Fukazawa}, Yasushi and {Fukushima}, Kotaro and {Furuzawa}, Akihiro and {Gallo}, Luigi and {Garc{\'\i}a}, Javier A. and {Gu}, Liyi and {Guainazzi}, Matteo and {Hagino}, Kouichi and {Hamaguchi}, Kenji and {Hatsukade}, Isamu and {Hayashi}, Katsuhiro and {Hayashi}, Takayuki and {Hell}, Natalie and {Hodges-Kluck}, Edmund and {Hornschemeier}, Ann and {Ichinohe}, Yuto and {Ishi}, Daiki and {Ishida}, Manabu and {Ishikawa}, Kumi and {Ishisaki}, Yoshitaka and {Kaastra}, Jelle and {Kallman}, Timothy and {Kara}, Erin and {Katsuda}, Satoru and {Kanemaru}, Yoshiaki and {Kelley}, Richard and {Kilbourne}, Caroline and {Kitamoto}, Shunji and {Kobayashi}, Shogo and {Kohmura}, Takayoshi and {Kubota}, Aya and {Leutenegger}, Maurice and {Loewenstein}, Michael and {Maeda}, Yoshitomo and {Markevitch}, Maxim and {Matsumoto}, Hironori and {Matsushita}, Kyoko and {McCammon}, Dan and {McNamara}, Brian and {Mernier}, Fran{\c{c}}ois and {Miller}, Eric D. and {Miller}, Jon M. and {Mitsuishi}, Ikuyuki and {Mizumoto}, Misaki and {Mizuno}, Tsunefumi and {Mori}, Koji and {Mukai}, Koji and {Murakami}, Hiroshi and {Mushotzky}, Richard and {Nakajima}, Hiroshi and {Nakazawa}, Kazuhiro and {Ness}, Jan-Uwe and {Nobukawa}, Kumiko and {Nobukawa}, Masayoshi and {Noda}, Hirofumi and {Odaka}, Hirokazu and {Ogawa}, Shoji and {Ogorza{\l}ek}, Anna and {Okajima}, Takashi and {Ota}, Naomi and {Paltani}, Stephane and {Petre}, Robert and {Plucinsky}, Paul and {Porter}, Frederick S. and {Pottschmidt}, Katja and {Sato}, Kosuke and {Sato}, Toshiki and {Sawada}, Makoto and {Seta}, Hiromi and {Shidatsu}, Megumi and {Simionescu}, Aurora and {Smith}, Randall and {Suzuki}, Hiromasa and {Szymkowiak}, Andrew and {Takahashi}, Hiromitsu and {Takeo}, Mai and {Tamagawa}, Toru and {Tamura}, Keisuke and {Tanaka}, Takaaki and {Tanimoto}, Atsushi and {Tashiro}, Makoto and {Terada}, Yukikatsu and {Terashima}, Yuichi and {Tsuboi}, Yohko and {Tsujimoto}, Masahiro and {Tsunemi}, Hiroshi and {Tsuru}, Takeshi and {T{\"u}mer}, Ay{\textcommabelow s}eg{\"u}l and {Uchida}, Hiroyuki and {Uchida}, Nagomi and {Uchida}, Yuusuke and {Uchiyama}, Hideki and {Ueda}, Shutaro and {Ueda}, Yoshihiro and {Uno}, Shinichiro and {Vink}, Jacco and {Watanabe}, Shin and {Williams}, Brian J. and {Yamada}, Satoshi and {Yamada}, Shinya and {Yamaguchi}, Hiroya and {Yamaoka}, Kazutaka and {Yamasaki}, Noriko and {Yamauchi}, Makoto and {Yamauchi}, Shigeo and {Yaqoob}, Tahir and {Yoneyama}, Tomokage and {Yoshida}, Tessei and {Yukita}, Mihoko and {Zhuravleva}, Irina and {Charbonneau}, Matthew and {Dizdar}, Neo and {Fujita}, Masashi and {Ito}, Daisuke and {Martin}, Jessica and {McCall}, Hannah and {Russell}, Helen and {Zuhone}, John},
        title = "{A XRISM/Resolve View of the Dynamics in the Hot Gaseous Atmosphere of M87}",
      journal = {\apj},
         year = 2026,
        month = feb,
       volume = {998},
       number = {2},
          eid = {210},
        pages = {210},
          doi = {10.3847/1538-4357/ae2c5c},
archivePrefix = {arXiv},
       eprint = {2512.06596},
 primaryClass = {astro-ph.GA},
       adsurl = {https://ui.adsabs.harvard.edu/abs/2026ApJ...998..210X}
}

@ARTICLE{2023Baido_RM_HydraA,
       author = {{Baidoo}, Lerato and {Perley}, Richard A. and {Eilek}, Jean and {Smirnov}, Oleg and {Vacca}, Valentina and {En{\ss}lin}, Torsten},
        title = "{A Wideband Polarization Observation of Hydra A with the Jansky Very Large Array}",
      journal = {\apj},
         year = 2023,
        month = sep,
       volume = {955},
       number = {1},
          eid = {16},
        pages = {16},
          doi = {10.3847/1538-4357/acebc5},
archivePrefix = {arXiv},
       eprint = {2308.05805},
 primaryClass = {astro-ph.GA},
       adsurl = {https://ui.adsabs.harvard.edu/abs/2023ApJ...955...16B}
}

@ARTICLE{1976Owen,
       author = {{Owen}, F.~N. and {Rudnick}, L.},
        title = "{Radio sources with wide-angle tails in Abell clusters of galaxies.}",
      journal = {\apjl},
         year = 1976,
        month = apr,
       volume = {205},
        pages = {L1-L4},
          doi = {10.1086/182077},
       adsurl = {https://ui.adsabs.harvard.edu/abs/1976ApJ...205L...1O}
}

@ARTICLE{2023ODea_WATS,
       author = {{O'Dea}, Christopher P. and {Baum}, Stefi A.},
        title = "{Wide-Angle-Tail (WAT) Radio Sources}",
      journal = {Galaxies},
         year = 2023,
        month = may,
       volume = {11},
       number = {3},
          eid = {67},
        pages = {67},
          doi = {10.3390/galaxies11030067},
       adsurl = {https://ui.adsabs.harvard.edu/abs/2023Galax..11...67O}
}

@ARTICLE{2019Shimwell,
       author = {{Shimwell}, T.~W. and {Tasse}, C. and {Hardcastle}, M.~J. and {Mechev}, A.~P. and {Williams}, W.~L. and {Best}, P.~N. and {R{\"o}ttgering}, H.~J.~A. and {Callingham}, J.~R. and {Dijkema}, T.~J. and {de Gasperin}, F. and {Hoang}, D.~N. and {Hugo}, B. and {Mirmont}, M. and {Oonk}, J.~B.~R. and {Prandoni}, I. and {Rafferty}, D. and {Sabater}, J. and {Smirnov}, O. and {van Weeren}, R.~J. and {White}, G.~J. and {Atemkeng}, M. and {Bester}, L. and {Bonnassieux}, E. and {Br{\"u}ggen}, M. and {Brunetti}, G. and {Chy{\.z}y}, K.~T. and {Cochrane}, R. and {Conway}, J.~E. and {Croston}, J.~H. and {Danezi}, A. and {Duncan}, K. and {Haverkorn}, M. and {Heald}, G.~H. and {Iacobelli}, M. and {Intema}, H.~T. and {Jackson}, N. and {Jamrozy}, M. and {Jarvis}, M.~J. and {Lakhoo}, R. and {Mevius}, M. and {Miley}, G.~K. and {Morabito}, L. and {Morganti}, R. and {Nisbet}, D. and {Orr{\'u}}, E. and {Perkins}, S. and {Pizzo}, R.~F. and {Schrijvers}, C. and {Smith}, D.~J.~B. and {Vermeulen}, R. and {Wise}, M.~W. and {Alegre}, L. and {Bacon}, D.~J. and {van Bemmel}, I.~M. and {Beswick}, R.~J. and {Bonafede}, A. and {Botteon}, A. and {Bourke}, S. and {Brienza}, M. and {Calistro Rivera}, G. and {Cassano}, R. and {Clarke}, A.~O. and {Conselice}, C.~J. and {Dettmar}, R.~J. and {Drabent}, A. and {Dumba}, C. and {Emig}, K.~L. and {En{\ss}lin}, T.~A. and {Ferrari}, C. and {Garrett}, M.~A. and {G{\'e}nova-Santos}, R.~T. and {Goyal}, A. and {G{\"u}rkan}, G. and {Hale}, C. and {Harwood}, J.~J. and {Heesen}, V. and {Hoeft}, M. and {Horellou}, C. and {Jackson}, C. and {Kokotanekov}, G. and {Kondapally}, R. and {Kunert-Bajraszewska}, M. and {Mahatma}, V. and {Mahony}, E.~K. and {Mandal}, S. and {McKean}, J.~P. and {Merloni}, A. and {Mingo}, B. and {Miskolczi}, A. and {Mooney}, S. and {Nikiel-Wroczy{\'n}ski}, B. and {O'Sullivan}, S.~P. and {Quinn}, J. and {Reich}, W. and {Roskowi{\'n}ski}, C. and {Rowlinson}, A. and {Savini}, F. and {Saxena}, A. and {Schwarz}, D.~J. and {Shulevski}, A. and {Sridhar}, S.~S. and {Stacey}, H.~R. and {Urquhart}, S. and {van der Wiel}, M.~H.~D. and {Varenius}, E. and {Webster}, B. and {Wilber}, A.},
        title = "{The LOFAR Two-metre Sky Survey. II. First data release}",
      journal = {\aap},
         year = 2019,
        month = feb,
       volume = {622},
          eid = {A1},
        pages = {A1},
          doi = {10.1051/0004-6361/201833559},
archivePrefix = {arXiv},
       eprint = {1811.07926},
 primaryClass = {astro-ph.GA},
       adsurl = {https://ui.adsabs.harvard.edu/abs/2019A&A...622A...1S}
}

@ARTICLE{1993ODonoghue,
       author = {{O'Donoghue}, Aileen A. and {Eilek}, Jean A. and {Owen}, Frazer N.},
        title = "{Flow Dynamics and Bending of Wide-Angle Tailed Radio Sources}",
      journal = {\apj},
         year = 1993,
        month = may,
       volume = {408},
        pages = {428},
          doi = {10.1086/172600},
       adsurl = {https://ui.adsabs.harvard.edu/abs/1993ApJ...408..428O}
}

@ARTICLE{2024Jerrim_FRII_RM_Sim,
       author = {{Jerrim}, L.~A. and {Shabala}, S.~S. and {Yates-Jones}, P.~M. and {Krause}, M.~G.~H. and {Turner}, R.~J. and {Anderson}, C.~S. and {Stewart}, G.~S.~C. and {Power}, C. and {Rodman}, P.~E.},
        title = "{Faraday rotation as a probe of radio galaxy environment in RMHD AGN jet simulations}",
      journal = {\mnras},
         year = 2024,
        month = jun,
       volume = {531},
       number = {2},
        pages = {2532-2550},
          doi = {10.1093/mnras/stae1317},
archivePrefix = {arXiv},
       eprint = {2311.12363},
 primaryClass = {astro-ph.HE},
       adsurl = {https://ui.adsabs.harvard.edu/abs/2024MNRAS.531.2532J}
}

@ARTICLE{2011espinosa,
       author = {{Huarte-Espinosa}, M. and {Krause}, M. and {Alexander}, P.},
        title = "{Interaction of Fanaroff-Riley class II radio jets with a randomly magnetized intracluster medium}",
      journal = {\mnras},
         year = 2011,
        month = dec,
       volume = {418},
       number = {3},
        pages = {1621-1639},
          doi = {10.1111/j.1365-2966.2011.19545.x},
archivePrefix = {arXiv},
       eprint = {1108.0430},
 primaryClass = {astro-ph.CO},
       adsurl = {https://ui.adsabs.harvard.edu/abs/2011MNRAS.418.1621H}
}

@ARTICLE{2011_Guidetti,
       author = {{Guidetti}, D. and {Laing}, R.~A. and {Bridle}, A.~H. and {Parma}, P. and {Gregorini}, L.},
        title = "{Ordered magnetic fields around radio galaxies: evidence for interaction with the environment}",
      journal = {\mnras},
         year = 2011,
        month = jun,
       volume = {413},
       number = {4},
        pages = {2525-2544},
          doi = {10.1111/j.1365-2966.2011.18321.x},
archivePrefix = {arXiv},
       eprint = {1101.1807},
 primaryClass = {astro-ph.CO},
       adsurl = {https://ui.adsabs.harvard.edu/abs/2011MNRAS.413.2525G}
}

@ARTICLE{2026Ricci_3c449,
       author = {{Ricci}, Luca and {Ostorero}, Luisa and {Morganti}, Raffaella and {Croston}, Judith H. and {Hardcastle}, Martin J. and {Shimwell}, Timothy W.},
        title = "{Mapping the emission and spectral properties of the FRI radio galaxy 3C 449 with LOFAR and the VLA}",
      journal = {arXiv e-prints},
         year = 2026,
        month = apr,
          eid = {arXiv:2604.12043},
        pages = {arXiv:2604.12043},
archivePrefix = {arXiv},
       eprint = {2604.12043},
 primaryClass = {astro-ph.HE},
       adsurl = {https://ui.adsabs.harvard.edu/abs/2026arXiv260412043R}
}

@ARTICLE{1956Burbidge,
       author = {{Burbidge}, G.~R.},
        title = "{On Synchrotron Radiation from Messier 87.}",
      journal = {\apj},
         year = 1956,
        month = sep,
       volume = {124},
        pages = {416},
          doi = {10.1086/146237},
       adsurl = {https://ui.adsabs.harvard.edu/abs/1956ApJ...124..416B}
}

@ARTICLE{1984Simonetti_StructureFunc,
       author = {{Simonetti}, J.~H. and {Cordes}, J.~M. and {Spangler}, S.~R.},
        title = "{Small-scale variations in the galactic magnetic field : the rotation measure structure function and birefringence in interstellar scintillations.}",
      journal = {\apj},
         year = 1984,
        month = sep,
       volume = {284},
        pages = {126-134},
          doi = {10.1086/162391},
       adsurl = {https://ui.adsabs.harvard.edu/abs/1984ApJ...284..126S}
}

@ARTICLE{1996Minter_structureFunc,
       author = {{Minter}, Anthony H. and {Spangler}, Steven R.},
        title = "{Observation of Turbulent Fluctuations in the Interstellar Plasma Density and Magnetic Field on Spatial Scales of 0.01 to 100 Parsecs}",
      journal = {\apj},
         year = 1996,
        month = feb,
       volume = {458},
        pages = {194},
          doi = {10.1086/176803},
       adsurl = {https://ui.adsabs.harvard.edu/abs/1996ApJ...458..194M}
}

@ARTICLE{1976RudnikOwenNATs,
       author = {{Rudnick}, L. and {Owen}, F.~N.},
        title = "{Head-tail radio sources in clusters of galaxies.}",
      journal = {\apjl},
         year = 1976,
        month = feb,
       volume = {203},
        pages = {L107-L111},
          doi = {10.1086/182030},
       adsurl = {https://ui.adsabs.harvard.edu/abs/1976ApJ...203L.107R}
}

@ARTICLE{2003Enblin+Vogt_StructureFunc,
       author = {{En{\ss}lin}, T.~A. and {Vogt}, C.},
        title = "{The magnetic power spectrum in Faraday rotation screens}",
      journal = {\aap},
         year = 2003,
        month = apr,
       volume = {401},
        pages = {835-848},
          doi = {10.1051/0004-6361:20030172},
archivePrefix = {arXiv},
       eprint = {astro-ph/0302426},
 primaryClass = {astro-ph},
       adsurl = {https://ui.adsabs.harvard.edu/abs/2003A&A...401..835E}
}



\bsp	
\label{lastpage}
\end{document}